\documentclass[%
    reprint, 
    superscriptaddress,
    amsmath, amssymb, 
    aps,    
    prx,    
    10pt,   
    floatfix,
    nofootinbib, 
]{revtex4-2}

\usepackage[english]{babel}
\usepackage[utf8]{inputenc}
\usepackage[T1]{fontenc}
\usepackage{csquotes} 
\usepackage[toc, title]{appendix} 

\usepackage{ragged2e}   
\usepackage{needspace}

\usepackage{graphicx}
\usepackage{placeins}   
\usepackage{tabularx}   
\usepackage{multirow}   
\usepackage{adjustbox}  
\usepackage[normalem]{ulem} 

\usepackage{mathtools} 
\usepackage{physics}   
\usepackage{bm}        
\usepackage{bbm}       
\usepackage{dsfont}    

\usepackage{amsthm}
\newtheoremstyle{indented-definition}{.5\topsep}{.5\topsep}{\addtolength{\leftskip}{2.5em}}{-2.5em}{}{}{ }{}
\theoremstyle{definition}
\newtheorem{definition}{Definition}
\newtheorem{problem}{Problem}
\theoremstyle{plain}
\newtheorem{theorem}{Theorem}

\newtheorem{proposition}[theorem]{Proposition}
\newtheorem{lemma}{Lemma}
\theoremstyle{remark}

\usepackage{xspace} 
\usepackage[dvipsnames]{xcolor} 

\newcommand{\e}{\mathrm{e}}

\newcommand{\poly}{\mathrm{poly}}
\newcommand{\bigO}{\mathcal{O}}
\newcommand{\wavyL}{\mathcal{L}}

\newcommand{\binupuparrows}{\mathbin{\upuparrows}}

\newcommand\circled[1]{\tikz[baseline=(char.base)]{
    \node[shape=circle,draw,inner sep=1pt] (char) {$#1$};}}

\DeclareFontFamily{U}{mathb}{\hyphenchar\font45}
\DeclareFontShape{U}{mathb}{m}{n}{<-> mathb10}{}
\DeclareSymbolFont{mathb}{U}{mathb}{m}{n}

\DeclareMathSymbol{\curvearrowright}{2}{mathb}{"F1}
\DeclareMathSymbol{\Asterisk}{2}{mathb}{"06}

\DeclareFontFamily{U}{mathx}{\hyphenchar\font45}
\DeclareFontShape{U}{mathx}{m}{n}{<-> mathx10}{}
\DeclareSymbolFont{mathx}{U}{mathx}{m}{n}

\DeclareMathSymbol{\bigocirc}{1}{mathx}{"C5}
\DeclareMathSymbol{\bigovoid}{1}{mathx}{"CC}

\newcommand{\makesym}[1]{\makebox[1.4em][c]{$\vphantom{\bigocirc}#1\vphantom{\bigocirc}$}}

\newcommand{\leftedge}{ \makesym{<} }
\newcommand{\rightedge}{ \makesym{>} }

\newcommand{\runnerL}{ \makesym{\leftarrow} } 
\newcommand{\runnerR}{ \makesym{\rightarrow} }

\newcommand{\initleft}{ \makesym{\Leftarrow} }
\newcommand{\initright}{ \makesym{\Rightarrow} }

\newcommand{\blankL}{ \makesym{\bigocirc} } 
\newcommand{\blankR}{ \makesym{\bigovoid} } 

\newcommand{\clock}{\times}

\newcommand{\clockon}[1]{\overset{\clock}{#1}}

\let\mapto\to   
\renewcommand{\to}{\curvearrowright}

\newcommand{\Star}{ \makesym{\Asterisk} }

\newcommand{\markerA}{ \makesym{\textsc{a}} }
\newcommand{\markerB}{ \makesym{\textsc{b}} }

\newcommand{\finalleft}{ \makesym{\Lleftarrow} }

\newcommand{\Htoken}{ \makesym{\circled{\textbf{\textsf{H}}}} }
\newcommand{\Vtoken}{ \makesym{\circled{\textbf{\textsf{V}}}} }

\newcommand{\runnerLwi}[1][i]{ \makesym{ \underset{#1}{\leftarrow} } } 
\newcommand{\runnerRwi}[1][i]{ \makesym{ \underset{#1}{\rightarrow} } }

\newcommand{\blockL}{ \makesym{\ll} }
\newcommand{\blockR}{ \makesym{\gg} }

\usepackage{tikz}   
\newcommand{\extendleftarrow}[1]{
    \mathrel{\vcenter{\hbox{\begin{tikzpicture}
        \draw[<-] (0,0) -- (#1,0);
    \end{tikzpicture}}}}  
}
\newcommand{\extendrightarrow}[1]{
    \mathrel{\vcenter{\hbox{\begin{tikzpicture}
        \draw[->] (0,0) -- (#1,0);
    \end{tikzpicture}}}} 
}

\newcommand{\IwidthU}{ \,\mathrlap{I}\phantom{U}\! }
\newcommand{\IwidthUdag}{ \,\,\mathrlap{I}\phantom{U^\dagger\!}\!\! }

\usepackage{hyperref}
\hypersetup{
    colorlinks   = true,            
    linkcolor    = {blue!60!black}, 
    citecolor    = {green!60!black},
    urlcolor     = {blue!60!black}  
}

\begin{document}

\title{The Computational Complexity of Translation Invariant Quantum Systems}

\author{Gesa D\"unnweber}
\email{gesa.duennweber@mpq.mpg.de}
\affiliation{Max Planck Institute of Quantum Optics, Hans Kopfermann Str. 1, 85748 Garching, Germany}
\affiliation{Munich Center for Quantum Science and Technology, Schellingstr. 4, 80799 Munich, Germany}
\affiliation{Technical University of Munich, School of Natural Sciences, Physics Department, 85748 Garching, Germany}

\author{J.~Ignacio Cirac}
\affiliation{Max Planck Institute of Quantum Optics, Hans Kopfermann Str. 1, 85748 Garching, Germany}
\affiliation{Munich Center for Quantum Science and Technology, Schellingstr. 4, 80799 Munich, Germany}

\author{Georgios Styliaris}
\affiliation{Max Planck Institute of Quantum Optics, Hans Kopfermann Str. 1, 85748 Garching, Germany}
\affiliation{Munich Center for Quantum Science and Technology, Schellingstr. 4, 80799 Munich, Germany}

\author{Rahul Trivedi}
\email{rahul.trivedi@mpq.mpg.de}
\affiliation{Max Planck Institute of Quantum Optics, Hans Kopfermann Str. 1, 85748 Garching, Germany}
\affiliation{Munich Center for Quantum Science and Technology, Schellingstr. 4, 80799 Munich, Germany}


\begin{abstract}

We study the complexity of computations that can be efficiently performed within translation invariant quantum systems. 
We formulate the problem of estimating observables in polynomial-depth quantum circuits with a uniformly applied local gate and prove that polynomial-time adiabatic ground state preparation for translation invariant Hamiltonians is at least as powerful as these circuits. 
Further, we establish that the same holds for the fixed points of fast mixing, translation invariant open quantum systems. 
Our results rely on translation invariant circuit-encoding techniques. We explain in detail how these constructions extend to the thermodynamic limit.
Along the way, we deduce that determining whether a translation invariant family of Lindbladians is fast mixing constitutes an undecidable problem.
We also analyze the stability to errors in these settings and find a fixed computational problem that is easy for translation invariant quantum computers, even in the presence of noise, but which we expect to be classically hard.

\end{abstract}


\maketitle


\section{Introduction}

As far as we know, the laws of physics are invariant over space and time. 
Many of our models reflect these symmetries, leading us to study systems described by geometrically local, translation invariant (TI) interactions and whose relevant properties are captured by geometrically local and intensive observables.
The
Hubbard and Heisenberg models 
are familiar examples from condensed matter physics.
Despite this simplicity, these models give rise to rich emergent phenomena that have resisted decades of effort in classical computation.
Yet a growing body of theoretical evidence suggests that quantum computing platforms, ranging from noisy analogue simulators to fault-tolerant digital quantum computers, may provide substantial speedup in simulating such models \cite{lloyd1996, childs2018, daley2022, trivedi2022, trivedi2024}.
This raises the question of precisely understanding the computational power of these systems. 

The complexity classification of quantum systems that are \textit{translationally varying} is well understood. It was recognized early on that geometrically-local Hamiltonians constitute a sufficient resource for universal quantum computation, and thus simulating their dynamics is as hard as building a universal quantum computer.
Moreover, the seminal work by Kitaev~\cite{kitaev2002} proved that estimating the ground-state energy of (non-geometrically) 5\nobreakdash-local Hamiltonians is in the worst-case
Quantum-Merlin-Arthur-hard (QMA-hard) and hence should be considered difficult even on quantum computers. For this, Kitaev developed a circuit-to-Hamiltonian mapping which encodes an arbitrary polynomial-depth quantum circuit into a Hamiltonian whose ground state is the uniform superposition of all states produced in individual time-slices of the circuit (the history state). 
For each gate of the given circuit, interaction terms are engineered that condition on the value of a global clock register and propagate the circuit encoding with the appropriate unitary from one time-slice to the next. This construction was progressively extended to more restricted settings, such as geometrically local Hamiltonians on a two-dimensional grid or a one-dimensional chain of qudits, by implicitly representing the clock register in the spatial structure of the state~\cite{aharonov2004, kempe2006, oliveira2008, aharonov2009}.

However, restricting the system to \textit{translationally invariant} interactions further complicates this question, because the translational invariance of the model, in principle, could simplify its classical simulation. In fact, several numerical methods based on tensor networks specifically exploit the translational invariance of the model at hand to speed up its classical simulation~\cite{ostlund1995, verstraete2004, vidal2007}. From a complexity-theoretic standpoint, compared to translationally varying problems, there is less flexibility in the TI setting to encode classically hard problems. Nevertheless, there has been progress in understanding the complexity of translation invariant models. Previous works~\cite{vollbrecht2006, vollbrecht2008} have established completeness of one-dimensional TI Hamiltonian dynamics but required a non-TI initial state. For the TI-Hamiltonian ground-state problem, computing the energy density was recently shown to be hard on classical and quantum computers both for finite systems~\cite{gottesman2009} and in the thermodynamic limit~\cite{aharonov2022, watson2022}. 
Physically relevant problems such as decidability of spectral gaps~\cite{cubitt2015, bausch2020, castilla-castellano2026}, computability of phase-diagrams~\cite{bausch2021} and decidability of ground-state symmetries~\cite{scarpa2020} have also been considered and were proven to be worst-case uncomputable on classical and quantum machines.

\begin{figure}[tb]
    \centering
    \includegraphics[width=1.0\linewidth]{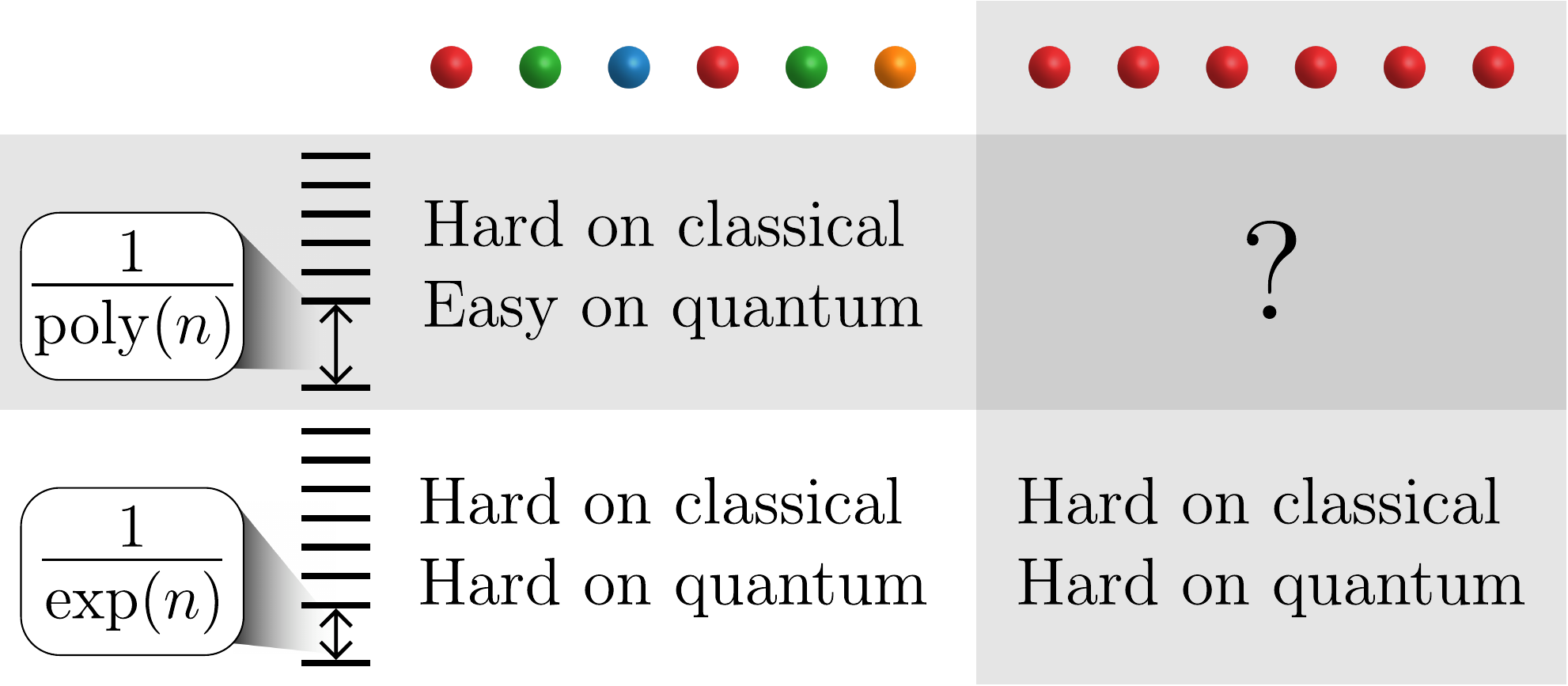}
    \caption{\textbf{Complexity in translation invariant systems.}
    \\Comparison of
    computational problems in translationally variant (left) and invariant (right) quantum systems.
    The hardness of the problems scales with the inverse spectral gap of the Hamiltonian that determines the preparation time of the corresponding state (for open quantum systems the analogous quantity is the mixing time of the Lindbladian).
    Assuming strict inclusions $\text{BPP} \subset \text{BQP} \subset \text{QMA}$, 
    the exponential-gap problems should be considered hard for classical and quantum computers whereas the polynomial gap problem is easy in the quantum setting. 
    The case of translation invariant systems with a polynomial gap is addressed in this paper.
    } 
    \label{fig:complexity-comparison}
\end{figure}

The available results for TI models thus show that these models are worst-case \textit{hard} on quantum computers. However, many relevant models arising in physics are expected to be simulable on quantum computers. For instance, in ground state problems, most physical models will either have a constant energy gap between the ground-state and the first-excited state or a gap that vanishes polynomially with the system-size. In contrast, the worst-case models developed in the literature can have a gap that vanishes exponentially with the system-size, which explains why they are both classically and quantumly hard. If we restrict ourselves to TI problems with additional promises that make them \textit{easy} to solve on quantum computers (for example the Hamiltonian ground state problem with a promise that the energy gap along an adiabatic preparation path vanishes at most polynomially with the system size), then their classical complexity remains unknown (cf.\ Fig.~\ref{fig:complexity-comparison}). Part of the difficulty in answering this question stems from the fact that while such problems are in BQP, they do not have enough parameters to encode an arbitrary BQP problem~\cite{gottesman2009, bausch2017}.

In this paper, we address this question by instead showing that several physically-motivated TI problems which are solvable on quantum computers are at least as hard as simulating TI quantum circuits. 
We establish formal reductions, up to polynomial overhead in resources, 
from quantum circuits with a single, uniformly applied local gate to ground state preparation for local, translation invariant Hamiltonians, and to time evolution under translation invariant dissipative dynamics.
Further, we consider the hardness of estimating physical properties in the thermodynamic limit (TL) of these systems and rigorously prove the corresponding complexity relations. Our proofs rely on aperiodic tiling states~\cite{robinson1971, cubitt2015} and we present novel efficient preparation schemes of such patterns in one- and two-dimensional open quantum systems. These schemes also enable us to deduce that the fast mixing property of these systems is computationally undecidable in the worst case.
Lastly, we analyze the stability of computation in noisy implementations of the constructed Hamiltonians and Lindbladians. Assuming that simulating TI circuits is classically hard, our results establish a class of problems that grow difficult for classical computers with increasing output precision and yet remain efficiently solvable on quantum devices that are translation invariant and robust to errors.

\section{Summary of results}

\begin{figure}[tb]
    \centering
    \leftline{\textbf{a.}} 
    \includegraphics[width=1.0\linewidth]{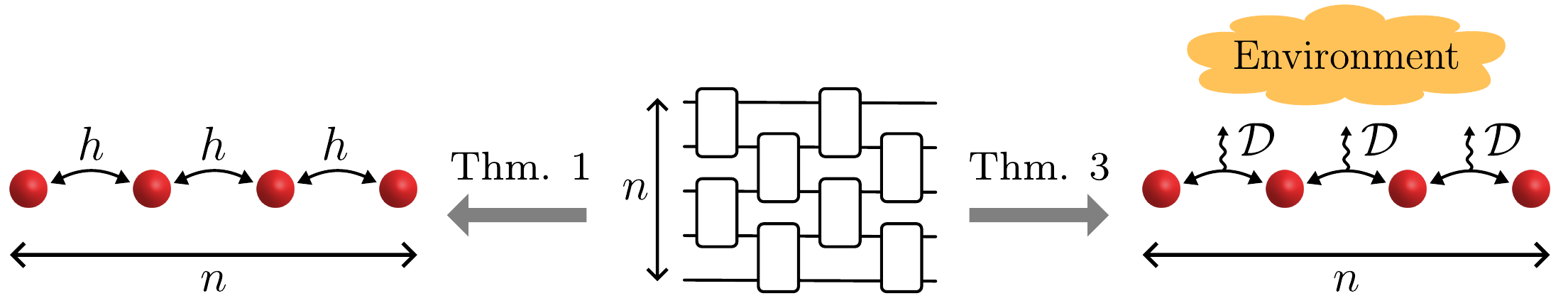}
    \vspace{5pt}
    
    \leftline{\textbf{b.}}
    \includegraphics[width=1.0\linewidth]{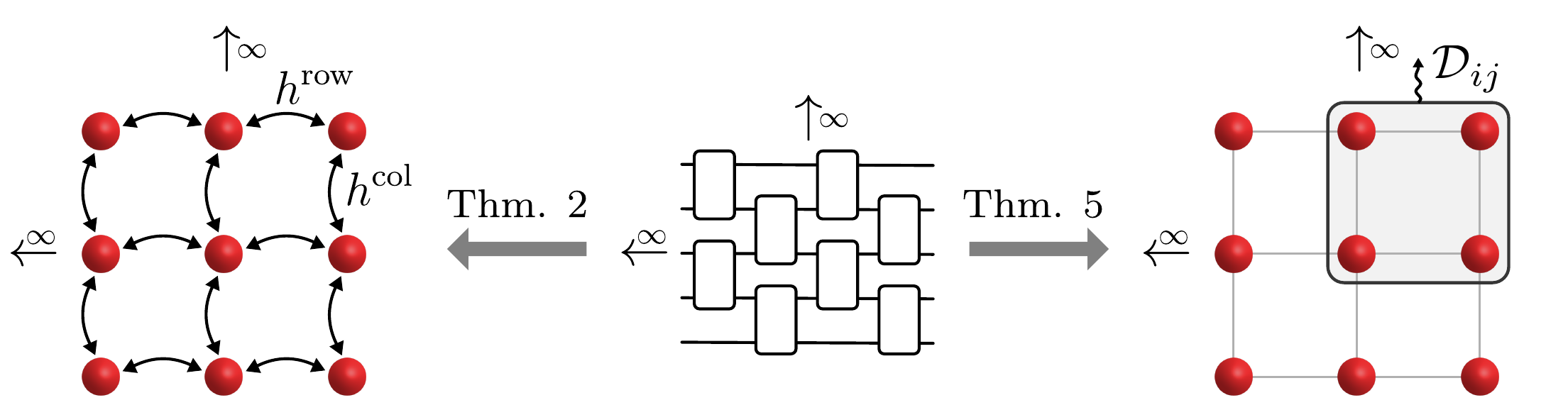}
    \caption{\textbf{Schematic overview of our results.}
    We show reductions from TI circuits to Hamiltonian and Lindbladian problems, up to polynomial overhead.
    \textbf{a.} In the finite setting, we prove that the ground states of TI Hamiltonians and the fixed points of TI Lindbladians can both encode the output of any given TI circuit.
    \textbf{b.} We extend these results to the thermodynamic limit where the computational hardness is defined in terms of the precision to which a given observable can be estimated.
    } 
    \label{fig:overview-of-theorems}
\end{figure}

We now give the precise statement of our results and point the reader to the location of the corresponding proofs. Fig.~\ref{fig:overview-of-theorems} presents an overview of the central results.

Our aim is to formalize the notion of translation invariant quantum computation and to analyze its computational power.  
We consider computational problems in various TI quantum systems\footnote{
Note on boundary conditions:
For open boundaries, we take translation invariance to mean that the same local interaction is applied at every translate in the system, with boundary effects arising only
via the absence of terms beyond the edges. For periodic boundaries, the
interaction is also applied across the boundary. 
Most of our constructions use open boundaries.
An extension of our Hamiltonian construction to periodic boundaries (on odd system sizes) is discussed in Sec.~\ref{sec:TL_spectral_gap} (see also Ref.~\cite{lloyd1993}).
}
and establish complexity-theoretic relations between these. 
The computational problems are each specified by a set of \textit{parameters} which are of fixed size; an \textit{input}, against which the complexity of computing the corresponding \textit{output} is measured; and \textit{promises} which delimit the setup.
We normalize observables $O$ to operator norm $\| O \| \leq 1$.


\subsection{Translation invariant circuits and Hamiltonians}

Let us start by considering the set of tasks that can be solved on a translation invariant quantum computer in polynomial time:

\begin{problem}[] \textsc{Translation Invariant Circuit} \label{prob:TI-circuit}
\\  \textit{Parameters:} A two-qubit unitary gate $U$, a local observable $O$ and
two polynomials $p$, $q$.
\\  \textit{Input:} An integer $n$, representing the number of qubits.
\\  \textit{Promise:} The circuit $\mathcal{U}_n$ consists of $d = p(n)$ layers of the gate $U$ applied in a brickwork pattern
to $n$ qubits, initialized in the all-zero state $\ket{0^{\otimes n}}$ (see Fig.~\ref{fig:circuit_sketch}).
\\  \textit{Output:} An estimate of the expectation value $\langle O \rangle$ on the final state $\mathcal{U}_n \ket{0^{\otimes n}}$ to within precision $\epsilon = 1/q(n)$.
\end{problem}

Note that we require inverse-polynomial precision in the output. This is analogous to standard formulations of the local Hamiltonian problem in QMA~\cite{kitaev2002}, and in our case precisely captures the set of tasks solvable with polynomial-time access to a translation invariant quantum computer.

We expect the Translation Invariant Circuit Problem to be classically hard in the worst case (cf.~related results for sampling~\cite{gao2017, karamchedu2024}, and the limitations encountered in attempts to classically simulate translation invariant dynamics~\cite{czarnik2018, schmitt2022, ariasespinoza2024}) and ask how this relates to the complexity of other forms of translationally invariant quantum computation. 
Thus we consider the class of
computational problems solvable with bounded error by polynomial-depth translation invariant circuits of the form specified in Problem~\ref{prob:TI-circuit}, allowing polynomial-time classical pre- and post-processing.


We compare the TI Circuit Problem with the complexity of adiabatic evolution under local TI Hamiltonians, more specifically with the task of estimating local observables in the ground state of local TI Hamiltonians subject to a polynomially gapped adiabatic-path promise.

\begin{problem}[] \textsc{Translation Invariant Hamiltonian, in 1D} \label{prob:TI-Hamiltonian}
\\  \textit{Parameters:} The local dimension $r$, a two-body Hamiltonian term $h$ acting on neighboring qudits, a local observable $O$ and 
a polynomial $q$.
\\  \textit{Input:} An integer $n$, representing the number of qudits.
\\  \textit{Promise:} The total Hamiltonian is $H_n = \sum_{i=1}^{n-1} h_{i,i+1}$, which acts on a one-dimensional chain of $n$ qudits by applying $h$ to each neighboring pair.
The Hamiltonian $H_n$ has a unique ground state and a spectral gap lower-bounded by $1/\poly(n)$ 
(and there exists a translation invariant Hamiltonian $H_\text{initial}$ whose unique ground state is a known product state, thus easy to prepare, and for which the gap along the path $H(t) = (1-t)H_\text{initial} + t H_n$ is also lower-bounded by $1/\poly(n)$).
\\  \textit{Output:} An estimate of the expectation value $\langle O \rangle$ on the ground state of $H_n$ to within precision $\epsilon= 1/ q(n)$.
\end{problem}

\begin{samepage}
And we show:
\nopagebreak
\begin{theorem} \label{thm:circuit-Ham-finite}
    The  TI Circuit Problem reduces to the TI Hamiltonian Problem in 1D. 
\end{theorem}
\end{samepage}

All reductions shown in this work are Karp reductions. For Thm.~\ref{thm:circuit-Ham-finite} this means that, for any given instance of the TI Circuit Problem, there exists a corresponding instance of the TI Hamiltonian Problem in 1D such that (on any sufficiently large input $n$) the circuit output can be obtained from the Hamiltonian output (on a single corresponding input) using polynomial-time classical postprocessing, with polynomial overhead in system size and inverse precision.
This in particular implies that the 1D TI Hamiltonian Problem is hard for the class of problems that can be efficiently solved with computation on translation invariant quantum circuits. 

The proof of Theorem~\ref{thm:circuit-Ham-finite} is given in Section~\ref{sec:circuit-Ham-map-finite} by explicitly constructing an encoding of any given TI circuit into the ground state of a TI Hamiltonian.
We use the history-state construction \cite{kitaev2002} which produces a ground state that is the uniform superposition of all states in sequential time-steps of the circuit. 
The technical challenge of our proof lies in producing a translation invariant clock mechanism that controls this history-state encoding.
Notably, hardness of higher-dimensional TI Hamiltonian problems follows immediately from Thm.~\ref{thm:circuit-Ham-finite} by choosing the interaction terms such that there exists a one-dimensional subsystem which observes the 1D encoding (see App.~\ref{app:higher-dimensions}).
Let us also emphasize the polynomial spectral gap required in our definition of the TI Hamiltonian Problem. 
(With this gap, one cannot directly apply the results from previous work~\cite{gottesman2009} which provides an indirect circuit-to-Hamiltonian mapping via a Turing machine construction that must count up to the desired circuit-problem in an exponential number of steps.)
Because of the polynomially gapped adiabatic-path promise, Problem~\ref{prob:TI-Hamiltonian} captures exactly the ground states which can be prepared by polynomial-time adiabatic evolution under TI Hamiltonians (see Sec.~\ref{sec:adiabatic-gap}), and thus Thm.~\ref{thm:circuit-Ham-finite} proves that \textit{adiabatic quantum computation in TI systems can encode arbitrary problems in the circuit model of TI computation}, up to polynomial overheads.


In many physical systems, the interesting computational problems regard quantities in the thermodynamic limit. 
Approximations of the TL expectation values in translation invariant systems can be achieved by computing expectation values on finite-sized sub-patches of the TL system. If the best classical and quantum algorithms both used this method, then we could simply compare the respective computational cost for finite-sized systems and apply Theorem~\ref{thm:circuit-Ham-finite}. However, there may be some algorithms that directly compute the TL expectation values without modeling finite-sized patches (e.g.~\cite{fawzi2024}). 
Such cases require a theory of computation in the TL, which we will now discuss.

To this end, we consider the problem of computing an expectation value in the thermodynamic limit of a translation invariant circuit. 
When the system size is taken to infinity, it can no longer constitute the input
with respect to which we analyze the scaling of computational hardness.
What remains is just a single number, the TL of an expectation value, and we follow Refs.~\cite{aharonov2022, watson2022} in defining the computational problem whose input is the \textit{precision} to which this is approximated:

\begin{problem}[] \textsc{Translation Invariant Circuit in the Thermodynamic Limit} \label{prob:TI-circuit-TL}
\\  \textit{Parameters:} A two-qubit unitary gate $U$ and a local observable $O$ with algebraic matrix entries, and a monotonically increasing sequence $(n_i)_{i \in \mathbb{N}}$ with certain computability properties (see App.~\ref{app:TL-of-circuit}).
\\  \textit{Input:} A precision $\epsilon > 0$.
\\  \textit{Promise:} For a system of $n$ qubits, let $\mathcal{U}_n$ be the circuit where $U$ is applied in a brickwork pattern for $n$ rounds to the initial state $\ket{0^{\otimes n}}$. 
The quantities of interest are the expectation values $\langle O \rangle_{U, n_i}$ of $O$ on system sizes $(n_i)$.
\\  \textit{Output:}
An estimate of the sequence $\left( \frac{1}{n_i^2} \langle O \rangle_{U, n_i} \right)$ to within absolute precision $\epsilon$ in each entry.
Note that since $| \langle O\rangle_{U, n_i} | \leq 1$ it suffices to report the entries with $n_i \leq 1 / \sqrt{\epsilon}$ and take all remaining entries to be zero within this precision.
\\ (\textit{Variant:}
If $O$ has a well-defined thermodynamic limit
    $$
        \langle O \rangle_{U, \text{TL}} 
        = \lim_{n \mapto \infty} \langle O \rangle_{U, n}
        = \lim_{n \mapto \infty} \bra{0^{\otimes n}} \mathcal{U}_n^\dagger \, O \, \mathcal{U}_n \ket{0^{\otimes n}} .
    $$
and the finite-size values converge effectively, i.e. $|\langle O \rangle_{U, n} - \langle O \rangle_{U, \text{TL}}| \leq 1/\poly(n)$,
then we may drop the parameter $(n_i)_{i \in \mathbb{N}}$ and instead request the output to be an estimate of $\langle O \rangle_{U, \text{TL}}$ to within precision $\epsilon$.)
\end{problem}

The finite-size circuit-to-Hamiltonian encoding above cannot be carried over to this setting directly, 
because the thermodynamic limit of the Hamiltonian constructed in the proof does not have a well-defined unique ground state.
In fact, it is generally non-trivial to define ground states in the thermodynamic limit, and so we instead choose some observable whose limit is well-defined and study the problem of approximating this observable's expectation value.
The specific observable we use is the ground state energy density in the thermodynamic limit of the Hamiltonian:

\begin{problem}[] \textsc{2D Translation Invariant Ground State Energy Density (TI-GSED)} \label{prob:TI-Hamiltonian-TL}
\\  \textit{Parameters:} The local dimension $r$ and two-body Hamiltonian terms $h^\text{row}$, $h^\text{col}$ acting on neighboring qudits.
\\  \textit{Input:} A precision $\epsilon > 0$.
\\  \textit{Promise:} For a system on an $n \times n$ square lattice, let $H_n$ be the Hamiltonian resulting from applying $h^\text{row}$ and $h^\text{col}$ to each pair of neighboring qudits in horizontal and vertical directions. 
The Hamiltonian $H_n$ has a unique ground state and its spectral gap is lower-bounded by $1/\poly(n)$ (and there exists a translation invariant adiabatic path to prepare its ground state 
in time $\poly(n)$, as in Problem~\ref{prob:TI-Hamiltonian}).
Let $\lambda_0(H_n)$ be the ground state energy of $H_n$. The quantity of interest is the ground state energy density in the thermodynamic limit
\begin{equation*}
    \alpha_0 := \lim_{n \mapto \infty} \frac{\lambda_0(H_n)}{n^2} .
\end{equation*}
\textit{Output:} An estimate of the ground state energy density $\alpha_0$ to within precision $\epsilon$.
\end{problem}


We relate the TI circuit and Hamiltonian problems in the thermodynamic limit via:

\begin{theorem} \label{thm:circuit-Ham-TL}
    The TI Circuit Problem in the thermodynamic limit reduces to the 2D TI Ground State Energy Density Problem. 
\end{theorem}

The proof is presented in Sec.~\ref{sec:circuit-Ham-map-TL}.
It relies on ideas from Refs.~\cite{cubitt2015, aharonov2022, watson2022} that the thermodynamic limit of the circuit's expectation values can be embedded in a fixed, two-dimensional TI Hamiltonian which contains finite-sized circuit encodings on increasingly large chains. 
The required aperiodic structure for this embedding is enforced by using the Robinson tiling~\cite{robinson1971} in a separate layer of the Hilbert space.
As discussed in the introduction, the difference from previous works \cite{aharonov2022, watson2022} on complexity in the TL of TI Hamiltonians is that we show a polynomial-time reduction that concerns TI versions of the usual quantum complexity classes. 
Furthermore, we have phrased the computational problems in the physically relevant context of estimating measurable quantities in the thermodynamic limit rather than encoding a single-bit decision problem. Because of this, extra care is required for ensuring that all relevant bits of the circuit's expectation value estimate are actually \textit{extractable} from the Hamiltonian's ground state energy density. 


\subsection{Translation invariant dissipative computation}

In Sec.~\ref{sec:open-quantum-sys}, we then turn our attention to the computational complexity of open quantum systems and study the complexity of approximating the fixed point of a translation invariant Lindbladian.

Any physical implementation of a quantum computer is unavoidably coupled to an environment.
While such coupling is typically regarded as an adversary of the precise control and coherence required for useful quantum computation,
carefully engineered dissipation can also be exploited to
drive a system towards a desired steady state that encodes the solution to a computational problem~\cite{verstraete2009}.
This approach is particularly interesting because of its potential for inherent stability, as the dissipative dynamics can passively correct errors by removing entropy. 
Initial work showed that a master equation can simulate any quantum circuit with polynomial overhead, though it relied on geometrically non-local interactions via a global clock register~\cite{verstraete2009}. 
The dissipative circuit encoding was subsequently adapted to the geometrically local setting where ensuring efficient convergence to the correct computation subspace, i.e. to the space of valid clock configurations, necessitates a non-trivial analysis of the Lindbladian's mixing time~\cite{kashyap2025}. 
Some relevant intuition can also be gained from the implementation of measurement-based (one-way) quantum computation in dissipative systems, detailed in Ref.~\cite{kastoryano2013} which presents dissipative gadgets for precisely timing a sequence of operations with a time-independent Lindbladian.

Let us start with the basic definitions.
We consider a generic open quantum system wherein the evolution of the state $\rho(t)$ is given by a master equation $\dot{\rho} = \mathcal{L}(\rho)$ with Lindbladian $\mathcal{L}(\rho) = -i \left[ H, \rho \right] + \sum_\alpha \mathcal{D}_{L_\alpha}(\rho) $, specified by a Hamiltonian $H$ and a set of jump operators $\{ L_\alpha \}$.
$\mathcal{D}_{L_\alpha}$ is the dissipative superoperator
$\mathcal{D}_{L_\alpha}(X) = L_\alpha X L_\alpha^\dagger - \frac{1}{2} \left\{ X, L_\alpha^\dagger L_\alpha \right\}$.
By convention, all superoperator norms in this work are diamond norms.
Suppose that the system relaxes to a unique fixed point $\sigma_\wavyL$, so that the expectation value of any operator $O$ converges to 
$
    \langle O \rangle_{\sigma_\wavyL} 
    = \Tr(O \sigma_\wavyL) 
    = \lim_{t \mapto \infty}  \Tr(O \e^{\mathcal{L} t} \rho) 
$ 
for any initial state $\rho$.

\begin{definition}
    The system is called \textit{rapid mixing} if there exists a positive constant $\gamma$ such that the relation
    $
        \left|\Tr(O \sigma_{\mathcal{L}}) - \Tr(O \e^{\mathcal{L} t} \rho) \right| 
        \leq \poly(n_O) \, \e^{- \gamma t} 
    $
    holds for any initial state $\rho$ and any observable $O$ with finite support, where $n_O$ is the number of sites in the support, and with all constants independent of size (cf.\ Ref.~\cite{lucia2015}).
\end{definition}
This means that the system converges exponentially fast to its fixed point (logarithmic mixing time).
For our constructions, we use a weaker mixing condition, with size-dependence in the exponential:
\begin{definition}
    We call a family of Lindbladians $\{\mathcal{L}_n\}$ \textit{fast mixing} if there exist $\gamma(n) = 1/\poly(n)$ and $c(n) = \bigO(\exp(n))$ such that
    \begin{equation} \label{eqn:fast-mixing-definition}
        \left|\Tr(O \sigma_{\mathcal{L}_n}) - \Tr(O \e^{\mathcal{L}_n t} \rho) \right| 
        \leq c(n) \, \e^{- \gamma(n) t} 
    \end{equation}
    for all initial states $\rho$, all times $t>0$ and all observables $O$ on system size $n$. 
\end{definition}
On a fixed size this intuitively still corresponds to efficient mixing time, but now the parameters (and thus also the related stability statements, see Sec.~\ref{sec:lindblad-stability}) depend on the size $n$. 
(Note: If the local Hilbert space contains an auxiliary register that is excluded from the observables of interest, such as the token workspace in Sec.~\ref{sec:tiling-lindbladian}, then uniqueness of the fixed point and Eqn.~\ref{eqn:fast-mixing-definition} are only required for the reduced state of the remaining registers.)
Aside from being the preparation time to arrive at the system's steady state, the mixing time is also interesting because of its relation to the fixed point stability \cite{lucia2015, cubitt2015a}. 

We are interested in the complexity that can be embedded in the fixed points of fast mixing, translationally invariant open quantum systems:
\begin{problem}[] \textsc{Translation Invariant Lindbladian, in 1D} \label{prob:TI-Lindbladian}
\\  \textit{Parameters:} The local dimension $r$, a set of jump operators $\left\{ L^\alpha \right\} $ acting on neighboring qudits, a local observable $O$ and 
a polynomial $q$.
\\  \textit{Input:} An integer $n$, representing the number of qudits.
\\  \textit{Promise:} The total Lindbladian 
$\mathcal{L}_n = \sum_{i=1}^{n-1} \mathcal{D}_{{i,i+1}}$ 
is the sum of dissipators $\mathcal{D}_{{i,i+1}} = \sum_\alpha \mathcal{D}_{L^\alpha_{i,i+1}}$ each corresponding to the jump operators $\left\{ L^\alpha \right\}$ acting on a neighboring pair $(i,i+1)$.
The system has a unique fixed point $\sigma_{\mathcal{L}_n}$, and is fast mixing.
\\  \textit{Output:} An estimate of the expectation value $\langle O \rangle_{\sigma_{\mathcal{L}_n}}$ on the fixed point $\sigma_{\mathcal{L}_n}$, to within precision $\epsilon = 1/q(n)$.
\end{problem}

In Sec.~\ref{sec:circuit-to-Lindblad-finite} we show 
that dissipative quantum computation in TI systems is at least as powerful as computation with translation invariant quantum circuits:


\begin{theorem} \label{thm:circuit-Lindblad-finite}
    The TI Circuit Problem reduces to the one-dimensional TI Lindbladian Problem. 
    %
    %
\end{theorem}

As before, we prove this via a translation invariant circuit encoding. While many components can be adapted from our construction in the Hamiltonian case and from known translationally variant circuit-to-Lindbladian maps, the dissipative setting introduces some technical challenges in the mixing time analysis, in particular regarding the computational question in the thermodynamic limit which we analyze in Sec.~\ref{sec:circuit-to-Lindblad-TL}. We define:

\begin{problem}[] \textsc{2D Translation Invariant Lindbladian in the Thermodynamic Limit} \label{prob:TI-Lindbladian-TL}\nopagebreak[1]
\\  \textit{Parameters:} The local dimension $r$, a set of jump operators $\left\{ L^{\alpha} \right\} $ each acting on $2\times 2$ blocks of neighboring qudits
and a local observable $O$.
\\  \textit{Input:} A precision $\epsilon > 0$.
\\  \textit{Promise:} On the open $n \times n$ square lattice, the Lindbladian $\mathcal{L}_n = \sum_{i,j=1}^{n-1} \mathcal{D}_{ij}$ is the sum of the dissipators 
$\mathcal{D}_{ij} = \sum_\alpha \mathcal{D}_{L^{\alpha}_{((i,j),(i,j+1),(i+1,j),(i+1,j+1))}}$
that result from applying the jump operators $L^\alpha$ to $2\times 2$ neighborhoods on the lattice.
$\mathcal{L}_n$ has a unique fixed point $\sigma_{n}$.
The system is fast mixing and has a well-defined thermodynamic limit $\displaystyle \langle O \rangle_\infty = \lim_{n \mapto \infty} \langle O \rangle_{\sigma_{n}}$ to which the finite-size values converge effectively, $| \langle O \rangle_{\sigma_{n}} - \langle O \rangle_\infty | \leq 1/\poly(n)$.
\\  \textit{Output:} An estimate of the expectation value $\langle O \rangle_\infty$ to within precision $\epsilon$.
\end{problem}

For a well-defined thermodynamic limit we again utilize the aperiodic pattern produced by the Robinson tiles. It is necessary to construct an efficient correction procedure to remove tiling faults. We first prove (Sec.~\ref{sec:tiling-lindbladian}):
\begin{proposition} \label{prop:dissipative-tiling}
    There exists a set of jump operators $\left\{ L^{\alpha} \right\}$ on blocks of neighboring qudits
    generating a uniform family of translation invariant Lindbladians 
    $\mathcal{L}_n$ 
    on the open two-dimensional square grid such that:
    \begin{enumerate}
        \item The local Hilbert space contains a tile register corresponding to the Robinson tiles defined in Fig.~\ref{fig:Robinson-tiling}.
        \item The unique fixed point $\sigma_n$ of the tile registers on system sizes $n = 2^m -1$, $m \geq 2$, is given by the Robinson tiling state with the aperiodic structure depicted in Fig.~\ref{fig:Robinson-tiling}.c.
        \item $\{ \mathcal{L}_n \}$ is fast mixing.
    \end{enumerate}
\end{proposition}

With this proposition, we then proceed in a similar fashion as before and superimpose one-dimensional finite-sized circuit encodings on the edges of the aperiodic tiling structure. This yields a TI Lindbladian construction:
\begin{theorem} \label{thm:circuit-Lindblad-TL}
    The TI Circuit Problem in the thermodynamic limit reduces to the 2D TI Lindbladian Problem in the thermodynamic limit. 
\end{theorem}

Moreover, in the dissipative setting we find that aperiodic structures can be generated even in \textit{one-dimensional} systems with TI, local interactions. We outline a possible construction for this in Sec.~\ref{sec:dissipative-1d-aperiodic} and note that it implies an extension of Prop.~\ref{prop:dissipative-tiling} and Thm.~\ref{thm:circuit-Lindblad-TL} to Lindbladians on a one-dimensional chain of qudits.

\subsection{Undecidability}

Our efficient dissipative engineering schemes for aperiodic structures via Prop.~\ref{prop:dissipative-tiling} further allow us to extend known results of undecidability for properties of TI Hamiltonians~\cite{cubitt2015, bausch2020} to open quantum systems. Specifically, we construct translation invariant Lindbladians whose fixed points feature an ensemble of Turing machines operating on various tape lengths and deduce via the halting problem that the fast mixing property of these systems is computationally undecidable (Sec.~\ref{sec:lindblad-undecidability}):

\begin{theorem} \label{thm:undecidability}
    There exists a constant local dimension such that there is no algorithm that, given the finite local description of a translation invariant family of Lindbladians on a 2D square lattice or a 1D chain with that local dimension, decides whether the family is fast mixing.
\end{theorem}

\subsection{Noisy implementations}

The circuit encoding Lindbladians can perform quantum computation that is robust to errors because the convergence to the fixed point happens regardless of the initial state and of small disturbances during the computation sequence. Such errors are modeled by a perturbation on the Lindbladian that captures all imperfections in the design. 
We define a \textit{bounded, local perturbation} to be any superoperator $\mathcal{N} = \sum \mathcal{N}_\alpha$ whose terms $\mathcal{N}_\alpha$ are local and of bounded strength $\norm{\mathcal{N}_\alpha} 
\leq 1$, with at most a constant number of terms acting on any given site, and assume $\mathcal{L}_n + \delta \mathcal{N}$ remains a valid Lindbladian.
For perturbations $\delta \mathcal{N}$ whose strength $\delta$ is small enough that errors occur on a timescale slow compared to the encoding sequence, the relation~\cite{lucia2015, cubitt2015a} between mixing time and fixed point stability yields:

\begin{theorem} \label{thm:stability}
    The circuit-encoding Lindbladians $\{\mathcal{L}_n\}$ of Thm.~\ref{thm:circuit-Lindblad-TL} are stable with respect to errors in the following sense:

    There exist constants $a,b > 0$ and a function $f(\delta, n) = \bigO(n^{-a} + \delta n^b)$  such that, 
    for all local observables $O$ 
    and all bounded local perturbations $\mathcal{N}$
    we have
    \begin{equation} \label{eqn:Lindbladian-stability-bound}
        \left| 
            \langle O \rangle_\infty
            -
            \Tr( O \rho_{\delta, n}(t) ) 
        \right|
        < f(\delta, n)
    \end{equation}
    where $\rho_{\delta, n} (t) = \e^{(\mathcal{L}_n+\,\delta\, \mathcal{N}) t} \rho $ is the time-evolution of an arbitrary initial state $\rho$ on size $n$ for time $t \geq \poly(n)$ under $\mathcal{L}_n+\,\delta \cdot \mathcal{N}$. The perturbation strength $\delta$ controls the local noise.
    $\displaystyle \langle O \rangle_\infty 
    = \lim_{n \mapto \infty} \Tr( O \sigma_{\mathcal{L}_n})
    $ 
    denotes the thermodynamic limit expectation value in the unperturbed fixed points.

    The two terms of $f$ bound the finite-size error and the noise accumulated during convergence, respectively. Eqn.~\ref{eqn:Lindbladian-stability-bound} implies that, given any noise strength $\delta$, we can choose a $\delta$-dependent system size $n_\delta = \Theta\left(\delta^{-1/(a + b)}\right)$ such that the thermodynamic limit of any local observable $O$ can be approximated to precision $\bigO(\delta^c)$, with $c = a/(a+b) > 0$, by evolving for time $t = \poly(1/\delta)$ on size $n_\delta$ in the presence of noise.
\end{theorem}

The proof of Thm.~\ref{thm:stability} is given in Sec.~\ref{sec:lindblad-stability}.
We note that for any fixed local unitary the family of Lindbladians which encodes the corresponding translation invariant circuits in the thermodynamic limit has interaction terms that are independent of $n$.
Our results therefore provide a \textit{fixed} computational problem that becomes superpolynomially hard on classical computers when the \textit{precision} of the output estimating the TL is scaled up, 
assuming translation invariant quantum circuits are not in BPP.
This same computational problem is further shown (by Thms.~\ref{thm:circuit-Lindblad-TL} and \ref{thm:stability}) to be solvable in polynomial time on a translation invariant dissipative quantum computer that tolerates error rates polynomial in the target precision $\epsilon$.
In our opinion, this constitutes a non-trivial advance in the study of quantum advantage where up to now only \textit{$\delta$-dependent} sequences of such problems were known (i.e.\ the Lindblad interactions had to change with the precision), see Refs.~\cite{trivedi2024, kashyap2025}. 
(In the translationally variant setting, we note that one could alternatively define a fixed problem in terms of estimating the weighted average of the problem outputs in a given input-dependent sequence so that each size contributes at a respective precision.)


In Sec.~\ref{sec:conclusion} we further discuss some potential stronger stability statements in which the noise term of Eqn.~\ref{eqn:Lindbladian-stability-bound} no longer grows with $n$. This would mean that the system size would no longer have to be matched to the noise strength, and the classical hardness of the maximal problem solvable on a given quantum computing platform would directly scale with a polynomial in the platform's error rate, independently of the number of qubits.

\section{Complexity of translation invariant Hamiltonians}

\subsection{TI Circuit-to-Hamiltonian map} \label{sec:circuit-Ham-map-finite}

Let us start with constructing a map from the TI Circuit Problem to the TI Hamiltonian Problem. 
This establishes that an oracle for the latter problem can be used to solve the former with only a polynomial overhead, thereby proving Theorem~\ref{thm:circuit-Ham-finite}. 

\subsubsection{Preliminaries}

Our results build on the circuit encoding technique of Ref.~\cite{kitaev2002} so we start here by reviewing the basic ideas.


Consider a quantum circuit given by a sequence of gates acting on a line of qubits in a sequential pattern. The output of this circuit can be encoded in a Hamiltonian whose ground state is equal to the \textit{history state} that is a uniform superposition of all states where the first register holds the state of the circuit at time $t$ and the second register represents the computation clock, i.e. the number of gates applied until that point. Because we are given the gate $U_t$ acting at the $t^\text{th}$ computation step, we can construct constraints in the Hamiltonian that ensure the correct propagation and restrict to the desired subspace. We cite this result as a Lemma:

\begin{lemma}[proven in Ref.~\cite{kitaev2002}] \label{lem:history-state}
    Suppose we are given a sequence of unitary operators $U_1, \hdots, U_{T}$.
    Let $H = H_\mathrm{prop} + H_\mathrm{penalty}$ be the Hamiltonian acting on a space of $n$ qubits and a $(T+1)$-dimensional clock register with
    \begin{align*}
        H_\mathrm{prop} =
        \frac{1}{2}  \sum_{t=1}^{T} \big( &- U_t \otimes \ketbra{t}{t-1} - U_t^\dagger \otimes \ketbra{t-1}{t} 
        \\ &\quad + I \otimes \ketbra{t}{t} + I \otimes \ketbra{t-1}{t-1} \big)
    \end{align*}
    and
    $$ 
        H_\mathrm{penalty} = \sum_{i = 1}^n \Pi_i^1 \otimes \ketbra{0}{0}
    $$
    where $\Pi_i^1$ is the projection onto $\ket{1}$ at site $i$.
    Then the history state
    \begin{equation} \label{eqn:history_state}
        \ket{\psi} = \frac{1}{\sqrt{T+1}} \sum_{t=0}^{T} \ket{\psi_t} \otimes \ket{t}
    \end{equation}
    with $\ket{\psi_t} = U_t \hdots U_1 \ket{0^{\otimes n}}$
    is the unique ground state of $H$ and has energy $0$.
\end{lemma}

In our proofs, the clock register will be encoded in the spatial structure of the state in order to conform to the restriction of geometric locality and translational invariance.

\subsubsection{Proof overview for Theorem 1}

Extending the geometrically local construction from Ref.~\cite{aharonov2009} to the translation invariant case requires modifying its clock mechanism. In the referenced paper, the clock register is implemented via a fixed partition of the chain into blocks of length $n$. This structure breaks translation invariance, and it is non-trivial to construct such a partition within a TI system in polynomial time.

We note, however, that the block structure is merely necessary to ensure that the current time is \textit{locally} accessible at each site. 
For our case, the same gate is applied uniformly at all steps of the computation and so time can be encoded in the \textit{global} structure of the state without local knowledge of it. We can put a clock marker in the system that slowly, i.e. with one step per round, moves from one edge of the chain to the other (\textit{one-hot encoding}). This is similar to how time is encoded in the QTM to Hamiltonian map in Ref.~\cite{gottesman2009} (see also Ref.~\cite{ippoliti2026}).



The Hamiltonian encoding a TI Circuit on $n$ qubits will act on a line of $n+2$ qudits. 
The local Hilbert space at each site has $r$ basis states:
Part of the local state (the `data') denotes the state on one qubit in the circuit. The remainder of the qudit state is used to produce a clock track that controls the application of gates to the data.
The possible states and notation of the clock track are shown in Fig.~\ref{fig:clock_states}.

\begin{figure}[tb]
\fbox{
\begin{minipage}{0.9\linewidth}
    \justifying \normalsize
    \vspace{0.5\abovedisplayskip}
    \noindent \textsc{edge states} ("\textsc{brackets}"): 
    \begin{align*}
        &\leftedge = \text{left edge} \\
        &\rightedge = \text{right edge}
    \end{align*}

    \noindent \textsc{pointer states}:
    \begin{align*}
        &\initright = \text{rightwards during initial round} \\
        &\initleft = \text{leftwards during initial round} \\
        &\runnerR = \text{rightwards during circuit execution} \\
        &\runnerL = \text{leftwards during circuit execution}
    \end{align*}

    \noindent \textsc{waiting states}:
    \begin{align*}
        \blankL &= \text{to the left of the pointer} \\
        \blankR &= \text{to the right of the pointer}
    \end{align*}

    \noindent \textsc{clock marker}:
    \begin{quote}
        Variant of the $\initright, \runnerR, \blankL, \blankR$ states whose position denotes the number of rounds performed. It is indicated by a clock marker $\clock \displaystyle$ on top of the state, i.e.~$\clockon{\initright}, \clockon{\runnerR}, \clockon{\blankL}, \clockon{\blankR}$. 
    \end{quote}

    \noindent \textsc{dot markers}: 
    \begin{quote}
        To ensure that there is exactly one clock marker in the chain, we introduce two variants of the unmarked pointer and waiting states, that differentiate whether the site is to the left or to the right of the clock marker. We denote this by one dot (right of the clock marker) or two dots (left of the clock marker) on top of the state symbol, for example
        $\dot{\blankL}, \ddot{\blankL}, \dot{\runnerR}, \ddot{\runnerR}$.
        Since the dots change only across the clock marker, they can be checked locally.
    \end{quote}
    \vspace{0 pt}

\end{minipage}
}
\caption{\textbf{States of the clock track.} The full Hilbert space of our system is a tensor product of the data space (local $\mathbb{C}^2$) and the clock space. In this Figure, we define a symbolic representation of the global clock that controls the application of gates on the data qubits. 
Each phase of the computation sequence has a specific pointer moving across the system that demarcates the currently active site. A clock marker is used for keeping track of the number of rounds performed in the circuit execution phase.
}
\label{fig:clock_states}
\end{figure}

We construct a Hamiltonian $$H_\text{prop} + H_\text{penalty} + H_\text{bracket}$$ that includes only translation invariant nearest-neighbor interactions between $r$-dimensional particles on a line and whose ground state is equal to the history state from Eqn.~\ref{eqn:history_state}. 

\begin{figure*}[tb]
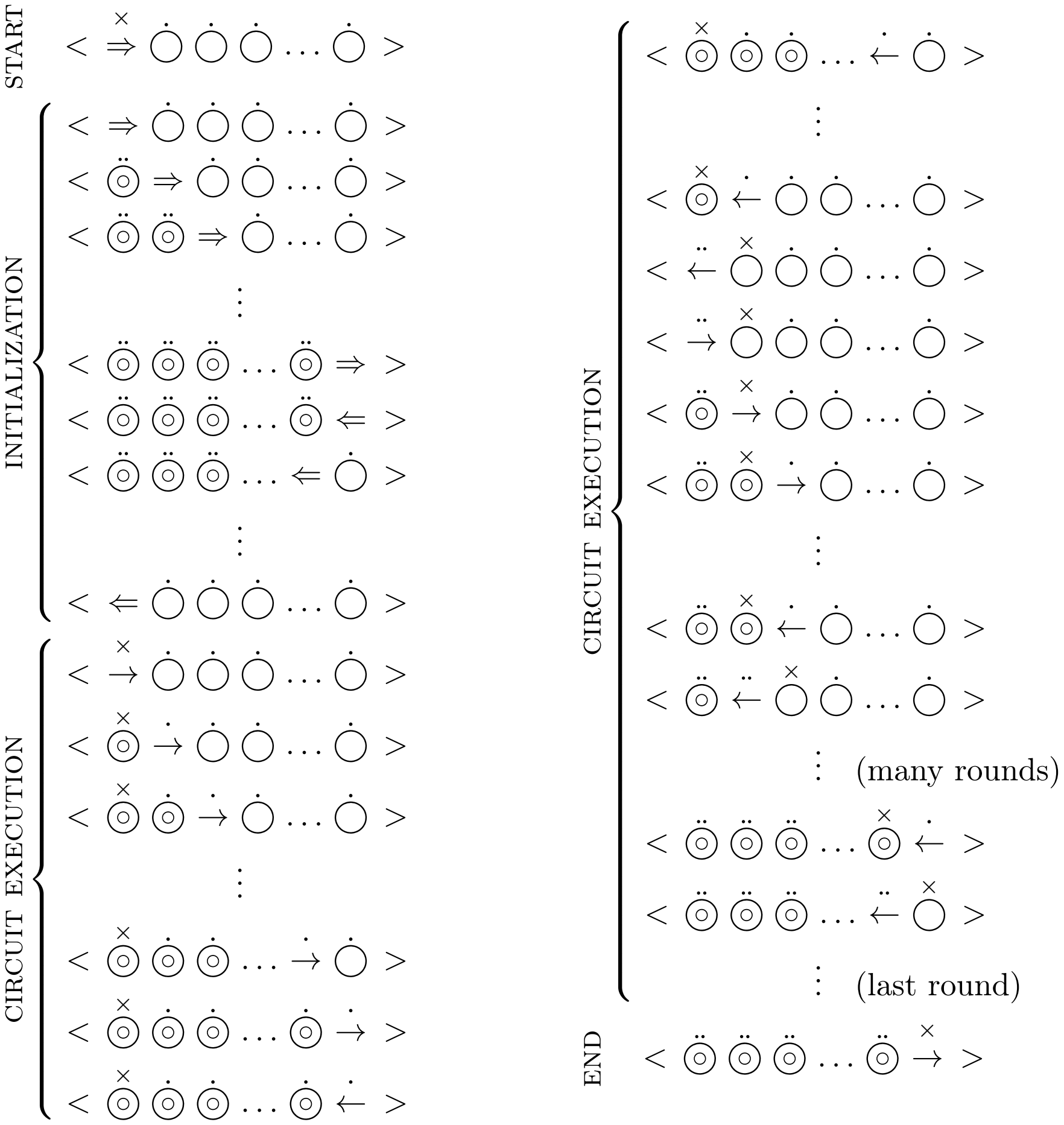

\normalsize \centering
\begin{minipage}[t]{0.48\textwidth}
\noindent
\begin{align*}
    \rotatebox[origin=c]{90}{\textsc{start}} & \quad
    \leftedge \clockon{\initright}
    \dot{\blankR} \dot{\blankR} \dot{\blankR} \hdots \dot{\blankR} \rightedge
\\
\rotatebox[origin=c]{90}{\textsc{initialization}} & \left\{
\begin{aligned} 
    \leftedge \initright \dot{\blankR} \dot{\blankR} & \dot{\blankR} \hdots \dot{\blankR} \rightedge
    \\  \leftedge \ddot{\blankL} \initright \dot{\blankR} &\dot{\blankR} \hdots \dot{\blankR} \rightedge
    \\  \leftedge \ddot{\blankL} \ddot{\blankL} \initright &\dot{\blankR} \hdots \dot{\blankR} \rightedge
    \\  & \vdots
    \\  \leftedge \ddot{\blankL} \ddot{\blankL} \ddot{\blankL} &\hdots \ddot{\blankL} \initright \rightedge
    \\  \leftedge \ddot{\blankL} \ddot{\blankL} \ddot{\blankL} &\hdots \ddot{\blankL} \initleft \rightedge
    \\  \leftedge \ddot{\blankL} \ddot{\blankL} \ddot{\blankL} &\hdots \initleft \dot{\blankR} \rightedge
    \\  & \vdots
    \\  \leftedge \initleft \dot{\blankR} \dot{\blankR} &\dot{\blankR} \hdots \dot{\blankR} \rightedge
\end{aligned} \right.
\\
\rotatebox[origin=c]{90}{\textsc{circuit execution}} & \left\{
\begin{aligned} 
    \leftedge \clockon{\runnerR} \dot{\blankR} \dot{\blankR} &\dot{\blankR} \hdots \dot{\blankR} \rightedge
    \\  \leftedge \clockon{\blankL} \dot{\runnerR} \dot{\blankR} &\dot{\blankR} \hdots \dot{\blankR} \rightedge
    \\  \leftedge \clockon{\blankL} \dot{\blankL} \dot{\runnerR} &\dot{\blankR} \hdots \dot{\blankR} \rightedge
    \\  & \vdots
    \\  \leftedge \clockon{\blankL} \dot{\blankL} \dot{\blankL} &\hdots \dot{\runnerR} \dot{\blankR} \rightedge
    \\  \leftedge \clockon{\blankL} \dot{\blankL} \dot{\blankL} &\hdots \dot{\blankL} \dot{\runnerR} \rightedge
    \\  \leftedge \clockon{\blankL} \dot{\blankL} \dot{\blankL} &\hdots \dot{\blankL} \dot{\runnerL} \rightedge
\end{aligned} \right.
\end{align*}
\end{minipage}
\begin{minipage}[t]{0.48\textwidth}
\begin{align*} 
    \rotatebox[origin=c]{90}{\textsc{circuit execution}} & \left\{
\begin{aligned} 
    \leftedge \clockon{\blankL} \dot{\blankL} \dot{\blankL} &\hdots \dot{\runnerL} \dot{\blankR} \rightedge
    \\  & \vdots
    \\  \leftedge \clockon{\blankL} \dot{\runnerL} \dot{\blankR} &\dot{\blankR} \hdots \dot{\blankR} \rightedge
    \\  \leftedge \ddot{\runnerL} \clockon{\blankR} \dot{\blankR} &\dot{\blankR} \hdots \dot{\blankR} \rightedge
    \\  \leftedge \ddot{\runnerR} \clockon{\blankR} \dot{\blankR} &\dot{\blankR} \hdots \dot{\blankR} \rightedge
    \\  \leftedge \ddot{\blankL} \clockon{\runnerR} \dot{\blankR} &\dot{\blankR} \hdots \dot{\blankR} \rightedge
    \\  \leftedge \ddot{\blankL} \clockon{\blankL} \dot{\runnerR} &\dot{\blankR} \hdots \dot{\blankR} \rightedge
    \\  & \vdots
    \\  \leftedge \ddot{\blankL} \clockon{\blankL} \dot{\runnerL} &\dot{\blankR} \hdots \dot{\blankR} \rightedge
    \\  \leftedge \ddot{\blankL} \ddot{\runnerL} \clockon{\blankR} &\dot{\blankR} \hdots \dot{\blankR} \rightedge
    \\  & \vdots \quad \text{(many rounds)}
    \\  \leftedge \ddot{\blankL} \ddot{\blankL} \ddot{\blankL} &\hdots \clockon{\blankL} \dot{\runnerL} \rightedge
    \\  \leftedge \ddot{\blankL} \ddot{\blankL} \ddot{\blankL} &\hdots \ddot{\runnerL} \clockon{\blankR} \rightedge
    \\  & \vdots \quad \text{(last round)}
\end{aligned} \right.
\\  \rotatebox[origin=c]{90}{\textsc{end}} & \quad \leftedge \ddot{\blankL} \ddot{\blankL} \ddot{\blankL} \hdots \ddot{\blankL} \clockon{\runnerR} \rightedge
\end{align*}
\end{minipage}
\vspace{5pt}
\caption{
    \textbf{Evolution of the clock track.} Read column-wise from top to bottom.
    Each line shows the state of the clock register at one point in the computation sequence. The transitions can be specified by a set of translation invariant transition rules that act only on pairs of adjacent sites. 
    When supplemented with the appropriate action on the data qubits, these rules yield a translation invariant, nearest-neighbor Hamiltonian with the desired circuit encoding in the ground state.
}
\label{fig:transition_sequence}
\end{figure*}

The terms in $H_\text{prop}$ ensure propagation of the state according to the TI circuit with gate $U$. We will specify a \textit{transition sequence} corresponding to the time-evolution of the circuit state
$ \ket{\psi_0} \ket{0} \to \ket{\psi_1} \ket{1} \to ... \to \ket{\psi_T} \ket{T}  $, where each transition follows from a set of local rules. 
On the Hamiltonian level, a \textit{transition rule} from state $ab$ to state $cd$ (denoted $ab \to cd$) corresponds to a term
\begin{equation} \label{eqn:transition_term_in_Ham}
    \frac{1}{2} \left(  -\ketbra{ab}{cd} - \ketbra{cd}{ab} + \ketbra{ab}{ab} + \ketbra{cd}{cd} \right).
\end{equation}
As a result, any zero-energy eigenstate that includes a configuration with neighboring particles in state $a,b$ at some point along the line must also include an equal-amplitude configuration that is identical except for replacing $a,b$ with $c,d$ on this pair of particles (see Lemma~\ref{lem:history-state}). Despite these Hamiltonian terms being symmetric, we choose to denote them with forward and backward time direction as $ab \to cd$. We will ensure that in the relevant subspace, there is at most one transition rule applicable in the forward direction and at most one applicable in the backward direction. Thus we can think about the transitions as a sequence of states.

In addition to the correct propagation of the clock via transition rules we also need to ensure that the ground state is nondegenerate and that the transition sequence starts in the correct initial state. This is implemented in the $H_\text{penalty}$ Hamiltonian which consists of terms 
\begin{equation*}\ketbra{ab}{ab} \end{equation*}
that give an energy penalty to any configuration that includes two neighboring particles in state $a,b$.  We can thereby put energy constraints on any locally-detectable undesired state.

Lastly, terms in $H_\text{bracket}$ are used to enforce special bracket-states at the edges of the system.

\subsubsection{Evolution of the clock track}

We first describe the sequence produced on the clock part of the state.
It starts in the state
\begin{equation} \label{eqn:initial-clock-state}
    \leftedge \clockon{\initright} \dot{\blankR} \dot{\blankR} \dot{\blankR} \hdots \dot{\blankR} \rightedge 
\end{equation}
and goes through an initialization round after which we have the state
\begin{equation*}
    \leftedge \clockon{\runnerR} \dot{\blankR} \dot{\blankR} \dot{\blankR} \hdots \dot{\blankR} \rightedge .
\end{equation*}
We now let the running pointer move back and forth along the line, turning whenever it hits the brackets at the edges. For each round completed by the pointer, the clock marker moves one site rightwards. The computation stops in the state 
\begin{equation*}
    \leftedge \ddot{\blankL} \ddot{\blankL} \ddot{\blankL} \hdots \ddot{\blankL} \clockon{\runnerR} \rightedge
\end{equation*}
where the clock marker has moved all the way to the right edge of the chain. The brackets at the edges remain unchanged throughout the computation.


The full transition sequence on the clock track is shown in Fig.~\ref{fig:transition_sequence}.

\begin{samepage}
    Note that the transition in each step always acts on a pair of neighboring particles. 
    We can indeed produce the transition sequence by the following 2-local transition rules: 

    \begin{center}
    \begin{tabular}[t]{ c @{\hskip 0.025\textwidth} c @{\hskip 0.025\textwidth} c }
        $\begin{aligned}
            \leftedge\clockon{\initright} &\to \leftedge \initright  \\
            \\
            \initright \dot{\blankR}    &\to \ddot{\blankL} \initright  \\
            \initright \rightedge       &\to \initleft \rightedge       \\
            \ddot{\blankL} \initleft     &\to \initleft \dot{\blankR}   \\ 
            \leftedge \initleft         &\to \leftedge \clockon{\runnerR} \\
        \end{aligned}$
         & 
        $\begin{aligned}
            \clockon{\runnerR} \dot{\blankR} &\to \clockon{\blankL} \dot{\runnerR} \\
            \ddot{\runnerR} \clockon{\blankR} &\to \ddot{\blankL} \clockon{\runnerR} \\
            \dot{\runnerR} \dot{\blankR} &\to \dot{\blankL} \dot{\runnerR} \\
            \ddot{\runnerR} \ddot{\blankR} &\to \ddot{\blankL} \ddot{\runnerR} \\
        \end{aligned}$
         & 
        $\begin{aligned}
            \dot{\runnerR} \rightedge &\to \dot{\runnerL} \rightedge \\
            \leftedge \ddot{\runnerL} &\to \leftedge \ddot{\runnerR} \\
            \\
            \clockon{\blankL} \dot{\runnerL} &\to \ddot{\runnerL} \clockon{\blankR} \\
            \dot{\blankL} \dot{\runnerL} &\to \dot{\runnerL} \dot{\blankR} \\
            \ddot{\blankL} \ddot{\runnerL} &\to \ddot{\runnerL} \ddot{\blankR} .\\
        \end{aligned}$
    \end{tabular}
    \end{center}
\end{samepage}

These transition rules are supplemented with actions on the data part of the state: 
For the initial round, the local presence of the initial-round-pointer is used for enforcing an all-zero initial state via local penalties $ \ket{1 \initright} \bra{1 \initright}$.
No other action on the local data state $\ket{\phi}$ occurs during the initialization, i.e. we have the transition rules
    $$\ket{\phi} \otimes \ket{\initright \dot{\blankR} }   \to \ket{\phi} \otimes \ket{\ddot{\blankL} \initright}\phantom{.}$$
and
    $$\ket{\phi} \otimes \ket{\initright  \mathrlap{\rightedge}\phantom{\dot{\blankR}} }    \to  \ket{\phi} \otimes \ket{\initleft \mathrlap{\rightedge}\phantom{\dot{\blankR}} }.$$

\begin{figure}[t]
    \centering
    \includegraphics[width=1.0\linewidth]{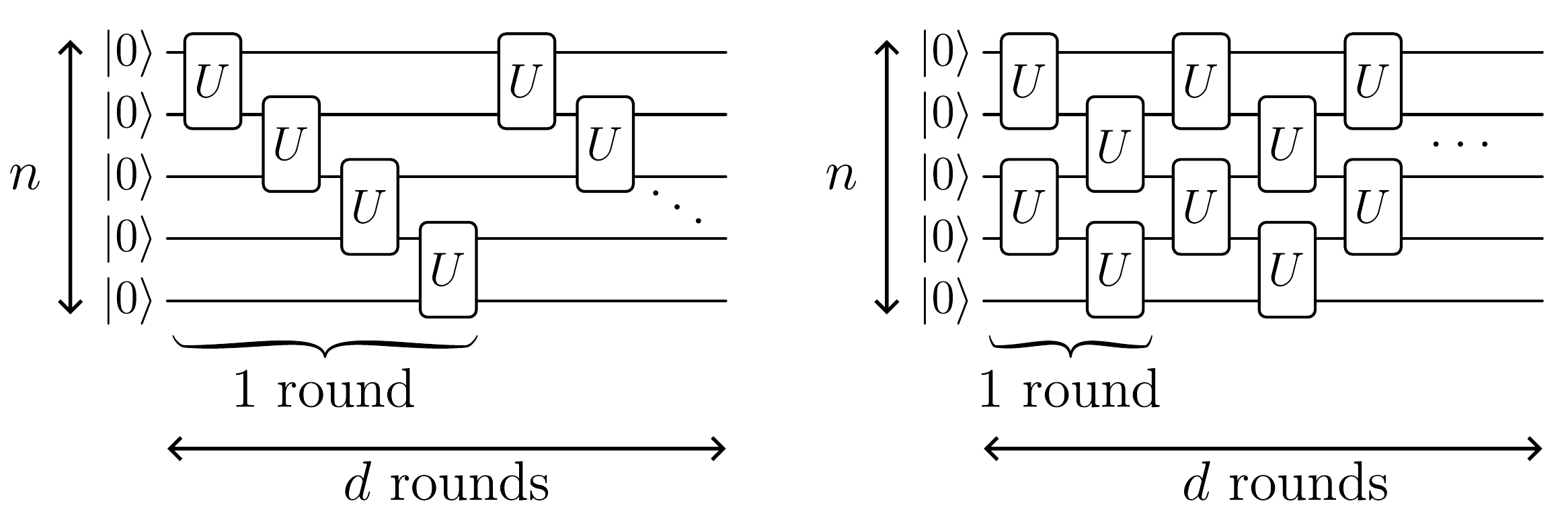}
    \caption{\textbf{Circuit diagrams.}
    The sequential (left) and brickwork (right) circuit patterns can both be encoded in the translation invariant Hamiltonian problem. In each case, one iteration of the running pointer corresponds to one round of the circuit. For the sequential circuit, the pointer moving along the line rightwards always applies the gate $U$, moving leftwards no gate is applied. For the brickwork circuit, the gate is applied in an alternating pattern with the odd site-pairs being acted on when the pointer moves rightwards and the even site-pairs being acted on when the pointer moves leftwards.
    } 
    \label{fig:circuit_sketch}
\end{figure}

During the rounds of circuit execution, whenever the rightwards pointer moves from site $i$ to site $j$ we apply the gate $U$ to sites $i,j$. This yields the 2-local terms 
\begin{align*}
    \frac{1}{2} \bigg(  
        - U         &\otimes \ketbra{ \clockon{\blankL} \dot{\runnerR} }{ \clockon{\runnerR} \dot{\blankR} } 
        - U^\dagger\! \otimes \ketbra{ \clockon{\runnerR} \dot{\blankR} }{ \clockon{\blankL} \dot{\runnerR} } 
    \nonumber \\
        + \IwidthU         &\otimes \ketbra{ \clockon{\runnerR} \dot{\blankR} }{ \clockon{\runnerR} \dot{\blankR} } 
        + \IwidthUdag         \otimes \ketbra{ \clockon{\blankL} \dot{\runnerR} }{ \clockon{\blankL} \dot{\runnerR} } 
    \bigg) ,
    \nonumber 
\end{align*}
\begin{align*}
    \frac{1}{2} \bigg(  
        - U         &\otimes \ketbra{ \ddot{\blankL} \clockon{\runnerR} }{ \ddot{\runnerR} \clockon{\blankR} } 
        - U^\dagger\! \otimes \ketbra{ \ddot{\runnerR} \clockon{\blankR} }{ \ddot{\blankL} \clockon{\runnerR} } 
    \nonumber \\ 
        + \IwidthU      &\otimes \ketbra{ \ddot{\runnerR} \clockon{\blankR} }{ \ddot{\runnerR} \clockon{\blankR} } 
        + \IwidthUdag         \otimes \ketbra{ \ddot{\blankL} \clockon{\runnerR} }{ \ddot{\blankL} \clockon{\runnerR} } 
    \bigg) ,
\nonumber
\end{align*}
\begin{align*}
    \frac{1}{2} \bigg(  
        - U         &\otimes \ketbra{ \dot{\blankL} \dot{\runnerR} }{ \dot{\runnerR} \dot{\blankR} } 
        - U^\dagger\! \otimes \ketbra{ \dot{\runnerR} \dot{\blankR} }{ \dot{\blankL} \dot{\runnerR} } 
    \nonumber \\ 
        + \IwidthU     &\otimes \ketbra{ \dot{\runnerR} \dot{\blankR} }{ \dot{\runnerR} \dot{\blankR} } 
        + \IwidthUdag         \otimes \ketbra{ \dot{\blankL} \dot{\runnerR} }{ \dot{\blankL} \dot{\runnerR} } 
    \bigg)
\nonumber
\end{align*} 
and 
\begin{align*}
    \frac{1}{2} \bigg(  
        - U         &\otimes \ketbra{ \ddot{\blankL} \ddot{\runnerR} }{ \ddot{\runnerR} \ddot{\blankR} } 
        - U^\dagger\! \otimes \ketbra{ \ddot{\runnerR} \ddot{\blankR} }{ \ddot{\blankL} \ddot{\runnerR} } 
    \nonumber \\ 
        + \IwidthU   &\otimes \ketbra{ \ddot{\runnerR} \ddot{\blankR} }{ \ddot{\runnerR} \ddot{\blankR} } 
        + \IwidthUdag         \otimes \ketbra{ \ddot{\blankL} \ddot{\runnerR} }{ \ddot{\blankL} \ddot{\runnerR} } 
    \bigg) 
\end{align*}
in $H_\text{prop}$. 
For the other transitions, no gate is applied to the data-qubits and so they have the form from Eqn.~\ref{eqn:transition_term_in_Ham} with identity on the data part of the state.
These transition rules generate the history state of a sequential circuit with $d=n$ rounds of gates (see Fig.~\ref{fig:circuit_sketch}). In App.~\ref{app:other-circuits} we describe how the transition rules can be altered for other circuit patterns.

\subsubsection{Restriction to the computational subspace} \label{sec:Ham-restriction-to-comp-subspace}

The evolution of the clock track covers only a subset of the possible states in the Hilbert space. Thus, for the desired encoding into a unique ground state, we additionally need to ensure that all other, \textit{invalid}, configurations of the clock are penalized in the Hamiltonian. 

We have designed the clock sequence precisely so that it is indeed possible to restrict to the computational subspace using \textit{local} penalty terms. 
To formalize this, we represent the set of valid configurations with a regular expression in which the symbols correspond to local states of the clock track. We apply:
\begin{lemma}[Lem. 5.2 from the extended version of \cite{gottesman2009}] \label{lem:regex}
    For any regular expression (defined over the global Hilbert space) in which each state-character appears at most once, one can specify a set of illegal pairs which ensures that any legal basis state is a substring of a string in the regular set.
\end{lemma}
This holds because such regular expressions explicitly ensure that each state-character has a well-defined set of allowed characters that can follow it. 


For the transition rules above, it is indeed possible to write down such a regular expression which captures all of the clock-states that occur in the computation sequence, and no other states:
\begin{equation} \label{eqn:regex}
    \leftedge
    \left(
    \begin{array}{c}
        \ddot{\blankL}^{*}
        \left(
        \begin{array}{c}
            \clockon{\blankL} \dot{\blankL}^{*}
            \left( \dot{\runnerR} \text{ or } \dot{\runnerL} \right)
            \\
            \text{or }\,
            \left( \ddot{\runnerR} \text{ or } \ddot{\runnerL} \right)
            \ddot{\blankR}^{*}\, \clockon{\blankR}
            \\
            \text{or }\,
            \clockon{\runnerR}
            \\
            \text{or }\,
            \initright
            \\
            \text{or }\,
            \initleft
        \end{array}
        \right)
        \\
        \noalign{\vskip 10pt}
        \text{or }\,
        \clockon{\initright}
    \end{array}
    \right)
    \dot{\blankR}^* \rightedge
\end{equation}
Any other pair of characters can be prohibited by local energy constraints in $H_\text{penalty}$. Since we can restrict the ground state to the set of states with brackets at the edges (see below), we can furthermore ensure that the legal basis states are strings, and not just substrings, of the regular set.
This means that the ground state of $H_\text{prop}+ H_\text{penalty}$ can be restricted to the subspace of only those states which occur in the transition sequence above. From the transition rules in $H_\text{prop}$ it then follows that the nondegenerate ground state is indeed the history state of the circuit.

Let us now explain how to achieve the restriction to states with brackets at both edges:
Lemma~\ref{lem:regex} applied to the regular expression above disallows bracket states from appearing anywhere in the middle of the chain. To further restrict to the subspace of states with the desired brackets at the left and right edges, we use the open boundary conditions on the line of qudits. We multiply the overall Hamiltonian obtained so far by a factor of $3$ and add in the term $I - \ketbra{<}{<} - \ketbra{>}{>}$ at every site, denoting the sum of these one-site terms as $H_\text{bracket}$. Then every bracket reduces the energy by $1$ from this term but if it is in an undesired position, i.e. the middle of the chain or the wrong edge, then it adds at least three times this energy due to the illegal pair penalties (cf.\ Sec.~5.9 in the extended version of \cite{gottesman2009}).


\subsubsection{Adiabatic computing and proof of the spectral gap} \label{sec:adiabatic-gap}

The circuit-to-Hamiltonian construction above encodes the computation of a given TI circuit in the ground state of a TI Hamiltonian. 
We can adiabatically prepare this ground state with a Hamiltonian
\begin{equation*}
    H(t) = (1-t) H_\text{initial} + t H_\text{final} 
\end{equation*}
where $t$ is varied sufficiently slowly. 
According to the adiabatic theorem~\cite{aharonov2004}, the runtime of the adiabatic computation is bounded by 
\begin{equation*}
    \bigO\left( 
    \frac{
        || H_\text{initial} || + || H_\text{final} ||
    }{
        \min_{t \in [0,1]} \Delta^2(H(t))
    } \right)
\end{equation*}
where $\Delta(H(t))$ is the spectral gap of $H(t)$. We choose the initial Hamiltonian to enforce an easy-to-prepare initial ground state, $\ket{t=0}$ from Eqn.~\ref{eqn:initial-clock-state} on the clock track and a product state on the data qubits,
with a constant spectral gap (see below). For the  final Hamiltonian we choose the circuit-encoding Hamiltonian constructed above. 

The spectral gap of our Hamiltonian can be analyzed with a proof similar to that of respective statements from various quantum complexity papers, in particular \cite{aharonov2009, gottesman2009}, using the adiabatic gap estimates of \cite{aharonov2004, deift2007}:

\begin{lemma} \label{lem:spectral-gap}
    The final circuit-encoding Hamiltonian $H_\text{final}$ has the history state of the encoded circuit as its unique ground state. 
    Along the adiabatic path, the spectral gap of $H(t)$ is bounded from below as $\Omega(1/n^6)$ for all $t\in[ 0, 1]$.
\end{lemma}

\begin{proof}
We define the subspace of \textit{well-formed states} to be those states whose clock satisfies the regular expression in Eqn.~\ref{eqn:regex}. This space is invariant under any convex combination of $H_\text{initial}$ and $H_\text{final}$, so we can analyze the adiabatic gap within the well-formed space separately from the minimal eigenvalues of $H_\text{initial}$ and $H_\text{final}$ outside of this subspace.

The space of well-formed states is invariant under the transition rules.
Recall 
that for each well-formed state at most one transition applies in the forward direction and at most one applies in the backward direction. 
We use this to divide the well-formed states into paths obtained from transforming states according to the transition rules. The path subspaces are closed under $H_\text{prop}$ and $H_\text{penalty}$.

Let us first consider $H_\mathrm{final}$.
We distinguish:
\begin{itemize}
\item 
One of the path subspaces corresponds to the execution of the circuit on the correct initial state. $H_\text{penalty}$ is zero for all states in this path. 
From Lem.~\ref{lem:history-state} we know that the history state of the circuit, i.e. the uniform superposition of all states in this path, has zero energy. The proof of Lemma 4.2 in Ref.~\cite{aharonov2009} lower-bounds the energy of all other states in this subspace by $\Omega(1/L^2) = \Omega(1/n^4)$ where $L = \bigO(n^2)$ is the length of the path.

\item 
The other paths contain some configurations which are penalized, for example when the circuit is not correctly initialized to the all-zero state. The ratio of penalized states in such a path to the total length must be at least $\Omega(1/n^2)$, because the path again has length $\bigO(n^2)$. 
On the path's subspace, the nonzero eigenvalues of $H_\text{prop}$ and $H_\text{penalty}$ are at least $\Omega(1/ n^4)$, and the squared sine of the angle between their null spaces equals the above ratio. Lemma 4.3 of Ref.~\cite{aharonov2009} then bounds the minimum energy on the path's subspace to be at least $\Omega(1/n^6)$.\footnote{\label{fn:altered-rules}Aside: We can improve this bound by altering the transition rules such that when the initialization pointer $\initleft$ comes across a wrong data state it transitions to a new state that permanently incurs a penalty, for example 
$$\underset{\ket{1}}{\initleft} \to \underset{\ket{1}}{\rightedge}.$$
With this the ratio of penalized states to the length of the path is $\Omega(1/n)$, which improves the bound above to $\Omega(1/n^5)$.}

\item
For states outside of the space of well-formed states we directly know that the energy cost due to $H_\text{penalty}$ is at least $1$. 
\end{itemize}
This implies that the correct history state is indeed the unique ground state of $H_\text{final}$ and has energy $0$, and that all other eigenstates have energy at least $\Omega(1/n^6)$. (And with the altered transition rules from footnote~\ref{fn:altered-rules}, the bound on the spectral gap is increased to $\Omega(1/n^5)$.)

Let us now analyze the gap along the adiabatic path $H(t)$. We set the TI initial Hamiltonian $H_\text{initial}$ to have diagonal local penalty terms whose unique ground state is the easy-to-prepare product state from the start of the correct path and to assign penalty $1$ to all later states as well as those outside the well-formed space (such an $H_\mathrm{initial}$ exists e.g.\ by using the bracket-enforcing terms from $H_\text{final}$ and otherwise enforcing the regular expression corresponding to the desired start-state, $\leftedge \clockon{\initright} \dot{\blankR}^{*} \rightedge,$ see also Sec.~4.1 of Ref.~\cite{aharonov2009}).
With this, the subspace of states appearing in the correct clock history is invariant under $H(t) =(1-t) H_\text{initial} + t H_\text{final} $ for all $t$. Restricted to that subspace, $H(t)$ takes exactly the form analyzed in Sec.~3 of Ref.~\cite{aharonov2009} (which in turn follows Refs.~\cite{aharonov2004, deift2007}), implying that its spectral gap is at least $\Omega(1/L^2) = \Omega(1/n^4)$ (and, trivially, its ground state energy is upper-bounded by the energy of the uniform history state, thus it is at most $(1-t)L/(L+1)$ above the ground state energy of $H_\text{final}$). On the orthogonal complement of this subspace, $H_\text{initial}$ and $H_\text{final}$ exceed this ground state energy by $1$ and $\Omega(1/n^6)$, respectively. Thus altogether the spectral gap of $H(t)$ is bounded from below by 
$(1-t)/(L+1) + t \Omega(1/n^6) = \Omega(1/n^6)$ 
for all $t \in [0,1]$.
\end{proof}

\subsubsection{Stability to errors}

The polynomially large inverse spectral gap of our circuit-encoding Hamiltonian directly implies some stability properties:

We consider a noisy implementation of the system which results in a perturbation on the Hamiltonian. 
Let $\delta$ be the local error rate experienced during adiabatic ground state preparation, so the implemented Hamiltonian $H'(t)$ is related to the ideal evolution $H(t)$ as $\| H'(t) - H(t) \| \leq \delta \cdot n$ for all $t$.
Because our construction has polynomially bounded inverse spectral gap throughout, 
the ideal adiabatic evolution prepares the ground state to inverse-polynomial precision in time $T = \poly(n)$~\cite{aharonov2004}. In the presence of noise, during this time, the perturbed evolution can drift apart from the ideal at most at rate $\delta \cdot n$, so the final states differ by at most $\bigO(\delta \cdot n \cdot T)$ in trace distance. Hence expectation values of observables retain inverse-polynomial  precision whenever the noise rate is not too high, i.e. whenever $\delta < 1/ \poly(n)$ with a suitable polynomial. In particular, the ground state energy density (which can encode the circuit output, as in the thermodynamic limit construction, see Sec.~\ref{sec:circuit-Ham-map-TL}) can be estimated by measuring the average local energy after noisy adiabatic preparation on an $n \times n$ patch.
Given the local error rate $\delta$, it is always possible to choose a system size $n = 1/ \poly(\delta)$ for which the accumulated noise permits precision $\poly(\delta)$ in the ground state energy density (and, in the thermodynamic limit construction below, the same $n$ can be chosen such that the finite-size error also falls within a $\poly(\delta)$ bound).

\subsection{TI Circuit-to-Hamiltonian map in the thermodynamic limit} \label{sec:circuit-Ham-map-TL}

In the encoding above,
the input of complexity Problems ~\ref{prob:TI-circuit} and~\ref{prob:TI-Hamiltonian} is given by the system size. 
We would like to make statements about 
classes of problems which are believed to be hard to solve on a classical computer and provably easy to solve on quantum computers, even when constrained to translationally invariant systems. For this, instead of considering the scaling of a computational problem with increasing system size, it makes sense to consider directly the thermodynamic limit to which the increasingly large systems converge. 

In the following, we relate the TL of the TI Circuit Problem, given by Problem~\ref{prob:TI-circuit-TL}, to the Hamiltonian complexity problem in the TL, Problem~\ref{prob:TI-Hamiltonian-TL}. We explicitly show Theorem~\ref{thm:circuit-Ham-TL} by constructing a fixed, translation invariant Hamiltonian that has a ground state energy density in the TL which encodes the selected sequence converging to the TL expectation value of a TI Circuit. 
Approximate measurements of the GSED result in approximate information about the encoded circuit problem.

The idea is to start with a Hamiltonian that encodes a finite size of a given TI circuit via the construction of Sec.~\ref{sec:circuit-Ham-map-finite}. This Hamiltonian is then combined with a Robinson tiling construction to yield a fixed Hamiltonian whose ground state energy density is well-defined in the thermodynamic limit and contains information about various system sizes due to their ground state being placed in specific parts of the aperiodic Robinson tiling pattern.

\subsubsection{Encoding the circuit output in the energy density} \label{sec:circuit-Ham-map-TL-basics}

To start, we note that the finite construction can be modified to encode the information about observables in the TI circuit in the Hamiltonian's ground state energy, instead of requiring the full ground state of the Hamiltonian:

At the end of the computation sequence, we insert an additional final pointer sweep, by letting 
the previous end-state 
transition to a new pointer which moves to the left edge and then stops, i.e.\ with the transitions
\begin{equation*}
    \clockon{\runnerR} \rightedge \to \finalleft \rightedge 
    \qquad
    \ddot{\blankL} \finalleft \to \finalleft \dot{\blankR} .
\end{equation*}
During this final sweep, the pointer uses a local ancilla qubit to perform a Hadamard test for the given observable $O$. 
For this (normalizing as always to $\| O\| \leq 1$), we initialize the ancilla in $\ket{0}$, apply a Hadamard gate to it to yield the state $(\ket{0} + \ket{1})/\sqrt{2}$, then act with the unitary
$ O + i \sqrt{I - O^2}$ on the data conditioned on the ancilla being $\ket{1}$, followed by a second Hadamard gate on the ancilla.
Then, in the final configuration of the computation sequence, the probability of measuring the ancilla qubit in $\ket{1}$ is 
$\frac{1}{2}\left(1-\Re \left\langle  O + i \sqrt{I - O^2}\right\rangle\right) = \frac{1}{2}\left(1 - \langle O \rangle\right)$,
where $ \langle O \rangle$ is evaluated on the state generated by the TI circuit prior to the Hadamard test. Since $O$ is fixed, the controlled-unitary gate in the Hadamard test can be decomposed into a constant number of local gates, which we implement via transition rules for the $\finalleft$-pointer as in Eqn.~\ref{eqn:transition_term_in_Ham}.

Until now the ground state energy of the Hamiltonian has been exactly zero. 
We now let the $\finalleft$-pointer carry the ancilla to the left edge and include an additional term in the Hamiltonian adding a unit energy cost to the $\ket{1}$-state on the ancilla once the $\finalleft$-pointer has reached its final position. Thus the Hamiltonian performs the readout without direct measurement.

Further, if we are interested in expectation values on the TL circuit then we may want to specifically access the expectation value at the center of the finite circuit 
where boundary effects are minimized.
Hence the Hadamard test 
should be performed only at the central site of the chain. This site can be flagged during the circuit-executing computation by introducing a marker at the rightmost data site of the chain during the initialization round and moving this marker leftwards whenever the $\runnerL$ pointer comes across it. After $n/2$ rounds it coincides with the clock marker in the middle of the chain and, conditioning on this, it can be transformed into a central-site flag that remains in this position. In the Hadamard test 
we condition on the local presence of this flag so that only the central site's expectation value contributes to the overlap with $\ket{1}$.

\subsubsection{Hamiltonian embedding atop the Robinson tiling}

We now explain how a one-dimensional Hamiltonian can be embedded into a two-dimensional Hamiltonian with a well-defined thermodynamic limit, following Refs.~\cite{cubitt2015, aharonov2022}. Our proof of Thm.~\ref{thm:circuit-Ham-TL} uses the literature result (Lem.~\ref{lem:gsed-of-Rob-Ham} below) as a black-box, but we also recall the underlying tiling construction since it will be revisited later in the dissipative construction of Sec.~\ref{sec:circuit-to-Lindblad-TL}.

\begin{figure*}[p]
    \centering
    \leftline{\hspace{0.1\textwidth} \textbf{a.}}
    {\includegraphics[width=0.7\textwidth]{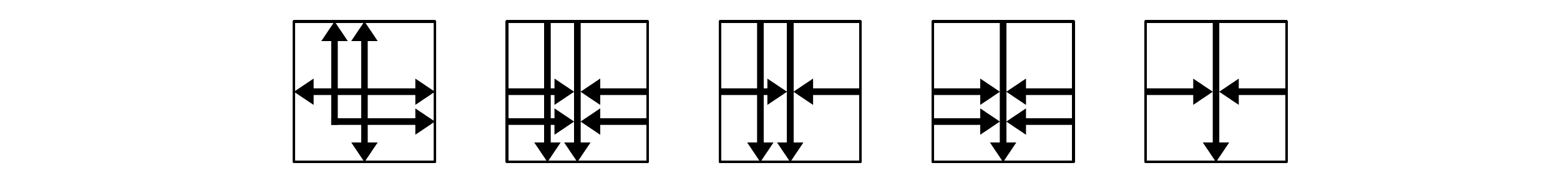}}
    \vspace{10pt} \\ 
    \leftline{\hspace{0.1\textwidth} \textbf{b.}}
    {\includegraphics[width=0.7\textwidth]{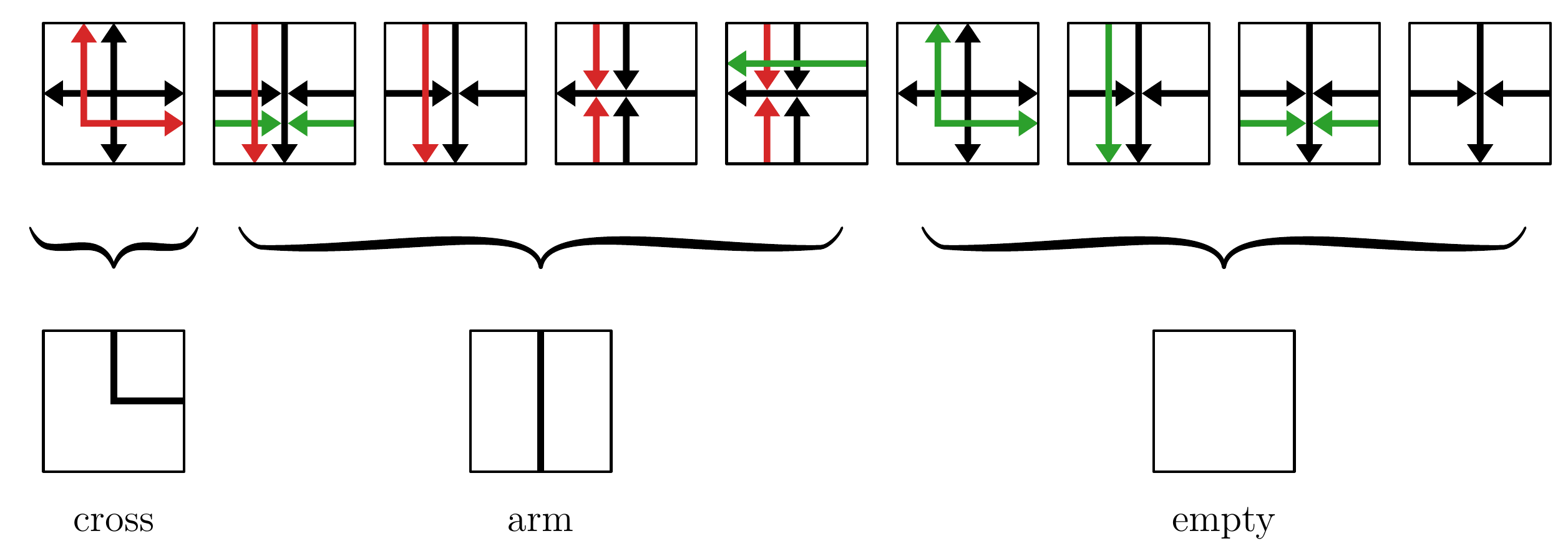}}
    \vspace{10pt} \\ 
    \leftline{\hspace{0.1\textwidth} \textbf{c.}}
    {\includegraphics[width=1.0\textwidth]{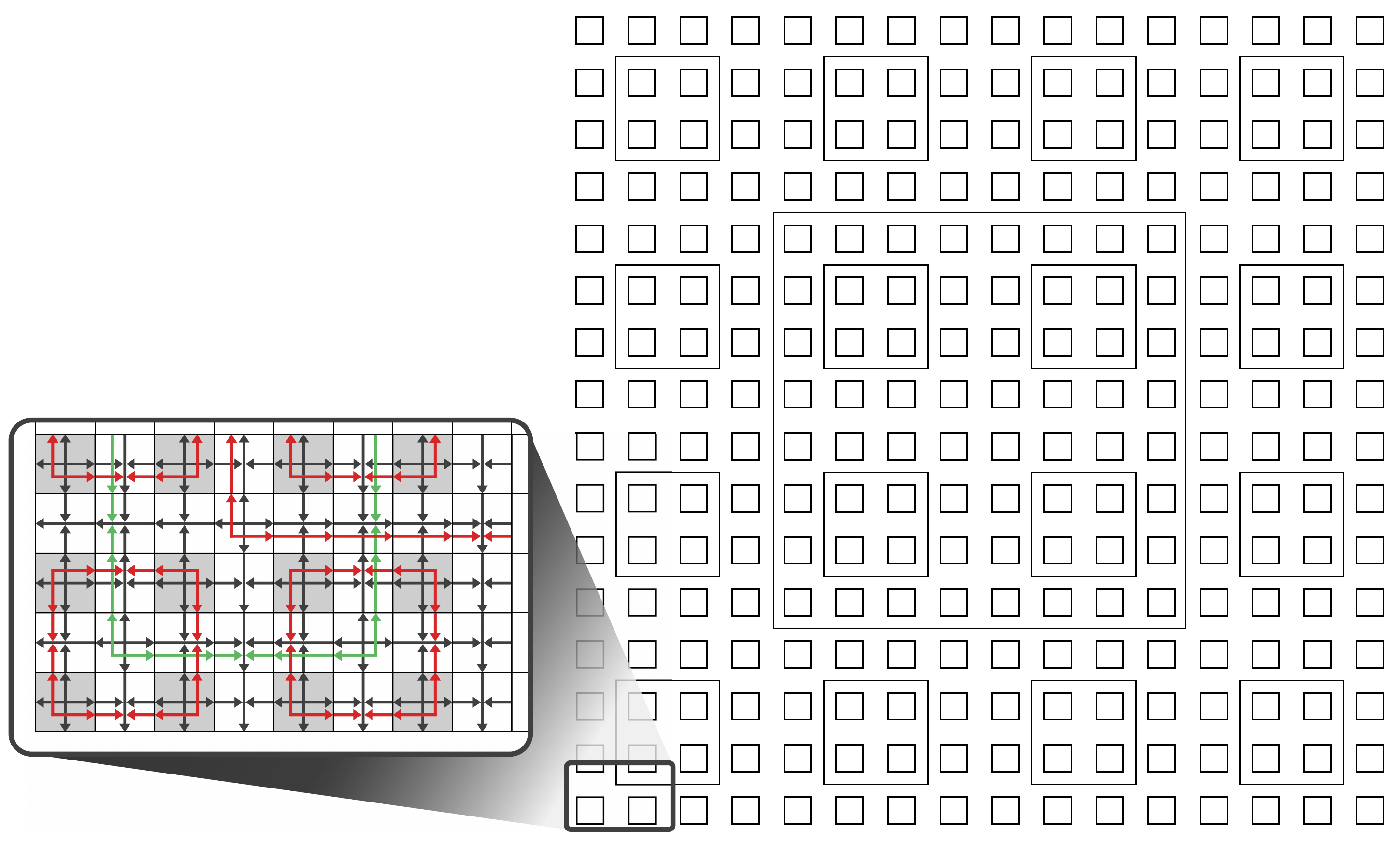}}
    \caption{
        \textbf{Robinson tiling.} 
        We use the geometric pattern produced by the Robinson tiles to construct a circuit-encoding in the thermodynamic limit.
        \textbf{a.} The five basic tiles were defined by Robinson in Ref.~\cite{robinson1971}. The tiles may be reflected and rotated. For a valid tiling, arrowheads must exactly meet arrowtails on all edges. There are further restrictions on the location of the tiles which can be expressed in terms of bumpy corners or with a parity tiling layer, see Ref.~\cite{robinson1971}. 
        \textbf{b.} We complement the basic tiles with two possible colors of the side arrows, as in the extended version of Ref.~\cite{cubitt2015}, and impose that the colors of adjacent side arrows are matched. The parity restriction is then equivalent to the requirement that the cross tile (i.e. the leftmost tile in panel b) appears, among other positions, on alternate sites in alternate rows (shaded light gray in the inset of panel c).
        We introduce an abstraction of the tiles into cross, arm and empty tiles according to the red off-center arrows. 
        \textbf{c.} We depict the aperiodic pattern that results from a valid Robinson tiling of the plane. With appropriately chosen boundary conditions, this can be made the unique valid tiling. We depict the abstracted tiling, with the inset on the left zooming into the corresponding detailed tiling near the bottom left boundary.
    }
    \label{fig:Robinson-tiling}
\end{figure*}

Given the 1D finite-sized Hamiltonian $H_n = \sum_{\langle i, j \rangle} h^{i,j}$ whose ground state energy  
represents the given TI circuit problem, we define a new 2D Hamiltonian $H_\text{TL}$ with a well-defined TL using the ideas of Refs.~\cite{cubitt2015, aharonov2022, watson2022}. Roughly speaking, we enlarge the local Hilbert space such that part of it can be used to represent tiles from a known aperiodic tiling set -- the Robinson tiles \cite{robinson1971, cubitt2015} -- which we define in Fig.~\ref{fig:Robinson-tiling}. We can think of the tiling rules as a classical local TI Hamiltonian, so Hamiltonian terms on this subspace can be set to enforce a valid tiling of the plane. Other parts of the Hamiltonian condition on specific local tiles to apply the local circuit Hamiltonian $h$. Because of the aperiodic tiling structure in the Robinson tiling (see Fig.~\ref{fig:Robinson-tiling}.c), the overall ground state energy in the TL has contributions from the finite-sized ground state energies for a monotonically increasing sequence of system sizes.

\needspace{2em}
Specifically, we use:

\begin{definition}[Def.~50 from the extended version of~\cite{cubitt2015}, Def.~3.5 from the extended version of~\cite{aharonov2022}] 
\label{def:robinson-Ham}
    Let $\mathcal{H}$ be a finite-dimensional
    Hilbert space with two distinguished orthogonal states $\ket{\leftedge}$ and
    $\ket{\rightedge}$. A \textit{Robinson-Embeddable Hamiltonian} is a 1D, translation invariant nearest-neighbor Hamiltonian $H_n$ on a chain of length $n \ge 4$ which acts on
    Hilbert space $(\mathcal{H})^{\otimes n}$ with local interaction $h$, which
    satisfies the following properties:
    \begin{enumerate}
    \item 
        $h \ge 0$
    \item 
        \( \begin{aligned}[t]
            &\big[ h, \ketbra{\leftedge \leftedge}{\leftedge \leftedge} \big] = 
            \big[ h, \ketbra{\rightedge \rightedge}{\rightedge \rightedge} \big] = \\
            &\big[ h, \ketbra{\leftedge \leftedge}{\rightedge \rightedge} \big] = 
            \big[ h, \ketbra{\rightedge \rightedge}{\leftedge \leftedge} \big] = 0
        \end{aligned} 
        \)
    \item 
        $\lambda_0 (H_n |_{\mathcal{H}_{br}}) < 1$, where $\mathcal{H}_{br}$ is the subspace of states with fixed boundary conditions $\ket{\leftedge}$ and $\ket{\rightedge}$ at the left and right ends of the chain respectively.
    \item 
        For every positive integer $k$, $\lambda_0 (H_{4^k} |_{\mathcal{H}_{br}}) \ge 0$ and $\sum_{k=1}^{\infty} \lambda_0 (H_{4^k} |_{\mathcal{H}_{br}}) < 1/2$.
    \item 
        $\lambda_0 (H_n |_{\mathcal{H}_{<}}) = \lambda_0 (H_n |_{\mathcal{H}_{>}}) = 0$, where $\mathcal{H}_{<}$ and $\mathcal{H}_{>}$ are the subspaces of states with, respectively, a $\ket{\leftedge}$ at the left end of the chain or a $\ket{\rightedge}$ at the right end of the chain.
    \end{enumerate}
\end{definition}


\begin{lemma}[Cor.~3.8 from the extended version of \cite{aharonov2022}] \label{lem:gsed-of-Rob-Ham}
    %
    Let $h$ denote the local interaction of a Robinson-Embeddable Hamiltonian $H_n$ as in Definition~\ref{def:robinson-Ham}, and write $\lambda_0(n) := \lambda_0(H_n |_{\mathcal{H}_{br}})$.
    Then there is a Hamiltonian $H_\text{TL}$ on a 2D square lattice of width and height $L$ with nearest neighbor interactions $h^{\mathrm{row}}$ and $h^{\mathrm{col}}$ 
    such that 
    the ground state energy density of $h^{\mathrm{row}}$ and $h^{\mathrm{col}}$ in the thermodynamic limit is
    $$\alpha_0 = \sum_{k=1}^{\infty} \frac{\lambda_0 (4^k)}{4^{2k+1}}.$$
\end{lemma}

\subsubsection{Application to the circuit-encoding Hamiltonian}

Our one-dimensional Hamiltonian has the full form
$$
    H_n = H_\text{prop} + H_\text{penalty} + H_\text{bracket} + H_\text{TM},
$$
with $H_\text{prop}$, $H_\text{penalty}$ and $H_\text{bracket}$ as in the finite-size encoding (except that $H_\text{penalty}$ now also includes the output penalty), and with $H_\text{TM}$ implementing a Turing-machine test of the chain length described below. The total number $N(n)$ of clock configurations is polynomial in $n$ and can be computed efficiently.
The Turing machine acts on a track separate from the circuit encoding (but both can be advanced with the same computation sequence simultaneously), and the final output penalty is applied only if the Turing machine has already halted and has produced an accept state.
Since the tiling layer directly supplies the chain endpoints, we remove the bracket-enforcing terms
and check that $H_n - H_\text{bracket}$ is indeed Rob\-in\-son-Embeddable according to the above definition: 
    \begin{enumerate}
    \item 
        Each of the propagation and penalty terms in the Hamiltonian is positive semi-definite.
    \item 
        The bracket states don't move during the transition sequence, so the propagation terms commute with the required operators. All other terms are diagonal in the standard basis and thus also commute with these.
    \item 
        As discussed above, the smallest eigenvalue is at most the energy of the history state, i.e. ${(1 - \langle O \rangle)/2N(n)}$ (and zero on chain lengths that fail the Turing-machine test),
        and thus strictly less than $1$ for sufficiently large $n$. 
        We rescale the Hamiltonian by a constant such that this holds for all $n \geq 1$; alternatively we eliminate smaller system sizes from the ground state energy by hard-coding zero ground state energy unless the pointer has passed the required number of sites.
    \item 
        The lower bound follows from 1. The upper bound follows from the statements in 3 since ${\sum_{k \geq 1} 1/4^k < 1/2}$.
    \item 
        With no bracket-enforcing terms in the local Hamiltonian, the states 
        $\leftedge \ddot{\blankL} \ddot{\blankL} \ddot{\blankL} \hdots \ddot{\blankL}$
        and
        $\dot{\blankR} \hdots \dot{\blankR} \dot{\blankR} \rightedge$
        both have zero energy. 
        $\phantom{\Big(}$ 
    \end{enumerate}

We can therefore apply Lemma~\ref{lem:gsed-of-Rob-Ham} with our circuit-encoding Hamiltonian and obtain a fixed local Hamiltonian whose ground state energy density is well-defined in the thermodynamic limit and is determined by the ground state energies $\lambda_0 (4^k)$ from the finite circuit-to-Hamiltonian construction on system sizes $n = 4^k$.

However, this is not quite the full story: 
For the complexity statement in the TL, the TL expectation value of the TI circuit needs to actually be \textit{extractable} from the TL ground state energy density of the Hamiltonian. With the result above, this energy density is a sum of energies that encode better-and-better approximations of the observable's expectation value in the TL. But -- as can be intuitively pictured by writing $\alpha_0$ in binary -- the various $\lambda_0$'s overlap significantly in the expression of $\alpha_0$: 
\begin{align*}
    \alpha_0 
    =\, & 00\hdots 00 \, \boxed{ \extendleftarrow{1.0} \lambda_0(4^1) \extendrightarrow{2.48} }
    \\ &+ \phantom{00} \hdots 0000 \, \boxed{ \extendleftarrow{1.0} \lambda_0(4^{2}) \extendrightarrow{1.7}}
    \\ &+ \phantom{000000} \hdots 0000 \, \boxed{ \extendleftarrow{1.0} \lambda_0(4^{3}) \extendrightarrow{1.0}}
    \\ &+ \phantom{0000000000} \hdots .
\end{align*}
In other words, to obtain the first few bits of the ground state energy on system size $n = 4^{k+1}$, we need to subtract the bits of the ground state energy on system size $n = 4^{k}$ which overlap in the sum for $\alpha_0$. From the expression in Lemma~\ref{lem:gsed-of-Rob-Ham} it follows that there are exactly four bits available for system size $4^{k}$ before the binary expression overlaps with the bits from size $4^{k+1}$. So in order for each $\lambda_0$ to be extractable from $\alpha_0$, this expression would require that $\lambda_0(4^k)$ is determined exactly from its first four bits. This generally is not satisfied, because $\lambda_0(n)$ depends on expectation values on the TI circuit of depth $n$, and these expectation values generally have more than four bits.

This issue can be solved by restricting the contributions in $\alpha_0$ to specific system sizes such that each nonzero $\lambda_0$ term has enough space in the binary expansion. 

\begin{lemma}
    $H_\mathrm{TM}$ can be chosen to restrict to a sparse sequence of chain lengths $n_x$, such that the total ground state energy density in the thermodynamic limit is
    \begin{equation} \label{eqn:alpha_0-sim}
        \alpha_0 
        = \sum_{x=1}^{\infty} \frac{\lambda_0 (n_x)}{4 n_x^2}.
    \end{equation}
    And these $n_x$ can be chosen so that each contributing $\lambda_0(n_x)$ can be extracted exactly from $\alpha_0$, even if the circuit's local unitary has arbitrary algebraic entries and the binary expansions of the contributing $\lambda_0$ may be infinite.
\end{lemma}
\begin{proof}
In Ref.~\cite{gottesman2009} it is proven that a TI-Hamiltonian on a chain of $n$ qudits can perform the computation of a (quantum) Turing machine for $\bigO(\poly(n))$ steps. 
For any condition on the system size $n$ which is checkable by a Turing machine in $\bigO(\poly(n))$ steps, we can thus include the respective Turing machine as an additional layer in our Hamiltonian and apply the output penalty only if the Turing machine test is passed on the current system size (i.e. on the length of the relevant edge in the Robinson tiling pattern). 

We note that, for any given $b \in \mathbb{N}$, the condition that the size $n$ is of the form $n_x = 4^{ k_x}$, with $k_x$ the repeated exponential
\begin{equation} \label{eqn:k-series}
    k_x = \underset{ \xleftrightarrow[x+b]{\hspace{0.7cm}} }{ 4^{4^{4^{\hdots}}} } - b
      =: \left(4 \binupuparrows (x + b) \right) - b
\end{equation}
of some $x \in \mathbb{N}$, 
is computable on a classical Turing machine 
in polynomial time as follows:
First, count the length of the unary input $n$ in base $4$ (by using a marker going along the input that has been read so far and adding $1$ in base $4$ as one moves along) and check that this is indeed a $1$ followed by zeros, counting the number of these zeros to obtain $k = \log_4 n$. Then add the constant $b$ (in a hard-coded manner), before repeatedly checking for a power of $4$ (i.e.\ representing in base $4$ and replacing with the logarithm), accepting only when this procedure reaches $4$ after at least $b$ logarithm steps. Thus one accepts exactly when $k + b = 4 \binupuparrows (x+b)$.
We can thereby impose this property on the contributing sizes and obtain 
\begin{equation*} 
        \alpha_0 = \sum_{x=1}^{\infty} \frac{\lambda_0 (4^{k_x})}{4^{2\cdot k_x+1}} 
        = \sum_{x=1}^{\infty} \frac{\lambda_0 (n_x)}{4 n_x^2}.
\end{equation*}

Then the number of bits available for the ground state energy on system size
$n_x = 4^{k_x} = 4^{-b} \cdot \left( 4 \binupuparrows (x + b + 1)\right)$
before the overlap with the ground state energy of the next contributing size $n_{x+1}$ starts is
\begin{align} \label{eqn:bits-available}
    \#(\text{bits for size $n_x$})
    &= \log_2\left( \frac{ 4 n_{x+1}^2 }{ 4 n_{x}^2} \right) \nonumber \\
    &= 2 \cdot \log_2\left( 4^{k_{x+1} - k_{x}} \right) \nonumber \\
    &= 4 \left(k_{x+1} - k_x\right) \nonumber \\
    &= 4 \left(4 \binupuparrows {(x+b+1)} - 4 \binupuparrows (x+b) \right) \nonumber \\
    &= 4 \left(n_x \cdot 4^{b} - \log_4 n_x - b \right) \nonumber \\
    &= \Theta(n_x) .
\end{align}
This implies that, if the encoding's ground state energies $\lambda_0$ can be written in binary such that they are each uniquely determined from their first $M(n)$ bits for some $M(n)$ linear in the system size, then the expansion of $\alpha_0$ possesses sufficient bits to distinguish the various ground state energies.

For finite bit precision in the circuit's local unitary $U$, this directly makes $\lambda_0(n_x)$ extractable.
To see this, suppose the matrix entries in $U$ are each represented by $m$ bits. Recall that the TI circuit $\mathcal{U}_n$ applies $U$ in a brickwork pattern on $n$ qubits for $n$ rounds. Writing $\mathcal{U}_n$ as a polynomial in $U$ we see that the binary representation of
quantities derived from the overall circuit (e.g.\ local amplitudes of the final state) 
will require $2nm$ bits. The ground state energy calculation also incorporates the constant $c$ from the Hadamard test. If $c$ is chosen to have $m_c$ bits then the ground state energy of the circuit-encoding Hamiltonian on a system of size $n$ requires $2 n m + m_c$ bits. Since this is linear in $n$, we can always choose $b$ in Eqn.~\ref{eqn:bits-available} large enough to ensure $\#(\text{bits for size $n_x$}) \geq 2 n_x m + m_c$ $\forall n_x$, so that the $\lambda_0(n_x)$ are indeed all extractable.

Moreover, the extraction can also be achieved with an appropriate $H_\mathrm{TM}$ even when the entries of $U$ and the observable $O$ are arbitrary algebraic numbers (as assumed in Problem~\ref{prob:TI-circuit-TL}). This more general requirement permits not only the case of entries specified with finite bit precision, but also, for example, the known universal gate set of Hadamard, T and CNOT gates.
To show this, note that the exact expectation values on the TI circuit lie in the field generated by these algebraic numbers and their complex conjugates, and that this field remains fixed (for a translation invariant circuit family with fixed $U$) while varying $n$.
Thus, even if the binary expansion is infinite, we may nevertheless specify the expectation values via the coefficients in a fixed basis of this field, requiring $\poly(n)$ bits. Thus, there must exist a polynomial $M$ such that $\langle O \rangle_{U, n}$ can be reconstructed exactly from the first $M(n)$ bits of the energy density on chain size $n$.
We absorb this polynomial overhead in our encoding analogously to the linear case, by restricting the sizes $n_x$ that are probed (i.e.\ that contribute to $\alpha_0$) in such a way that there is sufficient space for reading out all of the relevant bits at each size. The required constraint is again expressible as some combination of repeated logarithms, depending on the polynomial $M(n)$, and can be efficiently checked by a corresponding classical Turing machine via $H_\mathrm{TM}$.
\end{proof}

We have thus constructed a local translation invariant Hamiltonian $H_\text{TL}$ on the square lattice such that the ground state energy density in the thermodynamic limit encodes the ground state energies of the circuit-encoding Hamiltonians for all of the system sizes $n_x$
in an extractable manner. 
We use these system sizes to approximate the thermodynamic limit of a desired expectation value.
Together with the construction from Sec.~\ref{sec:circuit-Ham-map-finite}, this provides a map from the TI Circuit Problem in the thermodynamic limit to the TI-GSED Problem in the thermodynamic limit.

\subsubsection{Spectral gap and uniqueness of tiling state} \label{sec:TL_spectral_gap}

Since we are interested in adiabatically computing the GSED by preparing the system's ground state, it is necessary to analyze the spectral gap resulting from the overall construction. From Sec.~\ref{sec:adiabatic-gap} we know already that the spectral gap on the finite-size Hamiltonian was lower-bounded as $\Omega(1/n^6)$, before the output penalty was added. We have since introduced new terms in the Hamiltonian which enforce a valid Robinson tiling of the plane and alter the overall ground state to consist of the various finite-size ground states layered on top of the tiling pattern. For an $L \times L$ patch of the square lattice, the spectral gap could thus be either the spectral gap of the largest system size which still fits in the $L\times L$ tiling, or the difference between ground state energies on several distinct valid tilings. 
(There is no spectral gap contribution from non-valid tilings since the energy contribution from a single tiling defect is already $\bigO(1)$.)

With modified Robinson tiles (see extended version of ~\cite{cubitt2015}) it can be ensured that all valid tilings conform to the aperiodic pattern of the plane depicted in Fig.~\ref{fig:Robinson-tiling}.
But, when we are simulating a specific sub-patch of the plane, it is still possible to have a degeneracy in the tiling Hamiltonian's ground state due to shifting the patch taken from this pattern. In particular, there may be two valid tilings of the patch which are shifted relative to each other such that one of them includes a square of size $n_x$ and the other does not, for example because the square is broken by a boundary. In this case the spectral gap would be given by the ground state energy $\lambda_0(n_x)$ from the edge of that square and thus would not have a lower bound in the current construction.

To avoid this problem altogether, we modify the tiling Hamiltonian such that there is a unique (up to rotations) valid tiling on sizes $L \times L$ with $L = 2^m -1$, $m \in \mathbb{N}$.
For these sizes the system is covered by exactly one cross supertile, as defined in Sec.~\ref{sec:tiling-lindbladian}. On other sizes, tiles in the top row and right column and the colors of squares in the Robinson pattern of Fig.~\ref{fig:Robinson-tiling} that are cut off by these boundaries are in general not uniquely determined. The finite-size promises in Problem~\ref{prob:TI-Hamiltonian-TL}, in particular uniqueness of the ground state, are hence imposed only along this sequence of sizes.
(Alternatively, note that the remaining degeneracy of the tiling layer affects only truncated squares which do not constitute complete chains in the utilized embedded circuit-encoding Hamiltonians, and thus do not affect the ground state energy density derived from the circuit layer alone.)

\begin{figure}[tb]
    \centering
    {\includegraphics[width=0.9\linewidth]{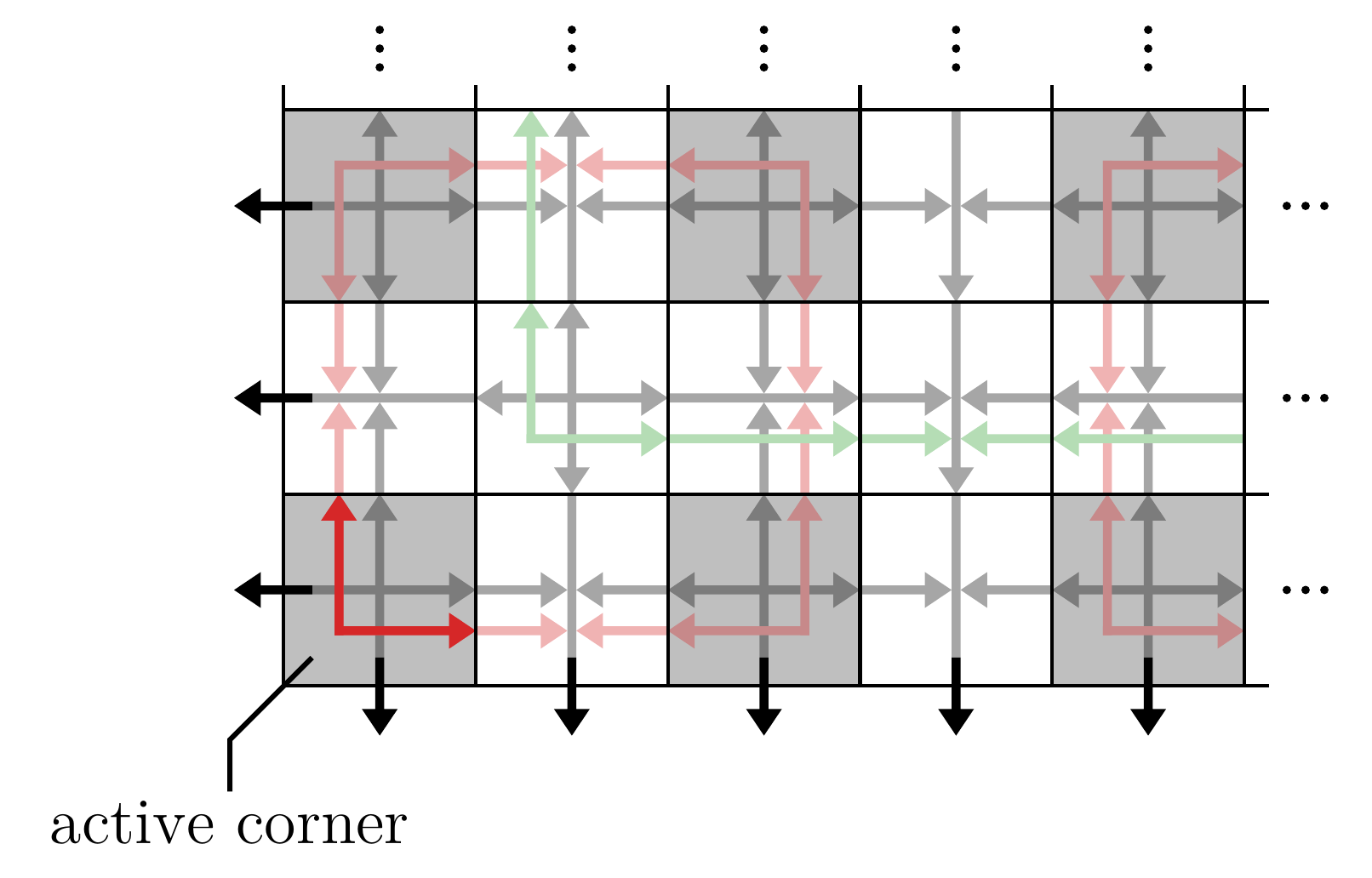}}
    \caption{
        \textbf{Boundary conditions for the tiling layer.} 
        In addition to enforcing a valid tiling (as specified in Fig.~\ref{fig:Robinson-tiling}), we impose boundary conditions that force single outward-pointing arrows along the bottom and left boundaries. Additionally, at the active corner we exactly fix the cross orientation and red side arrows as depicted.
    }
    \label{fig:tiling-boundary-conditions}
\end{figure}

We adopt the schematic representation of the tiles from Fig.~\ref{fig:Robinson-tiling}.b in which each tile is considered as either a cross, a straight arm or an empty tile. The crosses are corners of squares in the pattern of Fig.~\ref{fig:Robinson-tiling}.c; the straight arms are the edges of the squares and the empty tiles are the space in between. 
We first note that we can use the open boundary of the system to demarcate its bulk, edges and corners. Specifically, we include another layer in the Hilbert space whose local state may be a corner, edge or bulk marker. The corner-markers each incur $-23$ energy and simultaneously receive $+8$ energy from each interaction with adjacent sites; the edge-markers incur $-14$ energy locally and also receive $+4$ energy from each interaction with adjacent sites; and the bulk-markers always have zero energy. The arithmetic with these values works out such that the ground state of this layer indeed has the desired marker positions and a spectral gap of $1$.
We can further introduce a single \textit{active} corner tile into the system by having energy terms which generally favor this specific tile but force all surrounding tiles into separate variants pointing out the direction towards the active tile, so that the ground state has exactly one active tile which may be placed on any of the four boundary-corners. 
We use this marker configuration as follows:
At the location of bulk markers, we apply the Robinson-tiling from Fig.~\ref{fig:Robinson-tiling}. At the active corner marker, we locally force a cross. At the edges emanating from this corner, we force single outward-pointing arm tiles. This is equivalent to boundary conditions that impose outward-pointing arrows on two adjacent edges of the system. Comparing this with the analysis of valid tilings by Robinson \cite{robinson1971}, we see that, on sizes $L = 2^m -1$, the only remaining valid tiling is the quarter-plane tiling with the quadrant determined by the active corner. (This tiling corresponds to a single cross supertile in the definitions of Sec.~\ref{sec:tiling-lindbladian}.) 
Taking into account the two colors (red/green) of the side arrows, this quarter-plane tiling is actually degenerate between the version in which the interlocking pattern of squares formed by said side arrows starts with red markings at the shortest scale, and the version with reversed red/green colors. We fix the former option (depicted in Fig.~\ref{fig:Robinson-tiling}.c) by locally forcing the tile atop the active corner to carry red side arrows.
To remove the rotational degeneracy we can moreover fix a specific orientation of the cross on the active-corner site. These boundary conditions are illustrated in Fig.~\ref{fig:tiling-boundary-conditions}.

The spectral gap of the thermodynamic limit Hamiltonian acting on a system of size $L \times L$ is thus given by the spectral gap of the finite-size Hamiltonian acting on a line with length of the largest square border that fits into this size.
Let $k$ be the largest integer such that $4^k < L$. 
Then the maximum fitting border has length $n = 4^k = \bigO(L)$ and the corresponding spectral gap is $1/\poly(n)$ (see Lem.~\ref{lem:spectral-gap}). 
It follows that the spectral gap of the Hamiltonian $H_\text{TL}$ (with altered tiling as described above) acting on an $L \times L$ patch is $1/\poly(L)$.
(Note: One might worry that this bound of the spectral gap implies a poly-time solution to the classical tiling problem by preparing and measuring the ground state. This would be unexpected since the tiling problem in general has exponentially many possibilities. However, we only solve a \textit{specific} instance of the classical tiling problem for which the size $n$ solution is already known.)


For periodic boundary conditions we restrict to odd system sizes and implement a two-dimensional version of the construction from Sec.~5 of Ref.~\cite{gottesman2009}: We add yet another layer to the local Hilbert space and allow marker options $A, B$, and $I$ in this layer. Both in vertical and horizontal directions we put a cost $+2$ on $AA$, $BB$ configurations on adjacent sites and an energy cost $+1$ for configurations $AI$, $BI$, $IA$, and $IB$ on adjacent sites. This results in a ground state with exactly one straight horizontal and one straight vertical edge formed by the $I$'s. These lines can be used in place of the open boundary. The ground state is degenerate between the various boundary positions. (If a unique ground state is necessary then one could implement a mechanism that moves the boundary one site over at the end of the circuit computation to get a ground state which is the superposition of all boundary positions.)




\subsubsection{Practical concerns regarding the choice of system size} \label{sec:size-discussion}

Several parts of our construction work only for highly-specific system sizes:
For the open boundary conditions the Hamiltonian and the GSED are well-defined for all system sizes and the thermodynamic limit indeed converges. However, when operating on a finite patch of size $n$, the ground state energy density on that size gives information about some smaller TI-circuits, the largest of which has size $f(n)$ where $f(n)$ is a function resulting from
the condition imposed above, i.e. $f(n) = \max(n_x \,|\, n_x \leq n)$.
Because the chosen sizes are exceedingly rare (cf.\ $n_x = 4^{-b} \cdot \left( 4 \binupuparrows (x+b+1) \right)$), the function $f(n)$ is polynomially related to $n$ for only a highly specific subset of system sizes. In fact, the repeated exponentiation grows so quickly that, for a given size $n$, typically the rounded-down $n_x$ of the required form is at most logarithmic in $n$.
Practically, this means that when a fixed number of qubits is available on a quantum simulator then it is expected that the GSED of $H_\text{TL}$ on the corresponding patch is only logarithmically precise for estimating the TL expectation values of TI circuits. However, there are very specific qubit numbers for which it gives polynomial precision.
Realistically, on a fixed-size quantum simulator it will anyway be preferable to use the finite-size circuit-encoding Hamiltonian instead of the thermodynamic limit construction. 
Still, one might wish to have a TL construction whose typical case also gives a circuit encoding with polynomial overhead. To do this, we recall that the issue of exceedingly rare $n_x$ conditions was only necessary for the extraction of the individual expectation values from $\alpha_0$. But, as we noted, in the typical case $f(n)$ is at most logarithmic in $n$. Hence, expectation values of the $f(n)$-sized circuit are typically computable on a classical computer in $\poly(n)$ time. So, if the conditions for letting a specific square size $4^k$ contribute to $\alpha_0$ (i.e. for performing the Hadamard test) are altered such that the largest square which fits in the simulated system always contributes, then it would (in the typical case) still be possible to extract all contributing expectation values from $\alpha_0$. 
Because of the tiling modifications imposed above, we can achieve this by skipping the system size restrictions whenever a chain is placed on the boundary of the system. Above we have already placed local edge markers on this boundary and the Turing machine can easily check for the presence of these markers.
The thermodynamic limit remains well-defined under these changes because the newly included contribution vanishes polynomially with the system size
(see Eqn.~\ref{eqn:alpha_0-sim}).

In the case of periodic boundary conditions the ground state energy density construction has the additional requirement of odd system size (see Sec.~\ref{sec:TL_spectral_gap}). On even system sizes the tiling ground state ceases to be unique and the spectral gap may be too small for adiabatic computation. 
From a practical point of view this is likely not an issue since removing one qubit from a quantum simulator is usually easy.
However, for mathematical correctness it is then necessary to redefine the thermodynamic limit to include only odd system sizes.

\section{Complexity of open quantum systems} \label{sec:open-quantum-sys}

We now turn our attention to the complexity that can be encoded in the computation of properties on open quantum systems. 

We will show that translation invariant dissipative quantum computation is at least as powerful as computation with translation invariant quantum circuits, for both finite systems (Thm.~\ref{thm:circuit-Lindblad-finite}) and the thermodynamic limit (Thm.~\ref{thm:circuit-Lindblad-TL}), and discuss the consequences of these results in regard to stable quantum computation.

\subsection{TI Circuit-to-Lindbladian map} \label{sec:circuit-to-Lindblad-finite}

We will construct an encoding of the TI Circuit Problem into the TI Lindbladian Problem. If the Lindbladian Problem is considered with respect to \textit{finite}, \textit{two-dimensional} systems then such a mapping follows immediately from Ref.~\cite{kashyap2025} by imposing a TI circuit in the geometrically local construction. For the \textit{finite}, \textit{one-dimensional} setting, it will be a direct extension of our circuit-to-Hamiltonian map from above whereas for the \textit{thermodynamic limit} mapping we will need to carefully engineer an aperiodic structure on which we superimpose various finite one-dimensional encodings.

We begin by reviewing the construction from Ref.~\cite{verstraete2009}, which has an explicit clock register. 
Its Lindbladian 
$$ 
    \mathcal{L}_n 
    = \mathcal{L}_\text{init} + \mathcal{L}_\text{prop}
    = \sum_{i=1}^{n} \mathcal{D}_{L^\text{init}_i} + \sum_{t=1}^{T} \mathcal{D}_{L^\text{prop}_t} 
$$
contains jump operators
$
    L^\text{init}_i =  \ketbra{0}{1}_i \otimes \ketbra{0}{0}_t
$
which initialize the data qubits
and jump operators
\begin{equation}    \label{eqn:jump_ops_prop}
    L^\text{prop}_t = U_t \otimes \ketbra{t}{t-1} + U_t^\dagger \otimes \ketbra{t-1}{t} 
\end{equation} 
that propagate the clock and apply the gates. For a translation invariant circuit, the gate $U_t$ is the 2-qubit unitary $U$ applied at the neighboring sites relevant to the $t$-th step.
The unique fixed point of this Lindbladian is the uniform mixture 
\begin{equation} \label{eqn:fixed_point_with_clock_reg}
    \sigma = \frac{1}{T+1} \sum_{t = 0}^{T} \ketbra{\psi_t}{\psi_t} \otimes \ketbra{t}{t}
\end{equation}
over all time-steps of the circuit 
and -- with modified initialization jumps 
\begin{equation}    \label{eqn:jump_ops_init}
    L^\text{init}_i =  \ketbra{0}{1}_i \otimes \sum_{s=0}^{i-1} \ketbra{s}{s}_t
\end{equation} --
it was shown in Lemma~16 of Ref.~\cite{kashyap2025} that this Lindbladian is fast mixing.

For the translation invariant setting, we use the Hilbert space from our TI Circuit-to-Hamiltonian map with various pointers representing the clock register according to Fig.~\ref{fig:clock_states}. The full system is now a one-dimensional chain of length $n+2$ which encodes a TI circuit on $n$ qubits.
Using this representation of the clock register in place of the state $\ket{t}$ in Eqns.~\ref{eqn:jump_ops_init} and \ref{eqn:jump_ops_prop} produces translation invariant jump operators for initialization and propagation corresponding to the transition sequence discussed in the previous sections. 
(For an exact match with the initialization jumps, we introduce an extra initial state on the clock track, which takes the place of $\dot{\blankR}$ in the initial configuration, so that the initialization jumps can condition on it, and which is replaced by $\ddot{\blankL}$-blanks when the $\initright$-pointer passes. The data sites are reset while the marked initial pointer is present.
The rest of the construction goes through and, in particular, there is still a well-defined set of characters that can follow any given state.)

There are now states in the Hilbert space which are not part of the encoding sequence and so it is necessary to introduce additional jump operators that restrict to the valid computational subspace.
We recall the local condition given
by the regular expression in Eqn.~\ref{eqn:regex}. Note that the edges of the system, i.e. the positions where the computational subspace requires bracket-states, 
can be identified with TI jumps using only the open boundary conditions\footnote{For instance, use a marker layer with states $b$ (bulk), $e$ (excited), $l$ (left) and $r$ (right). To each pair of neighboring sites apply $(\ketbra{b}{e} + I)\otimes I$ and $I \otimes (\ketbra{b}{e} - I)$. In the bulk, the coherent drives between $b$ and $e$ cancel and only the decay $\ketbra{b}{e}$ remains. Additionally add unit rate jumps $\ketbra{l}{e}$ and $\ketbra{r}{e}$ on both sites of each bond, and $\ketbra{b}{l}$ on its right site and $\ketbra{b}{r}$ on its left site. 
On the left (right) edge of the system, the state is thus driven into $l$ ($r$) where it remains while all bulk sites relax to $b$. This process converges at each site independently at constant rate, so the markers reach precision $\epsilon$ in time $\bigO(\log(n/\epsilon))$. Jumps can then condition on these markers without affecting this convergence.}, so local jumps can reset misplaced brackets to $\dot{\blankR}$ and missing boundary brackets to $\leftedge$ or $\rightedge$.
Within the correctly bracketed sector, we construct the correction jump operators
\begin{equation*} 
    L^{abc\text{-correction}}_{i} = \frac{1}{\sqrt{z}} \ketbra{ac}{ab}_i
\end{equation*} 
for all states $a,b,c$ with $ab$ an invalid and $ac$ a valid pair of neighbors, with $z$ being the number of valid right neighbors of $a$, excluding the right edge. At the right edge, an invalid pair $a \rightedge$ is instead corrected by replacing $a$ (at unit rate) with a fixed state $a'$ that has the same valid left neighbors as $a$ and that may precede $\rightedge$ (cf.\ Eqn.~\ref{eqn:regex}), i.e. by two-local jumps $\ketbra{a' \rightedge}{a \rightedge}$ performing the replacements
\begin{gather*}
    \ddot{\blankL}, \clockon{\blankL}, \ddot{\runnerR}, \ddot{\runnerL} \quad \mapsto \quad \clockon{\runnerR},  
    \\
    \dot{\blankL} \quad \mapsto \quad \dot{\runnerR},
    \\
    \ddot{\blankR} \quad \mapsto \quad \clockon{\blankR}.
\end{gather*}
We thereby push any deviation from the computational subspace rightwards through the system until it is removed at the right edge. 
The fast mixing property of these corrections can be made rigorous either by implementing the dissipative state engineering of the penalty Hamiltonian via Ref.~\cite{verstraete2009}, or by applying Lem.~\ref{lem:poly_seq_mixing} from App.~\ref{app:DSE_Lemma} with the potential $F$ therein taken as the distance of the leftmost defect (= invalid pair of neighbors) from the right edge, i.e. $F = n + 2 - i$ if the leftmost defect is located at sites $(i, i+1)$ on the chain of $n +2$ sites, and $F = 0$ on valid clock configurations, so that $0 \leq F \leq S(n) = \bigO(n)$. 
A correction acting on the leftmost defect decreases $F$ by at least one, at total rate $z \cdot \frac{1}{z} = 1$ (and with a unit-rate jump at the right edge), whereas no jump increases $F$ since corrections never affect the validity of pairs to their left. 
The initialization jumps act only on the data and the propagation jumps do not change the validity of any pair, so these commute with $F$.
Thus all conditions of the Lemma hold (within the correctly bracketed sector), and the Lemma applies to the full Lindbladian including initialization, propagation and correction terms.


The preparation of the correct brackets and the fast correction of invalid states can be combined with the fast mixing property of $\mathcal{L}_\text{init} + \mathcal{L}_\text{prop}$ inside the computational subspace to yield overall fast mixing towards the unique fixed point $\sigma$ of $\mathcal{L}_\text{init} + \mathcal{L}_\text{prop} + \mathcal{L}_\text{corr}$ (see also the proof of Lemma~7 in \cite{kashyap2025}).
This concludes the map of the TI circuit to the TI Lindbladian in one dimension, thereby proving Thm.~\ref{thm:circuit-Lindblad-finite}.


\subsection{Thermodynamic limit of the TI circuit-to-Lindbladian map} \label{sec:circuit-to-Lindblad-TL}

Let us now address Theorem~\ref{thm:circuit-Lindblad-TL}, i.e. the complexity statement in the thermodynamic limit. To prove this, we will encode the TI Circuit in the TL (Problem~\ref{prob:TI-circuit-TL}) into the fixed point of a TI Lindbladian in the TL (Problem~\ref{prob:TI-Lindbladian-TL}).

In a similar fashion as the TL circuit-to-Hamiltonian map, the construction is based on the aperiodic structure of the Robinson tiles. Once the aperiodic pattern from Fig.~\ref{fig:Robinson-tiling}.c is produced in a layer of the Hilbert space, we apply our one-dimensional encoding Lindbladian on the sites where the edges of the increasingly large squares are found. The expectation value of a chosen observable in the thermodynamic limit then encodes an increasing sequence of finite-size expectation values and thus the desired approximations to the TI Circuit.

The main technical difficulty lies in the \textit{efficient} preparation of the tiling ground state in a dissipative system (Prop.~\ref{prop:dissipative-tiling}).
Ref.~\cite{verstraete2009} provides general results for Hamiltonian ground state preparation in dissipative systems. We use this to prepare the tiling ground state separately from the encoding sequence. However, the fast mixing proof requires an explicit ordering of operators for local convergence to the ground state.

\subsubsection{Dissipative engineering of the tiling ground state} \label{sec:tiling-lindbladian}

Ref.~\cite{verstraete2009} enables efficient dissipative ground state preparation for frustration-free, commuting Hamiltonians whose interaction supports, $\{\lambda_i\}$, can be ordered for sequential construction of the desired state. Specifically, any valid state on region $\Lambda_k = \bigcup_{i=1}^k \lambda_i$ must be extendable to a valid state on $\Lambda_{k+1}$ by unitary action on the new region $I_{k+1}:= \lambda_{k+1} \setminus \Lambda_k$ alone.

\begin{figure}[tb]
    \centering
    \includegraphics[width = \linewidth]{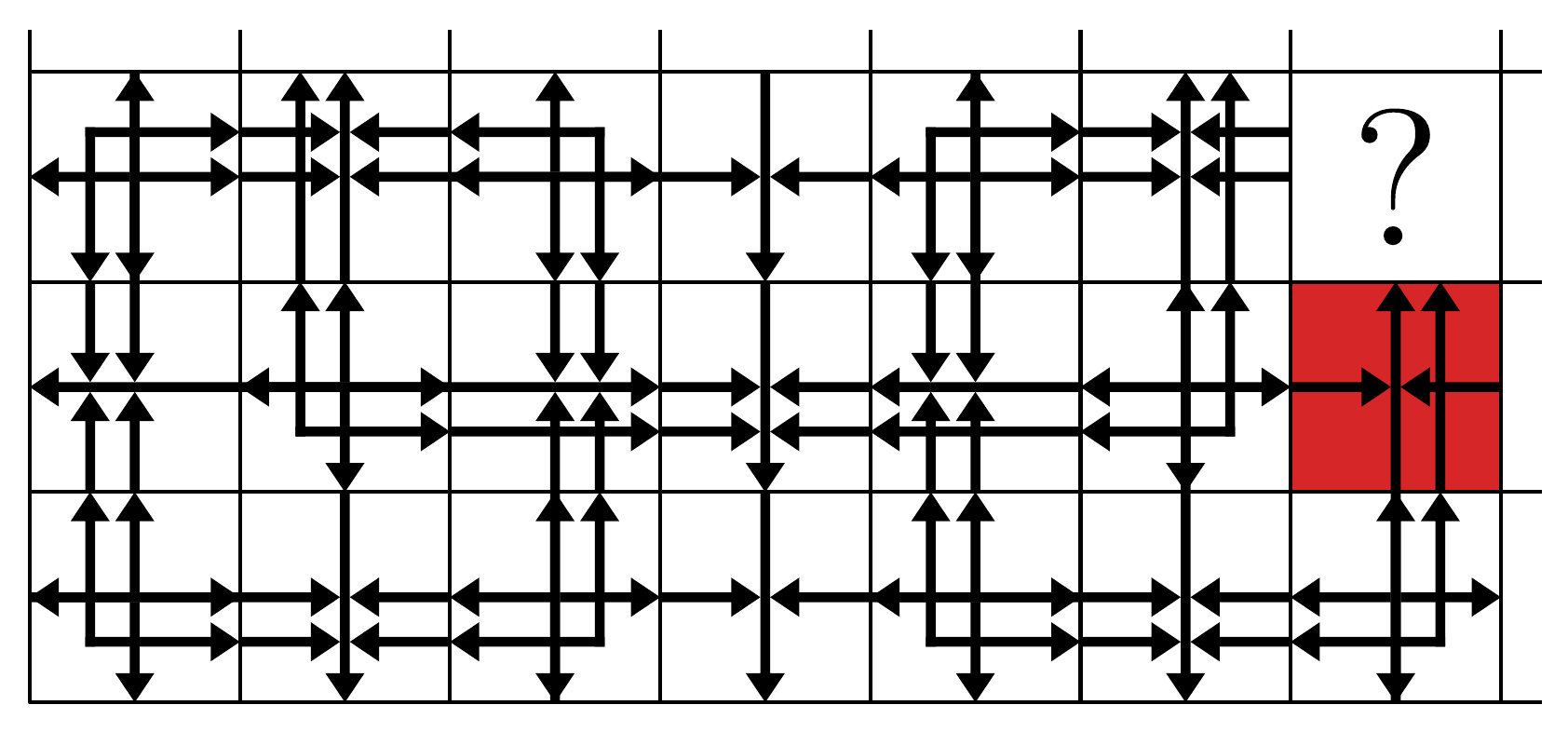} 
    \caption{\textbf{Unextendable tiling.}
    When the Robinson tiling is naively implemented via right- and upward extension of locally valid regions, it is possible to erroneously select tiles that do not follow the unique globally valid pattern. We depict one such example where this preparation scheme has become stuck in an invalid configuration. There is no tile that fits at the ?-site because the tile marked in red was chosen incorrectly from among two locally valid options.
    } 
    \label{fig:unextendable_tiling}
\end{figure}

For the Robinson tiling, the terms in the usual tiling Hamiltonian cannot be ordered in this way. One might try to order the jump operators such that valid tilings are expanded in right- and upward directions. Unfortunately, locally valid tilings are not always extendable in this way, and so it is possible to become stuck in an invalid configuration. We show an example of this in Fig.~\ref{fig:unextendable_tiling}.

One might also consider unordered jump operators that enforce valid adjacent tiles in \textit{all} directions on the lattice. In this case, it is unclear how often errors typically move across the system before annihilation. Additionally, it is possible that a tiling fault on a single edge may transition to a configuration with several tiling faults. Since tiles are frequently determined by just two of their neighbors it is quite likely that single errors produce two new errors in this way, for example when an entire arm of a mostly locally valid tiling is pointing in the wrong direction.
We expect that the general tiling problem cannot be solved in polynomial time, and thus an efficient preparation scheme must always use properties of the specific tiling at hand and cannot be applicable to generic tiling Hamiltonians.

We will instead use our knowledge of the Robinson tiling's aperiodic pattern to construct an ordered set of jump operators whose locally valid tilings are always extendable. 

\begin{figure}[tb]
    \centering
    \includegraphics[width = \linewidth]{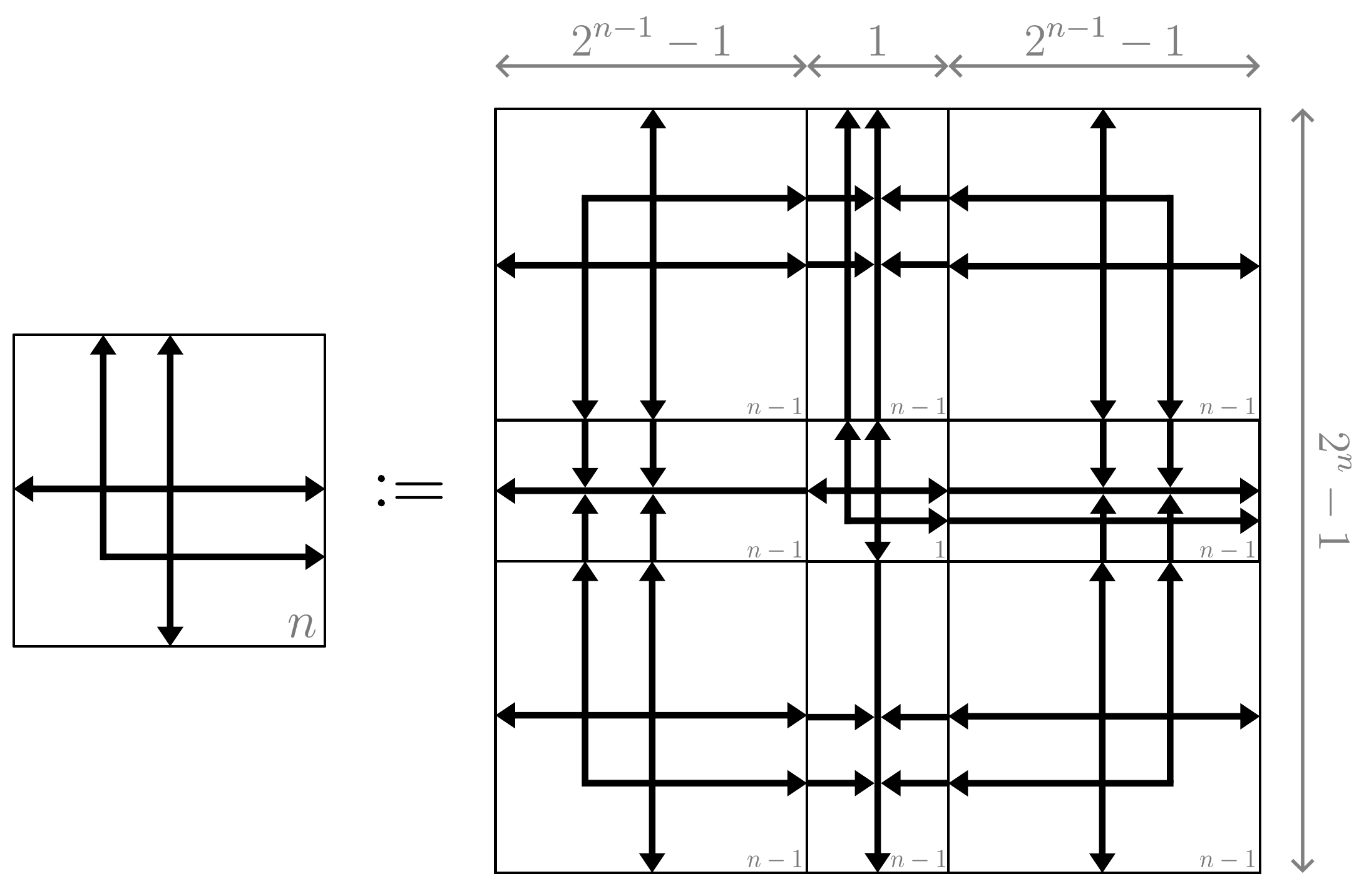} 
    \\ 
    \vspace{5pt}
    \includegraphics[width = \linewidth]{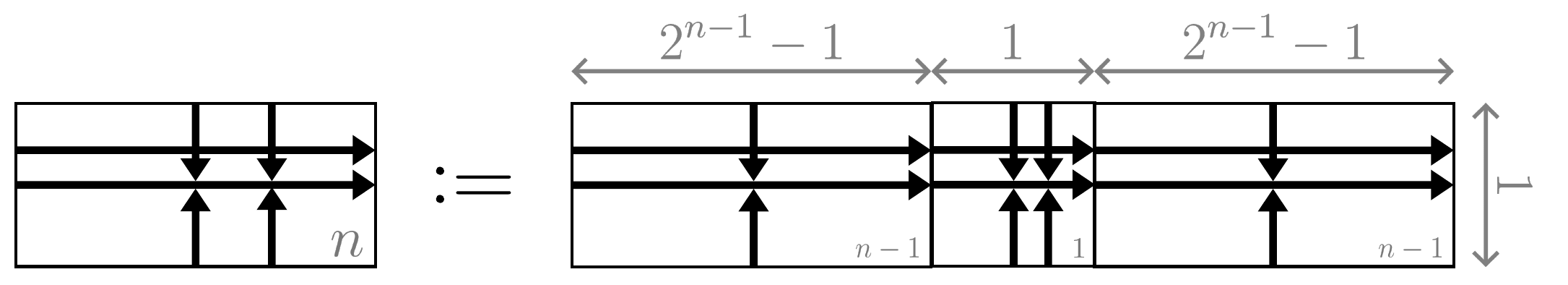}
    \caption{\textbf{Supertiles.}
    We recursively define the $n$-cross (top) and $n$-arm (bottom) by decomposing them into $(n-1)$-crosses, $1$-crosses, $(n-1)$-arms and $1$-arms.
    The $1$-cross and the $1$-arms are given by the Robinson tiles of Fig.~\ref{fig:Robinson-tiling}.
    The definition of $n$-arms with single arrows replacing the double arrows follows analogously.
    } 
    \label{fig:supertiles}
\end{figure}

Let us start by recalling the Robinson tiles from Fig.~\ref{fig:Robinson-tiling}. 
When we depict tiles, they implicitly always carry the parity marking of Fig.~\ref{fig:Robinson-tiling}, so sites with both horizontal and vertical coordinates odd require crosses. Parity violations are treated as tiling faults.
We recursively define \textit{supertiles}, $n$-crosses and $n$-arms, that capture the desired aperiodic structure according to Fig.~\ref{fig:supertiles}.
As discussed in Sec.~\ref{sec:TL_spectral_gap}, with a boundary condition on the bottom and left edges that enforces outgoing single-arrows for all edge-tiles, the system of size $2^m -1$ has a unique globally-valid tiling state given by the $m$-cross. 
The fixed-point and mixing promises in Problem~\ref{prob:TI-Lindbladian-TL} are understood along this sequence of sizes.
We want to construct jump operators which sequentially extend a locally valid configuration to this state. For this, the jumps should consistently place tiles that are not just locally valid but also part of the desired globally valid tiling state.

We will proceed directionally from the bottom left corner (identified by applying the edge-marker construction from Sec.~\ref{sec:circuit-to-Lindblad-finite} along both lattice directions). 
At each step, we shall ensure that the next tile is \textit{uniquely determined} once its bottom and left neighbors are fixed. Our jump operators will place new tiles at sites where the valid tile is uniquely specified from these local neighbors, provided that its neighbors above and to the right are blank (where present).\footnote{
    This condition is automatic for preparation from the all-blank state, but is needed to protect rebuilding from other states. The resulting $3\times 3$ jumps can be brought into the $2\times 2$ form of Problem~\ref{prob:TI-Lindbladian-TL} by grouping $2 \times 2$ virtual sites into each physical site, so that virtual $3 \times 3$ neighborhoods fit inside $2 \times 2$ physical blocks. (Sites at the edges may store an extra virtual row or column to ensure virtual side length of the form $2n + 1 = 2^{m+1}-1$.)
    }
We know that a globally valid tiling does exist and, because there is never any choice to deviate from this pattern, the preparation sequence will never be halted by unextendable configurations.

\begin{figure}[tb]
    \centering
    \includegraphics[width = 0.9\linewidth]{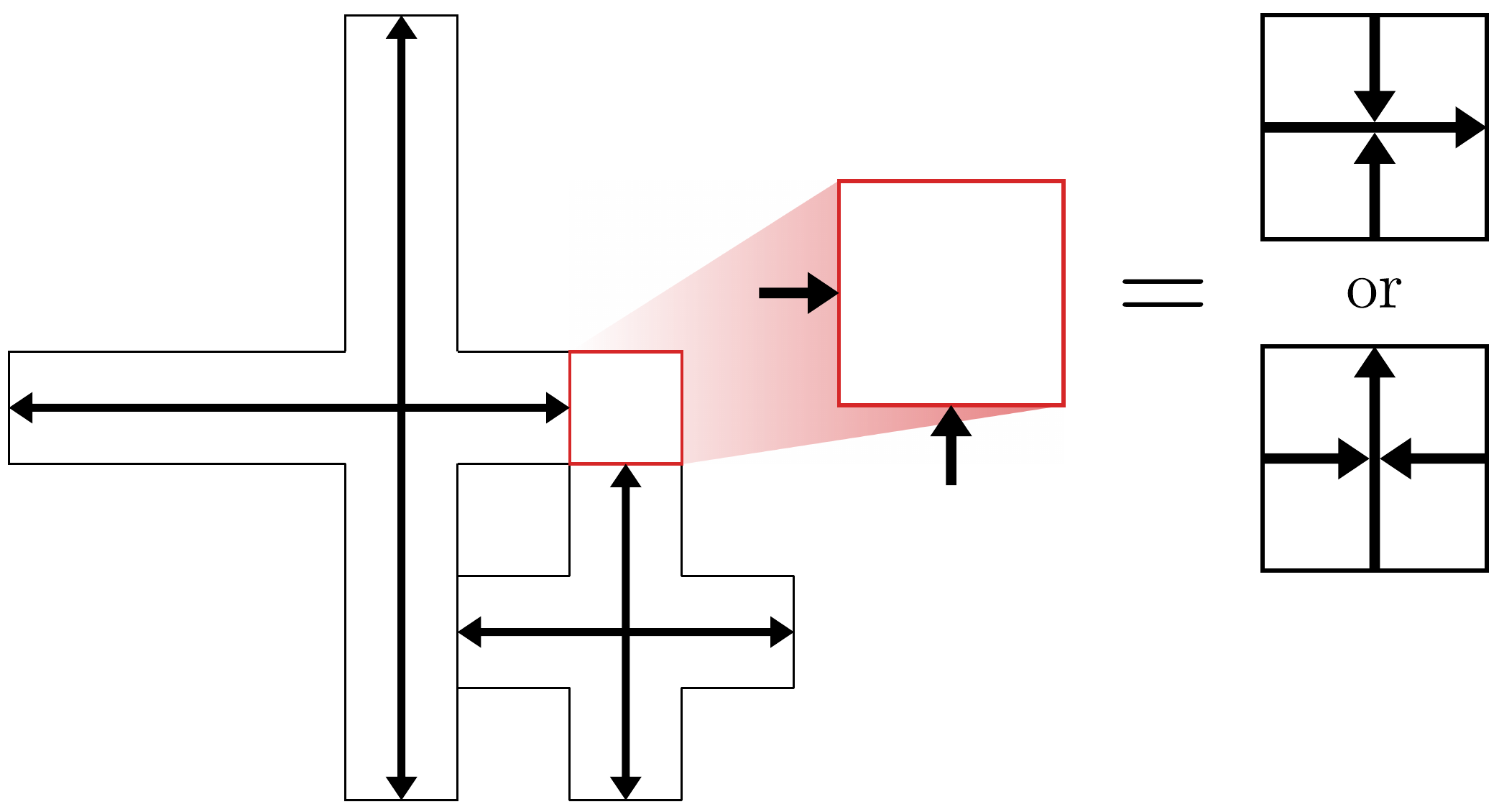} 
    \caption{\textbf{An incomplete tiling configuration.}
    When the left and bottom neighbors both point into an undetermined site, the local arm direction allows for two possible next tiles. Only one of these options fits the global pattern. We use a token system to transmit the desired arm lengths through the system.
    In this Figure, we depict only those tile markings which are relevant for the site marked in red.
    } 
    \label{fig:undetermined_tile}
\end{figure}

Let us examine the various supertiles when their left and bottom tiles are fixed. 
Almost all supertiles are uniquely specified by these neighbors: Disregarding the off-center side arrows, every tile carries one central arrow on each of its four edges. On a cross all four point outwards, whereas on an arm the arrows point inwards on all edges but one. If the arrows on the left and bottom edges of an undetermined site both point away from it (`outwards'), then its tile must be a cross. If exactly one of them points outwards, then its tile must be an arm pointing in that direction. In both cases, the orientation and the single or double arrow markings of the tile follow from those two neighbors (for now we disregard the red and green coloring of the side arrows, see below).
The only undetermined case is thus that both neighbors point into the site, meaning that its tile must be an arm pointing either up or right. Both of these options can be locally valid (see Fig.~\ref{fig:undetermined_tile}).

In terms of the supertiles of Fig.~\ref{fig:supertiles}, this case occurs precisely on the crossing points of two arms with differing lengths, of which both have incoming arrows pointing into the undetermined site. Locally it is not clear which of the two arms should extend across such a site and which of them should be terminated there. Globally, however, we know that the four arms emanating from the central cross of an $n$-cross all have the same length, and the left- and downward-pointing ones must have been completed before this cross is placed, as we place tiles from the bottom left. The correct choice is thus to extend each up or right facing arm exactly as far as the left or down facing arms that were birthed at the same cross. We will use a token system placed in another layer of the Hilbert space to transmit this information through the system with local jumps:

Each site in the token layer may hold a horizontal token $\Htoken$, or, independently, a vertical token $\Vtoken$, or neither. 
Let us first describe the horizontal direction.
New $\Htoken$-tokens are created whenever jumps place a new leftward pointing arm tile. The tokens are then moved rightwards along existing arms and through crosses. The placing of a new rightward pointing arm tile requires a $\Htoken$-token situated on its left neighbor and destroys this token. 
Similar rules apply for $\Vtoken$-tokens and the creation of vertical arm tiles so that altogether we obtain the list of jump operators for tile placement and token transport given in App.~\ref{app:tiling_jumps}.  
If the token and tiling layers are initially in the all-blank state then this gives a sequence of $\bigO(\poly(n))$ transitions which constructs the tiling ground state.
The local set of transition rules ensures that arms emanating from a cross tile are extended in right and upwards direction at most as far as the arms on the other side of the cross.
In this way, new tiles are only placed when they are known with certainty to follow the globally valid pattern.

\begin{figure*}[tb]
    \centering
    \includegraphics[width = 1.0\textwidth]{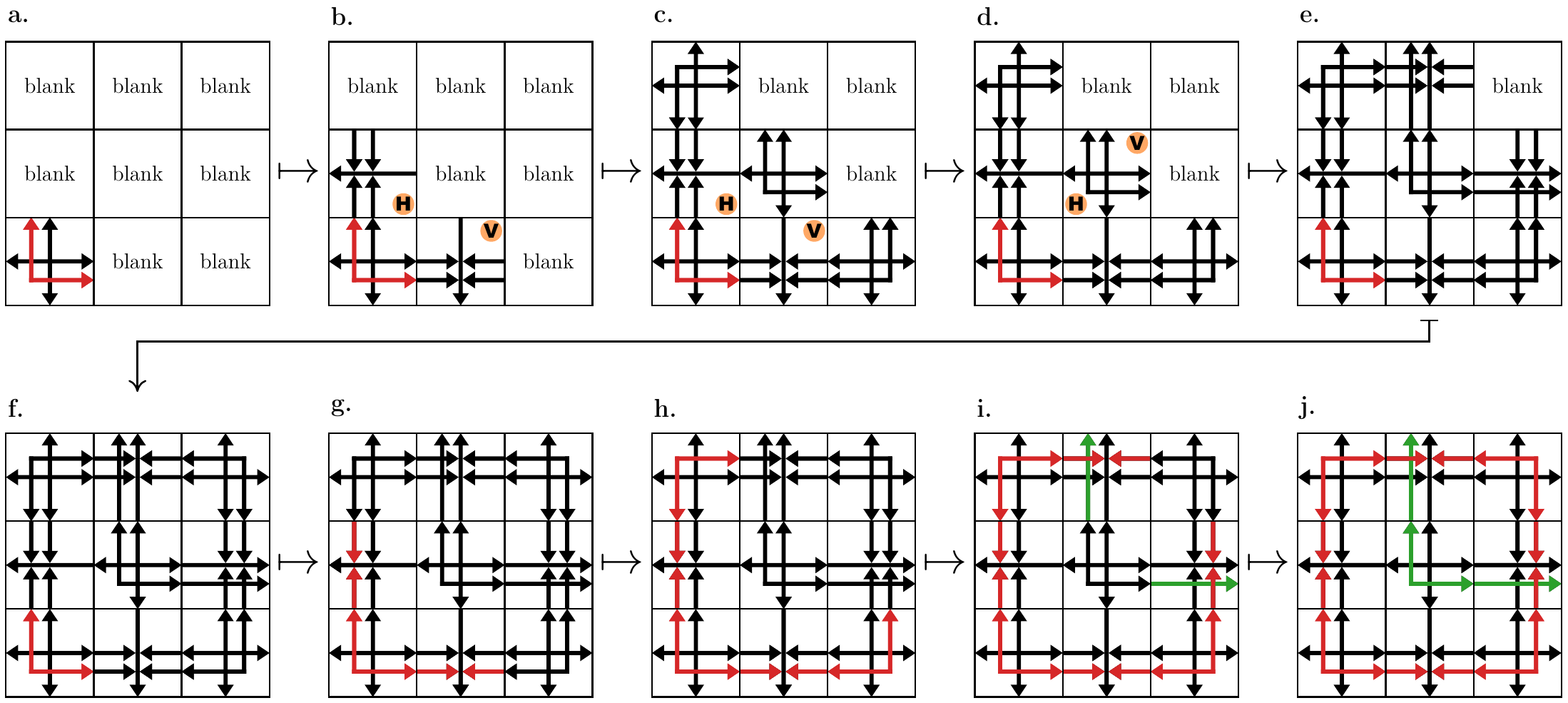} 
    \caption{\textbf{Preparation of the Robinson tiling.}
    We show the sequential preparation of the desired pattern on $L = 3$, as induced by the tiling jumps. Each arrow represents a transition after applying one or several jumps enabled in the preceding panel. The tiles are placed in up- and rightward direction starting from the corner cross (\textbf{a}) fixed by the boundary condition. The tiles are first placed with uncolored arrows using the horizontal and vertical tokens to avoid unextendable configurations (here in panels \textbf{a-f}) and the side-arrow colors subsequently propagate through neighboring tiles (here in \textbf{g-j}, in general the coloring steps may also be interspersed with the tile placements).
    }
    \label{fig:tiling-preparation-sequence}
\end{figure*}

It still remains to enforce the desired colorings of the side arrows from Fig.~\ref{fig:Robinson-tiling}.b, which were disregarded so far. The jump operators described above place tiles with uncolored side arrows, and further jumps subsequently fill in the colors when they become determined by neighboring tiles. Specifically, a side arrow adopts the color of the side arrow from any neighboring tile which it continues across the shared edge, and on tiles with two crossing side arrows (the second and fifth tiles depicted in Fig.~\ref{fig:Robinson-tiling}.b) the second side arrow at the same step receives the opposite color (meaning that crossings of two equally colored side arrows never occur), as listed in App.~\ref{app:tiling_jumps}. The boundary condition is taken to fix the side arrows of the cross in the bottom left corner of the system (identified by the markers above) to be red. Starting from that corner, the colors hence cascade through the system along the edges of larger and larger squares, not exclusively in upward and rightward direction, and eventually reach every side arrow since every square is connected by crossings to another. Every tile is colored only once so this adds at most $\bigO(n^2)$ further steps. The full preparation sequence is illustrated in Fig.~\ref{fig:tiling-preparation-sequence}.

This preparation scheme works only if the token layer is properly initialized before the placement of tiles. Let us now address the preparation from arbitrary initial configurations. Since we are merely interested in polynomial efficiency and do not concern ourselves with further optimizations, there is a simple way to achieve this: 
Whenever a tiling fault (or a lack of tokens) is found \textit{anywhere} in the system, it starts an initialization sequence that sets the faulty tiles together with their entire supporting region to blanks (in the tiling and token layers), so that the tiling can then be prepared anew from the bottom left corner.
For completeness, we describe a possible initialization sequence in App.~\ref{app:tiling_initialization}, which finishes after polynomially many steps.
The resulting fixed point is unique in the tiling layer but degenerate with respect to the token layer and thus the token subspace should be disregarded in measurements.

Let us analyze the mixing time of the tiling layer. Intuitively, we expect that all excitations decay after polynomial time because there is a $\poly(n)$-length sequence, consisting of initialization of the lattice, preparation of the tiling state via the jump operators with tokens, and coloring, which removes all excitations (see App.~\ref{app:tiling_initialization}).
This notion is formalized in App.~\ref{app:DSE_Lemma} with Lemma~\ref{lem:poly_seq_mixing}.
To apply that Lemma, we define the potential $F$ on a given configuration $x$ as 
\begin{equation} \label{eqn:potential-F-definition}
  F = \; \begin{tabular}[c]{@{}l@{}}
        maximal number of counted jumps \\
        in a jump-sequence starting from $x$.
      \end{tabular}
\end{equation}
We count jumps in the tiling and token layers according to the rules given in App.~\ref{app:tiling_initialization-potential}, i.e. \emph{we count only those jumps that make progress in rebuilding the tiling from the bottom left corner}.
Counting stops once the tiling is correct and no initializers remain.
The jump operators described above act at unit rate and indeed never increase $F$ (since any  sequence of jumps after a jump can be preceded by that jump), and any counted jump decreases $F$ by at least $1$. For each configuration that has not yet reached the target tiling configuration, there exists at least one applicable counted jump which indeed makes progress in the preparation sequence (see App.~\ref{app:tiling_initialization}), thus decreasing $F$ at unit rate. 
$S(n)$ is the maximum of $F$. 
As shown in App.~\ref{app:tiling_initialization}, any sequence of jumps contains at most $\bigO(n^6)$ counted steps, so $S(n) = \bigO(\poly(n))$.
Lemma~\ref{lem:poly_seq_mixing} then states that the fixed point $\sigma_{\mathcal{L}_n}$ of the tiling layer is unique and obeys the fast mixing property with
$$ 
    \left|\Tr(O \sigma_{\mathcal{L}_n}) - \Tr(O \e^{\mathcal{L}_n t} \rho) \right| 
    \leq 
    2 \sqrt{S(n)} \, \e^{- t / (2 S(n))} 
$$
for any initial state with correctly placed boundary-markers and observable $O$ on the tile registers. (Since the boundary-markers relax independently and exponentially fast, this can be combined into a single fast-mixing statement, as in the next Section.)

We have thus constructed a fast mixing family of Lindbladians whose unique fixed point (in the tiling layer) is given by the aperiodic Robinson tiling state, constituting a proof of Prop.~\ref{prop:dissipative-tiling}.

\subsubsection{Combining the aperiodic tiling state with the circuit encoding Lindbladian}
\label{sec:diss-tiling-and-circuit-mixing-combined}

The full Lindbladian for the TI circuit encoding in the TL consists of two components:
firstly the terms from the dissipative preparation of the tiling state, and secondly the circuit-encoding terms from the finite one-dimensional construction which act only on the edges of the aperiodic tiling pattern.

Because the circuit-encoding Lindbladian does not alter the tiling layer, their mixing times can be analyzed separately.
After a time long enough for the tiling layer to have reached the correct tiling with high probability, the circuit-encoding proceeds based on this tiling pattern. 
The circuit-encoding jumps are controlled by the tiling layer but act only on the circuit layer, so they leave the potential $F$ of Sec.~\ref{sec:tiling-lindbladian} 
invariant.
Writing $\Pi_{0}$ for the projector onto configurations with $F = 0$ (i.e. with the correct tiling, correctly placed boundary-markers and no initializers), and $\sigma_n$ for the full (tiling, marker and circuit layer) fixed point on system size $n$ (the token layer is disregarded as in Sec.~\ref{sec:tiling-lindbladian}), we have
\begin{align*}
    \| \rho(t)- \sigma_n \|_1 
    \leq{}& \left\| \e^{\mathcal{L}_n t/2} \left( \rho(t/2)  - \Pi_{0} \rho(t/2) \Pi_{0}\right) \right\|_1
    \\ &\quad + \left\| \e^{\mathcal{L}_n t/2} (\Pi_{0} \rho(t/2) \Pi_{0})  - \sigma_n \right\|_1 
\\  \leq{}& \left\| \rho(t/2)  - \Pi_{0} \rho(t/2) \Pi_{0} \right\|_1
\\ &\quad + \left\| \e^{\mathcal{L}_n t/2} (\Pi_{0} \rho(t/2) \Pi_{0})  - \sigma_n \right\|_1.
\end{align*}
The fast mixing property of the tiling layer (Sec.~\ref{sec:tiling-lindbladian}) together with the fast convergence of the boundary-markers, bounds the first term, and the fast mixing of the one-dimensional circuit-encodings within the correct tiling sector (Sec.~\ref{sec:circuit-to-Lindblad-finite}) bounds the second term, thus establishing fast mixing for the full Lindbladian family~$\mathcal{L}_n$.

The fixed point of the full Lindbladian on the tiling and circuit-encoding layers is given by the mixture over the states found in the superposition of the TL Hamiltonian ground state, i.e. by the tiling pattern with the uniform history mixtures of Eqn.~\ref{eqn:fixed_point_with_clock_reg} superimposed on all complete segments. 
We condition on having reached the final step of each computational sequence in the pattern (including a passed Turing machine test) and read out the ancilla overlap with state $\ket{1}$ at the final pointer position. With $N(n)$ clock configurations on a segment of length $n$,
this gives the well-defined thermodynamic limit 
$$
    \langle O \rangle_\infty 
    = \sum_{x=1}^{\infty} \frac{ (1-\langle O \rangle_{\sigma_{n_x}})/ 2N(n_x) }{ 4 n_x^2 } 
$$
where the circuit expectation values can be recovered with polynomial precision overhead via the same arguments as in Sec.~\ref{sec:circuit-Ham-map-TL}.
This concludes the circuit encoding.

\subsubsection{Aperiodic patterns in one-dimensional open quantum systems} \label{sec:dissipative-1d-aperiodic}

We discuss here the extension of Prop.~\ref{prop:dissipative-tiling}, and thereby of Thm.~\ref{thm:circuit-Lindblad-TL}, to the \textit{one-dimensional} setting.

It is known that local classical tiling rules with a constant number of tiles cannot enforce aperiodic patterns in one dimension. This is because, in any valid configuration of sufficient length, there must be at least one tile that appears several times on the line and if such a tile exists then the pattern between two of its occurrences can be repeated periodically ad infinitum. 
However, when considering dynamic evolution or \textit{steady states} produced under local, translation invariant interactions, this argument no longer applies. 

In our dissipative setup we use time-evolution to continuously send out Turing machine heads that enforce the desired pattern from one edge of the system. 
With this, it is possible to construct a set of local jump operators 
generating a translation invariant family of Lindbladians 
in which $\mathcal{L}_n$ acts on a line of $n$ qudits and which obeys the fast mixing property with unique fixed points $\sigma_n$ generating an aperiodic structure.
To obtain well-defined observables in the thermodynamic limit with an unbounded sequence of finite lengths contributing to the total value, we need to ensure that the various finite segment lengths have the correct density within the pattern in the limit of infinite system size.

Let us describe the specific pattern we use and how this can be generated from local rules:

We divide the line into various segments, using the notation $s_l$ for a segment of $l$ adjacent sites which are blank except for markers on the first and last site of the segment (for $l =1$ a single site carrying both markers). These segments are produced in blocks $b_0, b_1, \hdots$ with the recursive rules
\begin{align} \label{eqn:1d-recursive-rules}
    b_0 &= \ s_1,
\nonumber \\
    b_1 &= \ b_0 \oplus b_0 \oplus b_0 \oplus b_0 \oplus s_2,
\nonumber \\
    b_{k} &= \ b_{k-1} \oplus b_{k-1} \oplus b_{k-1} \oplus b_{k-1} \oplus s_{2^k}, \quad \forall k \geq 2,
\end{align}
where $\oplus$ denotes concatenation (dropped hereafter) and $|b_k|$ is the total length of the $k$-th block. Since the boundary-markers reside on the end sites of the segments themselves, the segments retain their boundaries under concatenation, e.g.\ $s_1 \oplus s_1 \neq s_2$.
With these rules, the $k$-th block spans exactly $|b_k| = 2 \cdot 4^k - 2^k$ sites. 

Other than the segment states, the tiling layer also contains block boundary states $\blockL$ and $\blockR$. These occupy separate sites and demarcate only the top-level blocks, not the copies of smaller blocks nested within them.
We enforce the state 
\begin{equation} \label{eqn:1d-aperiodic-fp-pattern}
    \blockL b_0 \blockR \blockL b_1 \blockR \blockL b_2 \blockR \hdots \blockL b_k \blockR
\end{equation}
as the unique fixed point of the pattern layer on system size $n = |b_0| + \hdots + |b_k| + 2(k+1)$ by local jumps which do the following: At the right edge of the chain (which is identified using the open boundaries as in Sec.~\ref{sec:circuit-to-Lindblad-finite}) generate pointer-states that move in a separate layer and produce the desired structure throughout the system. When such a pointer is initially generated, it moves leftwards site-by-site, annihilating if it encounters any other pointers on the way, and becoming an acting pointer-state only when it has reached the left edge, i.e. if there were no other acting pointers in the system.
When such an acting-pointer is unoccupied and encounters a local block-boundary $\blockL$, it marks this block boundary as `currently active'. The first two blocks are checked against their fixed patterns. For each subsequent block, the pointer moves back and forth between the currently active block and its left neighbor to check the four copies and verify that after these copies there's a segment twice as long as the left neighbor's final segment, as required by  Eqn.~\ref{eqn:1d-recursive-rules}.
This is possible despite locality and translational invariance of the jumps because the pointer can move through these blocks repeatedly and `count' their length by pushing markers site-by-site in parallel on both relevant portions.
When the checks are complete and the pointer has reached the right edge of the block, it turns leftwards, removes temporary block edge markers and resets on the right side of the previously active $\blockL$ marker in an unoccupied state pointing to the right. The movement repeats with the next block until the pointer finally reaches the right edge of the system where it annihilates. 
This yields the desired fixed point on the pattern layer. Note that in the pointer layer the fixed point is a mixed state over all steps of this sequence.

The entire sequence of transitions which the pointer performs has a number of steps that is polynomial in $n$, and this sequence deterministically removes all deviations from the desired aperiodic pattern. Thus, the number of transitions that remain until the leftmost acting pointer (or, if there exist defects leftwards of that acting pointer which it will not reach in the current sweep or there is no acting pointer in the system, then the next pointer generated at the right edge) has completed a full sweep, set to zero once the pattern layer is correct, constitutes a potential $F$ with which we can apply Lem.~\ref{lem:poly_seq_mixing} to establish fast mixing of the hitherto defined one-dimensional Lindbladians within the pattern layer. This then establishes the extension of Prop.~\ref{prop:dissipative-tiling} to one-dimensional systems (where the Robinson pattern is replaced by the aperiodic structure defined in Eqns.~\ref{eqn:1d-recursive-rules}, \ref{eqn:1d-aperiodic-fp-pattern}).

As before, the aperiodic structure can be used for a circuit-to-Lindblad mapping in the TL by superimposing the pattern layer with finite-sized circuit encodings.
The segment frequencies in the fixed points $\sigma_n$ following Eqn.~\ref{eqn:1d-aperiodic-fp-pattern} 
are such that in the thermodynamic limit $1/(2 l)$ of the sites are part of an $s_l$-segment for $l = 2^k$, $k \geq 0$. The block boundary-markers have vanishing density.
If required, we can match the weights $1/4n_x^2$ of the summands in Eqn.~\ref{eqn:alpha_0-sim} exactly by rescaling the observable by a factor of $1/2$ and
including segments only if their length satisfies the necessary condition checkable by a locally executed Turing machine as described in Sec.~\ref{sec:circuit-Ham-map-TL}.



\subsection{Stability to errors} 

\label{sec:lindblad-stability}

We now analyze noisy implementations of the circuit encoding Lindbladians from Thms.~\ref{thm:circuit-Lindblad-finite} and~\ref{thm:circuit-Lindblad-TL}.
%
Intuitively, dissipative quantum computers that solve problems by encoding the output within a unique fixed point hold the advantage that the solution is obtained regardless of the initial state and of error occurrences during the computation time. The fixed point functions as a basin of attraction that all states eventually converge to. When the implementation of the Lindbladian itself is imperfect, producing some omnipresent error rate $\delta$ in the system, the output may still be recovered so long as the convergence to the fixed point happens at a rate faster than the noise. 
Let us make this precise and prove Thm.~\ref{thm:stability}:

$\{ \mathcal{L}_n \}$ is the translation invariant family of circuit-encoding Lindbladians from above 
with $\sigma_{\mathcal{L}_n}$ the unique fixed point on system size $n$. 
Consider an arbitrary initial state $\rho$ on system size $n$ and a fixed local observable $O$.
We evolve for time $t$ under a perturbed Lindbladian ${\mathcal{L}_n + \delta \mathcal{N}}$ with perturbation strength $\delta$ and arbitrary bounded, local errors $\mathcal{N} = \sum \mathcal{N}_\alpha$.
Let $O_{\delta, n}(t) := 
\Tr( O \e^{(\mathcal{L}_n + \delta \mathcal{N})t} \rho )$ 
denote the evolution of expectation values on this state and 
$O_{0, n}(\infty) := \Tr( O \sigma_{\mathcal{L}_n} )$ the unperturbed fixed point expectation value. 
$\displaystyle O_{\infty} := \lim_{n \mapto \infty } O_{0, n}(\infty)$ is the thermodynamic limit in the absence of noise.
The system quickly converges to the thermodynamic limit
$$ \left| O_\infty - O_{0, n}(\infty)  \right| \leq \bigO(1/ \poly(n)) $$
and we have the fast mixing property
$$ \left| O_{0, n}(\infty)  - O_{0, n}(t) \right| \leq \bigO\left(\exp(n) \, \e^{-t / \poly(n) }\right) .$$
Further, we use the known relation between mixing time and stability of open quantum systems that results from Lieb-Robinson bounds~\cite{lieb2004, poulin2010} which limit the effective speed of information in open quantum systems with local interactions. We obtain
$$ 
    \left|  O_{0, n}(t) -  O_{\delta, n}(t) \right| \leq \delta \cdot \bigO(\poly(n)) 
$$
for all times $t$ by adapting the statement in Refs.~\cite{lucia2015, cubitt2015a}, replacing the rapid mixing condition with fast mixing and appropriately including the $n$-dependence in the upper bound. The error remains linear in $\delta$ but its prefactor is now $\poly(n)$ as the noise from $\poly(n)$ perturbation terms can accumulate at $O$ during the $\poly(n)$ mixing time.
Altogether, this yields
\begin{align*}
    \left| O_\infty - O_{\delta, n}(t)  \right| 
    &{}\leq \left| O_\infty - O_{0, n}(\infty)  \right|
        + \left| O_{0, n}(\infty)  - O_{0, n}(t) \right|
\\&\qquad
        + \left|  O_{0, n}(t) -  O_{\delta, n}(t) \right|
\\  &\overset{(1)}{\leq} \bigO\left(n^{-a} + \delta n^{b}\right) 
\end{align*}
with constants $a,b > 0$, where in $(1)$ we have chosen a sufficiently long evolution time $t = \poly(n)$. The final bound defines the function $f(\delta, n)$ in Thm.~\ref{thm:stability}.

To interpret this, note that a larger size $n$ reduces the finite-size error but increases the noise accumulated during the fast-mixing convergence. At a fixed local hardware noise $\delta$, one may choose system size $n_\delta = \Theta(\delta^{-1/(a+b)})$ to obtain
$$
    \left| O_\infty - O_{\delta, n_\delta}(t)  \right| \leq \bigO(\delta^c), \qquad c= \frac{a}{a+b}
$$
after an evolution time $t = \poly(n_\delta) = \poly(1/\delta)$. Conversely, a target precision $\epsilon$ is reached at system size $n = \poly(1/\epsilon)$ for noise up to $\delta = \bigO(\epsilon^{1/c})$.

As discussed in the summary of results, we thereby obtain a fixed computational problem, the TI Circuit Problem with a chosen worst-case unitary $U$, that we expect to be classically hard to solve for increasingly large system size $n$, i.e. for increasingly tight approximations of the thermodynamic limit. We have shown that this computational problem can not only be computed efficiently (within polynomial time in $n$) on TI quantum computers implementing circuit-model, adiabatic, or dissipative computation, but also that 
this implementation is stable against local error rates of up to $1/\poly(n)$.
This provides an explicit class of computational problems where quantum advantage over classical computation may be achieved in the presence of errors.

Possible routes towards stronger, size-independent notions of stability are discussed in Sec.~\ref{sec:conclusion}.

\subsection{Undecidability of the fast mixing property} \label{sec:lindblad-undecidability}

The efficient dissipative preparation schemes devised above for aperiodic states in one and two dimensions hold interesting implications on the topic of undecidability in open quantum systems. 
We prove here our result (Thm.~\ref{thm:undecidability})
that the fast mixing property of open quantum systems is computationally undecidable, even when the setting is constrained to local, translation invariant interactions:

Undecidability in physics is typically derived by embedding some variant of the halting problem into the problem of interest~\cite{perales-eceiza2025}. 
In our case, we proceed very similarly as the proof of undecidability of the spectral gap~\cite{cubitt2015}, which uses an explicit translation invariant Hamiltonian whose ground state energy on a chain of $n$ qudits depends on whether a universal Turing machine $\text{UTM}(x)$ halts on a chosen input $x$ in at most $\bigO(n)$ steps.
From Ref.~\cite{cubitt2015}, we obtain local, translation invariant interaction terms which encode the first $n$ steps of $\text{UTM}(x)$ in the fixed point on a chain of length $n$ via a history-state construction as in Eqn.~\ref{eqn:fixed_point_with_clock_reg}. 
We include additional terms such that, if the halting state is produced locally at any site, then the forward-transitions propagate this information throughout the entire chain so that ultimately an $\bigO(1)$ fraction of the full transition sequence has the halting state placed at all $n$ sites. 
The Lindbladian conditions locally on this halting state with an arbitrary choice of slow-mixing terms, i.e. terms whose relaxation time grows faster than any polynomial in the length of the chain.
We layer this construction on top of the aperiodic structure from Prop.~\ref{prop:dissipative-tiling} (or its one-dimensional variant) and obtain a translation invariant family of Lindbladians $\{\mathcal{L}_n (x)\}$ which obeys the fast mixing property if and only if $\text{UTM}(x)$ does not halt after any finite number of steps.
If $\text{UTM}(x)$ halts then the halting state is produced on all sufficiently long chains in the pattern, i.e. for all sufficiently large $n$, leading to a superpolynomially growing mixing time of $\mathcal{L}_n$.
It follows that the fast mixing property of translation invariant Lindbladians is undecidable.

By standard arguments~\cite{poonen2014}, computational undecidability in the sense above implies axiomatic independence in the sense of Gödel's incompleteness theorem. In our case, this means that within any sound attempt to axiomatize theoretical physics there must exist an explicit translation invariant family of local Lindbladians whose fast mixing property can be neither proven nor disproven within the chosen axiomatic system.

Finally, we remark that the undecidability statement persists even in the presence of noise. In fact, the stability problem itself, i.e. the question of whether a given translation invariant family of Lindbladians is stable in the sense of Thm.~\ref{thm:stability}, must also be undecidable by the construction above, because of the relation between stability and mixing time that was discussed in Sec.~\ref{sec:lindblad-stability}.

\section{Conclusion} \label{sec:conclusion}

We have studied the computational power of translation invariant quantum systems, a class which many physically relevant models belong to. 
Using circuit-encoding constructions that extend the established history-state technique to the translation invariant setting, we rigorously established that computation in translation invariant quantum circuits can be embedded, up to \textit{polynomial} overhead, into adiabatic evolution under local, translation invariant Hamiltonians. 
Moreover, we showed that polynomial-time evolution under local, translation invariant Lindbladians can similarly encode arbitrary such computations.
We were able to extend these results to the thermodynamic limit where we defined computational problems in terms of the \textit{precision} to which their output approximates the well-defined limit of a chosen observable. Along the way, we established new technical results for the efficient dissipative preparation of aperiodic patterns, which we then used in a separate layer of the Hilbert space to control the embedding of a monotonically increasing sequence of finite-sized circuit encodings.
A remarkable consequence of these patterns is their ability to embed the halting problem into physical properties and we deduced that the question of fast mixing in open quantum systems is in general \textit{undecidable}, even in the local, translationally invariant setting.

Our results hold notable implications regarding \textit{quantum advantage}. In particular, our circuit-encoding Lindbladian in the thermodynamic limit constitutes a \textit{fixed} computational problem which we expect to be hard for classical machines when the required output precision is increased, but which we have shown to be easy to compute in translation invariant quantum systems. This result persists even in the presence of \textit{noise}. Specifically, we proved that, if one can build a sufficiently (polynomially) large quantum computer, then the resulting output precision scales polynomially with its \textit{local} error rate.

We now discuss some open directions. The stability established in this work is size-dependent, meaning that a higher output precision requires a larger system size and a lower error rate. One might hope for even stronger statements in which the output error is bounded by $\poly(\delta)$ independently of $n$, so that the precision computable on the circuit-encoding Lindbladian is \textit{hardware-limited} in the sense of Refs.~\cite{trivedi2024, trivedi2025}, or which, under some decoding procedure, vanishes with growing $n$ below a constant noise threshold. 
We thus ask whether the class of such stable Lindbladians 
can encode hard computational tasks? 
Even if the encoded circuit is taken fault-tolerant~\cite{aharonov2008, gottesman2000} (which in the TI case requires recent constructions~\cite{dunnweber2026}), one still encounters the polynomial overhead of the circuit-to-Lindbladian map. Since the gates of the mapping are applied asynchronously, the qudits each have $\bigO(n)$ idle time between computation steps, and accumulate noise in the meantime. 
A potential solution is to protect the idling qudits within a dissipative quantum memory~\cite{dennis2002, alicki2010, pastawski2011, balasubramanian2026, dunnweber2026}, which self-corrects to suppress the error rate within the logical sector.
Since such memories deteriorate after some, polynomial or exponential, amount of time, encoding the computational output in the fixed point requires embedding the history-state construction directly in the encoding scheme itself. The precise workings of such a construction remain open. 
Note that we have placed no restriction other than strength and locality on the perturbations considered in our proofs; for realistic physical systems it may also be worthwhile to consider restricted noise models in which stronger stability results could be more feasible.

Lastly, the crucial theoretical limitation of our work lies in the assumption that translation invariant quantum circuits are classically hard. 
Verifying this assumption remains an open problem.
We also mention that our constructions are not optimized with respect to the local dimension of the Hilbert spaces and we expect that the necessary number of states can be significantly improved upon in the future.

\begin{acknowledgments}
We thank Ehud Altman, Samuel J. Garratt, Jeongwan Haah, Matteo Ippoliti, David M. Long, and Tibor Rakovszky for helpful discussions.
This research is part of the Munich Quantum Valley, which is supported by the Bavarian state government with funds from the Hightech Agenda Bayern Plus.
J.I.C. acknowledges funding through the project THEQUCO within the Munich Quantum Valley.
G.S. acknowledges funding from the Deutsche Forschungsgemeinschaft under Germany's Excellence Strategy EXC2111--390814868.
R.T. acknowledges funding from the European Union's Horizon Europe research and innovation program under the project ToNQS with grant agreement no.~101221560.
\end{acknowledgments}


\FloatBarrier 



\bibliography{bibliography}

\onecolumngrid 

\appendix

\begin{appendices}


\section{Hardness of higher-dimensional ground state problems} \label{app:higher-dimensions}

In the main text we have shown how the TI Circuit Problem can be encoded into the ground state of a one-dimensional TI Hamiltonian (Thm.~\ref{thm:circuit-Ham-finite}). Here, we extend these results to TI Hamiltonians on higher dimensional lattices.

We consider the $D$-dimensional square lattice $\Lambda_n = \{1,\hdots,n\}^D$ of side length $n$. 
For a given instance of the TI Circuit Problem, let $h$ be the local interaction of the one-dimensional TI Hamiltonian Problem which encodes this circuit via Thm.~\ref{thm:circuit-Ham-finite}. The higher-dimensional TI Hamiltonian Problem is specified by a set of local terms $\{h^1, h^2, \hdots, h^D\}$ so that the total Hamiltonian acts on $\Lambda_n$ by applying these interactions to each pair of neighboring qudits in $D$ directions, i.e. 
$ H_n = \sum_{\mathbf{i} \in \Lambda_n} \sum_{j=1}^D h^j_{\mathbf{i},\mathbf{i}+\mathbf{e}_j} $
with $\mathbf{e}_j = (0, \hdots, 1, \hdots, 0)$ denoting the unit vector in direction $j$.
We obtain the $D$-dimensional circuit-encoding Hamiltonian by setting
$h^1 = h$ and $h^2 = \hdots = h^D = 0$, so that the one-dimensional circuit encoding is reproduced along the first spatial direction.
Thus, the TI Circuit Problem reduces to the TI Hamiltonian Problem on the $D$-dimensional square lattice, up to polynomial overhead.
Similar results may be obtained for other lattice geometries.

\section{Thermodynamic limit of the TI Circuit Problem} \label{app:TL-of-circuit}

The definition of Problem~\ref{prob:TI-circuit-TL} requires some output that is approximated increasingly well as $n \mapto \infty$. One could directly assume that the given translation invariant circuit yields a well-defined limit $\langle O \rangle_{U, \text{TL}} = \lim_{n \mapto \infty} \langle O \rangle_{U, n}$ for the given observable $O$.
Here, we note that this assumption can be loosened without affecting the proofs of Thms.~\ref{thm:circuit-Ham-TL} and \ref{thm:circuit-Lindblad-TL}. 
We will assume that the reader is already familiar with the proof of Thm.~\ref{thm:circuit-Ham-TL}.

Let us consider the minimal requirements on the TI Circuit Problem with which our proof would go through. 
Suppose we can estimate the ground state energy density of any TI Hamiltonian to precision $\epsilon$. By the circuit-to-Hamiltonian map of Sec.~\ref{sec:circuit-Ham-map-TL} this enables us to compute the expectation values $\langle O \rangle_{U, n}$ on a chosen TI Circuit for system sizes 
$n \in \{ n_x = 4^{k_x} \;\mathrm{s.t.}\; n_x \leq \bigO(1/\poly(\epsilon)) \}$.
Further, we may include an arbitrary Turing machine in the construction and let its output on segments of length $n_x$ determine whether this size should partake in the local Hadamard test. 
This modifies the sequence of accessible circuit sizes.
Specifically, we can include a Turing machine that, when acting on tape length $n_x$, takes polynomial time to either determine that this size should be skipped or to put a marker on the tape with some distance $m_x$ from the left edge. The ground state energy density of the resulting TI Hamiltonian then encodes the expectation values on circuits with $m_x$ qubits. Not all sequences can be generated in this way as we must require polynomial-time computability, 
an upper bound that can be checked in polynomial time (for skipping sizes where the tape is too short for writing the next number in unary),
and polynomial encoding overhead (each size $m_x$ must be encoded on a chain of length $n_x$, with $m_x \leq n_x \leq \poly(m_x)$, so that the size required for the circuit-encoding-Hamiltonian still scales polynomially with the target precision).
We can thus redefine Problem~\ref{prob:TI-circuit-TL} to take as a parameter such a monotonically increasing, poly-time computable integer sequence $(m_x)_{x \in \mathbb{N}}$. 
The task is to obtain the expectation values $\left( \langle O \rangle_{U, m_x} \right)_{x \in \mathbb{N}}$ on circuits of sizes $m_x$. 
By the circuit-to-Hamiltonian map, obtaining the first $1/\poly(\epsilon)$ of these expectation values (i.e. estimating the sequence $( \frac{1}{m_x^2} \langle O \rangle_{U, m_x} )$ to within absolute precision $\poly(\epsilon)$) reduces to estimating the constructed TI Hamiltonian ground state energy density to precision $\poly(\epsilon)$. This carries over to the circuit-to-Lindbladian construction.

\section{Other circuit patterns} \label{app:other-circuits}


\subsection{Encoding a brickwork circuit} \label{app:brick_circuit}

In Sec.~\ref{sec:circuit-Ham-map-finite}
we have constructed a Hamiltonian which implements $d=n$ rounds of a sequential translation invariant circuit (see Fig.~\ref{fig:circuit_sketch}). To instead encode a brickwork circuit pattern, we need to alter this construction as follows:

We add another marker-state to each site which indicates the parity of the distance from the current site to the left edge. Thus the initial state of the qudits is 
\begin{align*}
    \leftedge &\clockon{\initright} \dot{\blankR} \dot{\blankR} \dot{\blankR} \hdots \dot{\blankR} \rightedge  \\
    &\markerA \markerB \markerA \markerB \hdots \hdots 
\end{align*}
where \textsc{a} stands for odd and \textsc{b} for even parity distance. 
We can achieve this by adding into $H_\text{penalty}$ all constraints of the form 
\begin{equation*}
    \ketbra{ \overset{\Asterisk}{\leftedge} \underset{\markerB}{\overset{\Asterisk}{\Star}} }
    { \overset{\Asterisk}{\leftedge} \underset{\markerB}{\overset{\Asterisk}{\Star}} }
    ,
    \ketbra{ \underset{\markerB}{\overset{\Asterisk}{\Star}} \underset{\markerB}{\overset{\Asterisk}{\Star}} }
    { \underset{\markerB}{\overset{\Asterisk}{\Star}} \underset{\markerB}{\overset{\Asterisk}{\Star}} }
    ,
    \ketbra{ \underset{\markerA}{\overset{\Asterisk}{\Star}} \underset{\markerA}{\overset{\Asterisk}{\Star}} }
    { \underset{\markerA}{\overset{\Asterisk}{\Star}} \underset{\markerA}{\overset{\Asterisk}{\Star}} }
\end{equation*}
where the top asterisk can stand for either the clock symbol or one or two dots and the central asterisk can stand for any pointer or waiting state symbol.

We also alter the transition rules from above according to the marker such that site pairs $\!\!\markerA\!\!\!\!\markerB\!\!$ are acted on when the pointer moves rightwards and site pairs $\!\!\markerB\!\!\!\!\markerA\!\!$ are acted upon on the way back when the pointer moves leftwards. In other words, the transition terms become
\begin{align*}
        - \frac{1}{2}\,  U          \otimes 
            \ketbra{ \underset{\markerA}{\overset{\Asterisk}{\Star}} \underset{\markerB}{\overset{\Asterisk}{\runnerR}} }
            { \underset{\markerA}{\overset{\Asterisk}{\runnerR}} \underset{\markerB}{\overset{\Asterisk}{\Star}} }& 
        - \frac{1}{2}\,  U^\dagger\! \otimes 
            \ketbra{ \underset{\markerA}{\overset{\Asterisk}{\runnerR}} \underset{\markerB}{\overset{\Asterisk}{\Star}} }
            { \underset{\markerA}{\overset{\Asterisk}{\Star}} \underset{\markerB}{\overset{\Asterisk}{\runnerR}} } 
        + \frac{1}{2} \,\IwidthU         \otimes             
            \ketbra{ \underset{\markerA}{\overset{\Asterisk}{\runnerR}} \underset{\markerB}{\overset{\Asterisk}{\Star}} }
            { \underset{\markerA}{\overset{\Asterisk}{\runnerR}} \underset{\markerB}{\overset{\Asterisk}{\Star}} } 
        + \frac{1}{2} \, \IwidthU        \otimes 
            \ketbra{ \underset{\markerA}{\overset{\Asterisk}{\Star}} \underset{\markerB}{\overset{\Asterisk}{\runnerR}} }
            { \underset{\markerA}{\overset{\Asterisk}{\Star}} \underset{\markerB}{\overset{\Asterisk}{\runnerR}} } 
\nonumber \\
        - \frac{1}{2}\, \IwidthU          \otimes 
            \ketbra{ \underset{\markerB}{\overset{\Asterisk}{\Star}} \underset{\markerA}{\overset{\Asterisk}{\runnerR}} }
            { \underset{\markerB}{\overset{\Asterisk}{\runnerR}} \underset{\markerA}{\overset{\Asterisk}{\Star}} }& 
        - \frac{1}{2}\,  \IwidthUdag          \otimes 
            \ketbra{ \underset{\markerB}{\overset{\Asterisk}{\runnerR}} \underset{\markerA}{\overset{\Asterisk}{\Star}} }
            { \underset{\markerB}{\overset{\Asterisk}{\Star}} \underset{\markerA}{\overset{\Asterisk}{\runnerR}} } 
        + \frac{1}{2} \, \IwidthU         \otimes             
            \ketbra{ \underset{\markerB}{\overset{\Asterisk}{\runnerR}} \underset{\markerA}{\overset{\Asterisk}{\Star}} }
            { \underset{\markerB}{\overset{\Asterisk}{\runnerR}} \underset{\markerA}{\overset{\Asterisk}{\Star}} } 
        + \frac{1}{2} \, \IwidthU         \otimes 
            \ketbra{ \underset{\markerB}{\overset{\Asterisk}{\Star}} \underset{\markerA}{\overset{\Asterisk}{\runnerR}} }
            { \underset{\markerB}{\overset{\Asterisk}{\Star}} \underset{\markerA}{\overset{\Asterisk}{\runnerR}} } 
\end{align*}
for transitions in which the pointer moves rightwards, and 
\begin{align*}
        - \frac{1}{2}\,  \IwidthUdag        \otimes 
            \ketbra{ \underset{\markerA}{\overset{\Asterisk}{\Star}} \underset{\markerB}{\overset{\Asterisk}{\runnerL}} }
            { \underset{\markerA}{\overset{\Asterisk}{\runnerL}} \underset{\markerB}{\overset{\Asterisk}{\Star}} }& 
        - \frac{1}{2}\, \IwidthU \otimes 
            \ketbra{ \underset{\markerA}{\overset{\Asterisk}{\runnerL}} \underset{\markerB}{\overset{\Asterisk}{\Star}} }
            { \underset{\markerA}{\overset{\Asterisk}{\Star}} \underset{\markerB}{\overset{\Asterisk}{\runnerL}} } 
        + \frac{1}{2} \, \IwidthU       \otimes             
            \ketbra{ \underset{\markerA}{\overset{\Asterisk}{\runnerL}} \underset{\markerB}{\overset{\Asterisk}{\Star}} }
            { \underset{\markerA}{\overset{\Asterisk}{\runnerL}} \underset{\markerB}{\overset{\Asterisk}{\Star}} } 
        + \frac{1}{2} \,\IwidthU         \otimes 
            \ketbra{ \underset{\markerA}{\overset{\Asterisk}{\Star}} \underset{\markerB}{\overset{\Asterisk}{\runnerL}} }
            { \underset{\markerA}{\overset{\Asterisk}{\Star}} \underset{\markerB}{\overset{\Asterisk}{\runnerL}} } 
\nonumber \\
        - \frac{1}{2}\,  U^\dagger\!          \otimes 
            \ketbra{ \underset{\markerB}{\overset{\Asterisk}{\Star}} \underset{\markerA}{\overset{\Asterisk}{\runnerL}} }
            { \underset{\markerB}{\overset{\Asterisk}{\runnerL}} \underset{\markerA}{\overset{\Asterisk}{\Star}} }& 
        - \frac{1}{2}\,  U          \otimes 
            \ketbra{ \underset{\markerB}{\overset{\Asterisk}{\runnerL}} \underset{\markerA}{\overset{\Asterisk}{\Star}} }
            { \underset{\markerB}{\overset{\Asterisk}{\Star}} \underset{\markerA}{\overset{\Asterisk}{\runnerL}} } 
        + \frac{1}{2} \,  \IwidthU     \otimes             
            \ketbra{ \underset{\markerB}{\overset{\Asterisk}{\runnerL}} \underset{\markerA}{\overset{\Asterisk}{\Star}} }
            { \underset{\markerB}{\overset{\Asterisk}{\runnerL}} \underset{\markerA}{\overset{\Asterisk}{\Star}} } 
        + \frac{1}{2} \,\IwidthU       \otimes 
            \ketbra{ \underset{\markerB}{\overset{\Asterisk}{\Star}} \underset{\markerA}{\overset{\Asterisk}{\runnerL}} }
            { \underset{\markerB}{\overset{\Asterisk}{\Star}} \underset{\markerA}{\overset{\Asterisk}{\runnerL}} } 
\end{align*}
for transitions in which the pointer moves leftwards; 
the asterisks stand for all possible symbols in the respective transition rules.

The running pointer starts on the left edge, moves along the line $n$ times from left to right and $n-1$ times from right to left, and ultimately stops on the right edge.
Thus, with this the Hamiltonian's ground state will encode the execution of $n - \frac{1}{2}$ rounds in the brickwork circuit. If we instead want to make it $n$ full rounds of the circuit, we can use the initialization pointer on its way back from right to left edge for applying the first half-round of gates.

\subsection{Encoding a polynomial number of rounds}

In the definition of Problem~\ref{prob:TI-circuit} we allow the circuit depth $d$ to be any polynomial in $n$. However, the construction in Sec.~\ref{sec:circuit-Ham-map-finite} accounts only for exactly $d=n$ rounds. 
Here, we fill this gap by explaining how a polynomial number of rounds may be executed within our Hamiltonian encoding.
The intuitive argument is that the coefficients of the polynomial are fixed parameters of the problem and so we can introduce appropriate pointers and markers for each term to build up the polynomial.

Let $d(n) = a_k n^{k} + a_{k-1} n^{k-1} + \hdots + a_0 $ be a polynomial with $a_k, \hdots, a_0 \in \mathbb{Z}_+$.
To include the various powers of $n$, we replace the clock marker $\clock$ by $2k$ distinct markers $\clock_\mathrm{R}^1$, ... $\clock_\mathrm{R}^k$ and $\clock_\mathrm{L}^1$, ... $\clock_\mathrm{L}^k$. The first one of these, $\clock_\mathrm{R}^1$, behaves in the same way as before, moving one site rightwards whenever a $\runnerL$-pointer crosses it. 
At the right edge of the system, this transitions into a $\clock_\mathrm{L}^1$ marker which moves leftwards together with the $\runnerL$-pointer in $n$ steps.
The higher-order clock pointers $\clock_\mathrm{R}^i$ are moved rightwards whenever the $\clock_\mathrm{L}^{i-1}$ marker crosses them. They each transition to $\clock_\mathrm{L}^i$ upon reaching the right edge and then move back to the left edge in unison with the $\runnerL$-pointer, taking $n$ transitions.
Thus, the $\clock_\mathrm{R}^i$ symbol cycles through the system in a sequence of $n^i$ steps.
To keep track of the coefficients, we enlarge the Hilbert space such that the left edge bracket has $\max(a_1, \hdots, a_k)$ different variants.
For each of the terms $a_i n^i$ we introduce new pointer states $\runnerRwi$ and $\runnerLwi$. They cycle through the system while moving the clock markers appropriately until the $i$-th marker $\clock_\mathrm{R}^i$ has reached the left edge once again. At this point, the edge bracket changes to a higher variant and the loop continues until $\clock_\mathrm{R/L}^i$ has cycled through the system $a_i$ times. At this point, the $\runnerLwi$-pointer resets the edge marker to the first variant and transitions to the $\runnerRwi[i+1]$ pointer. Overall this sequence stops with the final pointer $\runnerLwi[k]$ at the $a_k$-th variant of the left edge, after applying exactly the desired $d(n)$ rounds of gates.

\section{Jump operators for the Robinson tiling} \label{app:tiling_jumps}

We provide here a list of the jump operators in the tiling and token layer that are used for the dissipative engineering of the Robinson tiling state in Sec.~\ref{sec:tiling-lindbladian}.

The tiling layer is extended in right and upward direction whenever the local tile is uniquely determined from its left and bottom neighbors together with the information from the local token configuration. Apart from the bottom-left corner cross, all tiles are first placed with uncolored side arrows. Parity markings are omitted from the diagrams. Every placement below removes old tokens and probes on its target and additionally requires blank sites without initializers above and to the right of the target (where present), and all preparation jumps act only on sites without initializers. (The probe and initialization jumps are described in App.~\ref{app:tiling_initialization} below.) 

New tokens are created whenever placing new arm tiles that point left or down, i.e.
\begin{align*}
    \vcenter{\hbox{\includegraphics[height=7em]{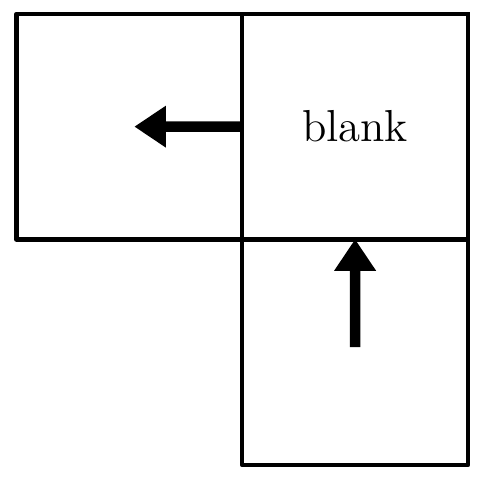}}} 
  \quad & \scalebox{2}{$\mapsto$} \quad
    \vcenter{\hbox{\includegraphics[height=7em]{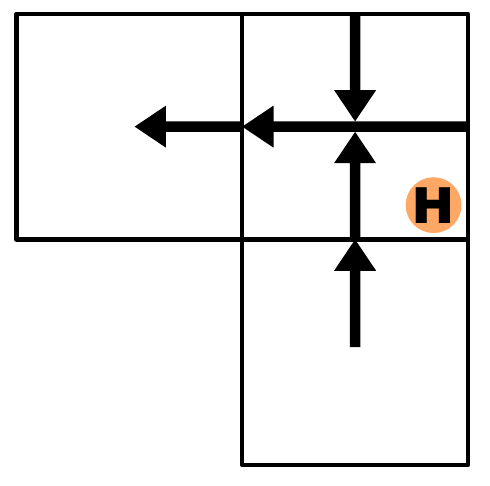}}}  
  , &
  \vcenter{\hbox{\includegraphics[height=7em]{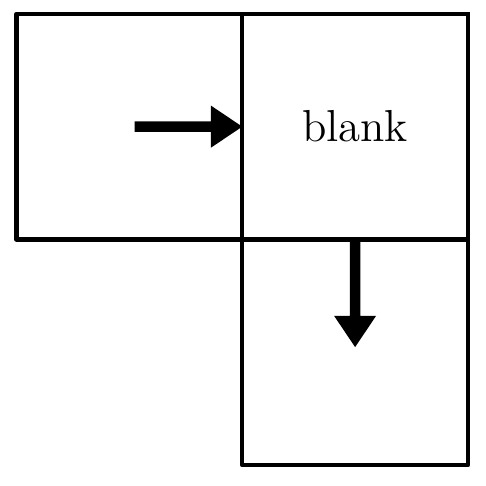}}} 
  \quad & \scalebox{2}{$\mapsto$} \quad
    \vcenter{\hbox{\includegraphics[height=7em]{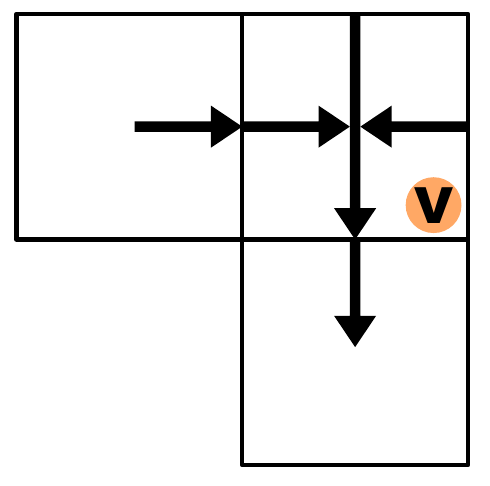}}} ,
\end{align*}
and similarly with double-arrows in place of some of the single-arrows.
The partial arrows stand for all possible tiles with the indicated marking on the corresponding edge (and on the left and bottom edges of the system the boundary arrows take the place of the missing neighbors, cf.\ Fig.~\ref{fig:tiling-boundary-conditions}).
These tokens are destroyed whenever jumps create new arm tiles that point rightwards or upwards, i.e.
\begin{align*}
    \vcenter{\hbox{\includegraphics[height=7em]{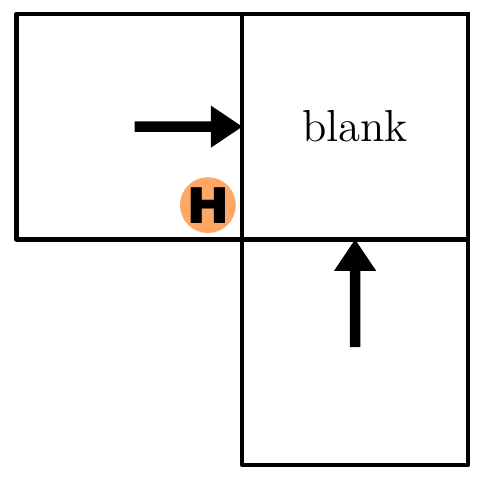}}} 
  \quad & \scalebox{2}{$\mapsto$} \quad
    \vcenter{\hbox{\includegraphics[height=7em]{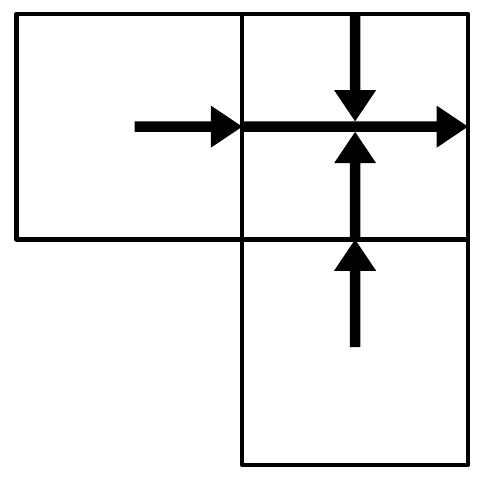}}}  
  , &
  \vcenter{\hbox{\includegraphics[height=7em]{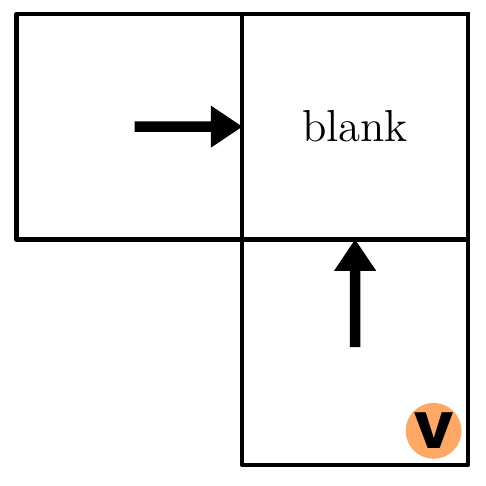}}} 
  \quad & \scalebox{2}{$\mapsto$} \quad
    \vcenter{\hbox{\includegraphics[height=7em]{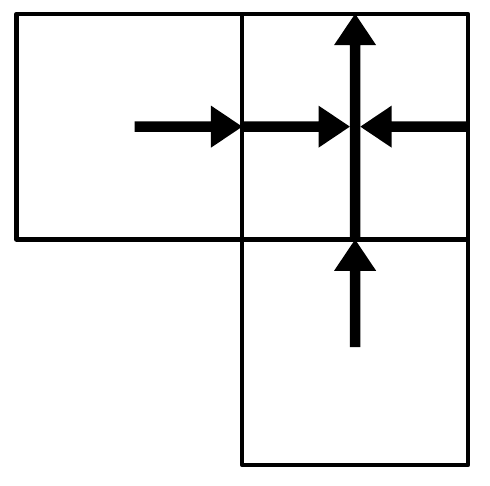}}} ,
\end{align*}
and, again, similarly with double-arrows instead of single-arrows.

The creation of new cross tiles neither creates nor destroys tokens. It occurs whenever the left and bottom neighbors both have outgoing arms, i.e.
\begin{align*}
    \vcenter{\hbox{\includegraphics[height=7em]{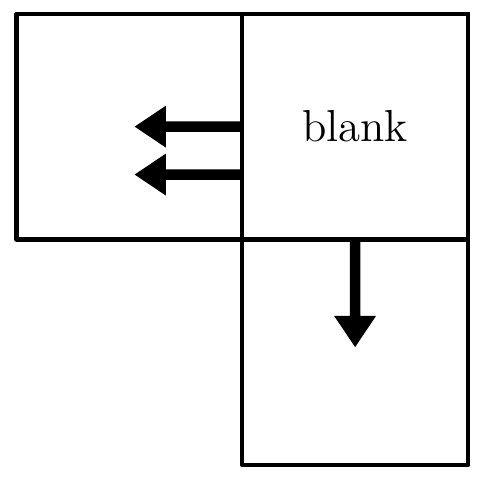}}} 
  \quad & \scalebox{2}{$\mapsto$} \quad
    \vcenter{\hbox{\includegraphics[height=7em]{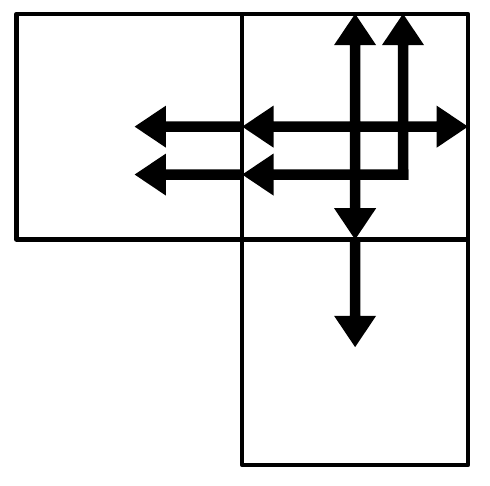}}}  ,
\end{align*}
and similarly for other orientations of the cross-tile, matching the outgoing double and single arrows on all edges.

The tokens are moved along arms and through crosses whenever the next tile in up- or rightward direction contains no token of the same kind (and arrival of tokens removes local probes of the same kind). $\Htoken$-tokens move to the right, $\Vtoken$-tokens move upwards:
\begin{align*}
    \vcenter{\hbox{\includegraphics[height=3.5em]{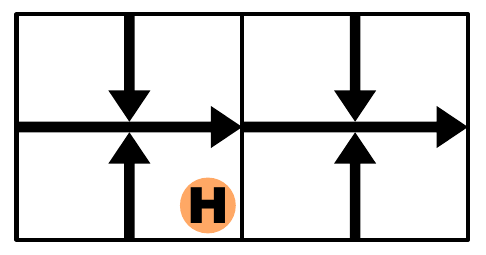}}} 
  \quad & \scalebox{2}{$\mapsto$} \quad
    \vcenter{\hbox{\includegraphics[height=3.5em]{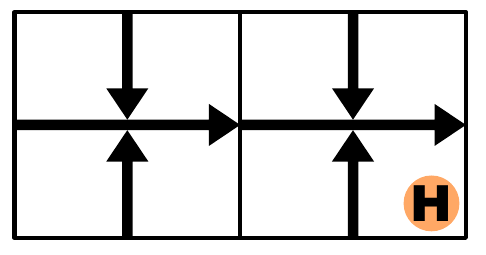}}}  
  , &
  \vcenter{\hbox{\includegraphics[height=3.5em]{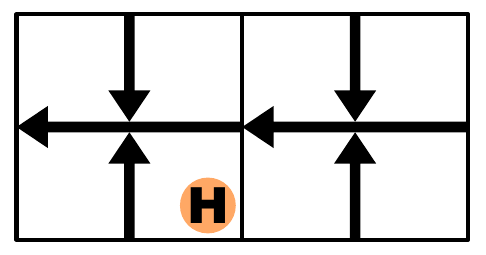}}} 
  \quad & \scalebox{2}{$\mapsto$} \quad
    \vcenter{\hbox{\includegraphics[height=3.5em]{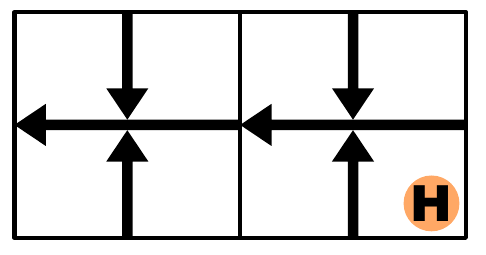}}} ,
\\
    \vcenter{\hbox{\includegraphics[height=3.5em]{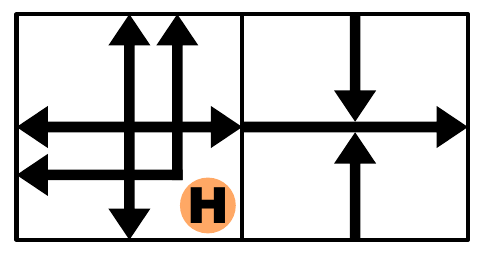}}} 
  \quad & \scalebox{2}{$\mapsto$} \quad
    \vcenter{\hbox{\includegraphics[height=3.5em]{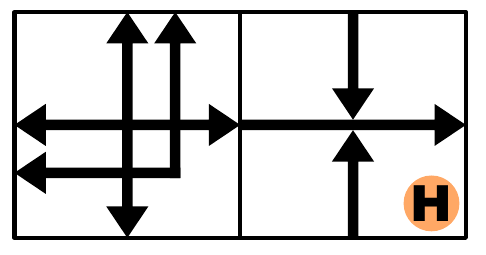}}}  
  , &
  \vcenter{\hbox{\includegraphics[height=3.5em]{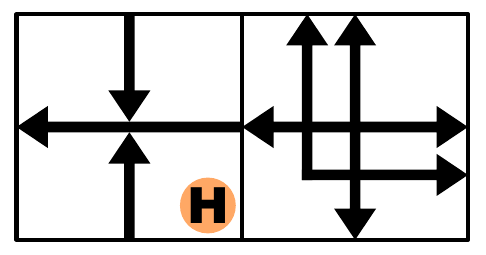}}} 
  \quad & \scalebox{2}{$\mapsto$} \quad
    \vcenter{\hbox{\includegraphics[height=3.5em]{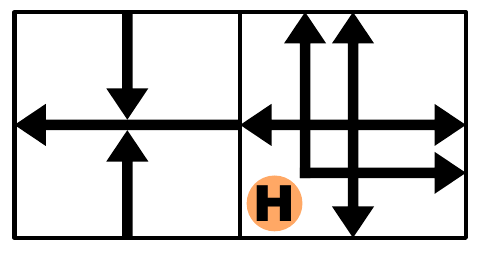}}} ,
\\
    \vcenter{\hbox{\includegraphics[height=7em]{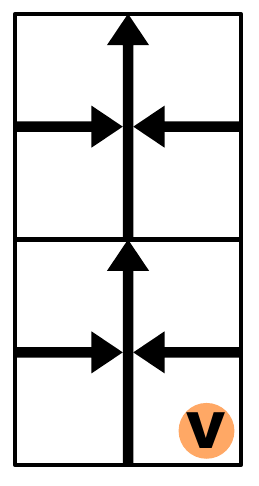}}} 
  \quad & \scalebox{2}{$\mapsto$} \quad
    \vcenter{\hbox{\includegraphics[height=7em]{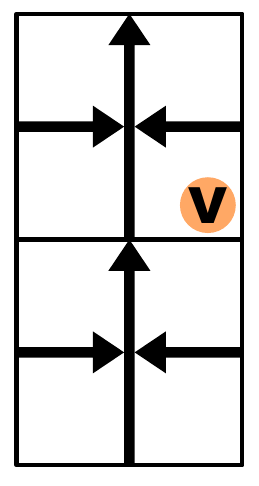}}}  
  , &
  \vcenter{\hbox{\includegraphics[height=7em]{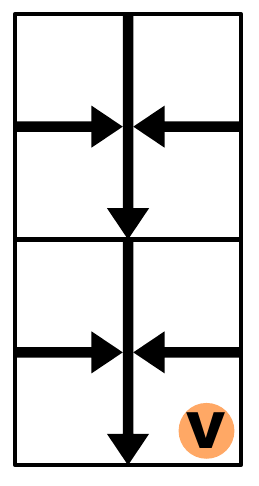}}} 
  \quad & \scalebox{2}{$\mapsto$} \quad
    \vcenter{\hbox{\includegraphics[height=7em]{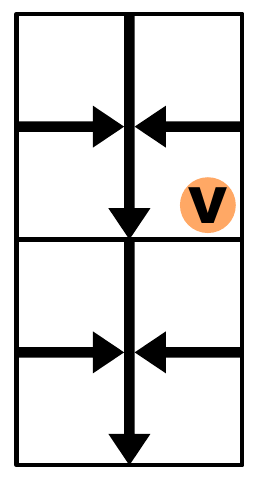}}} ,
\\
  \vcenter{\hbox{\includegraphics[height=7em]{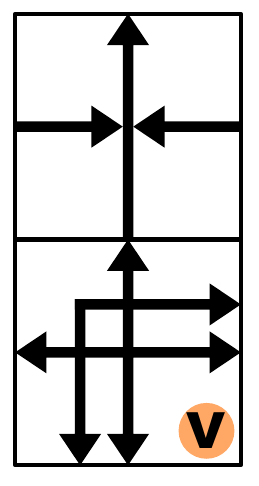}}} 
  \quad & \scalebox{2}{$\mapsto$} \quad
    \vcenter{\hbox{\includegraphics[height=7em]{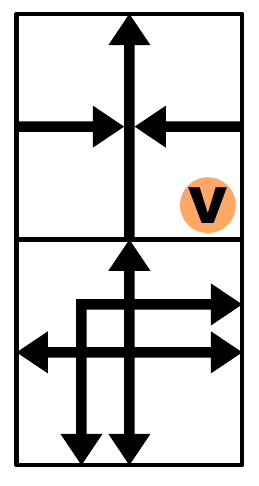}}}  
  , &
  \vcenter{\hbox{\includegraphics[height=7em]{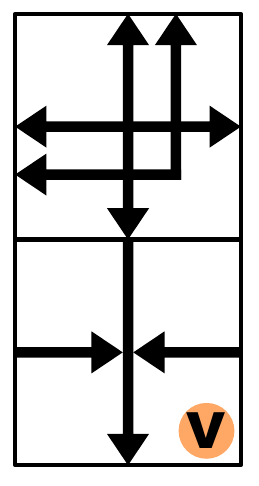}}} 
  \quad & \scalebox{2}{$\mapsto$} \quad
    \vcenter{\hbox{\includegraphics[height=7em]{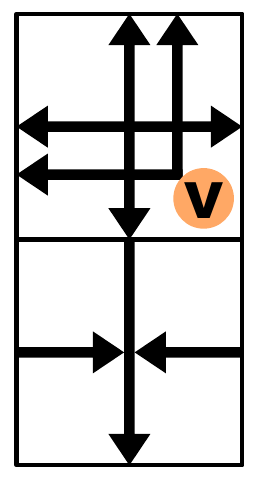}}} .
\end{align*} 
Analogous jumps should be included for all other orientations of the cross tiles, and for configurations with double-arrows replacing some of the single-arrows.

Finally, the side arrows are colored. A tile with a single uncolored side arrow adopts the color of the adjoining side arrow of any neighboring tile which it continues across the shared edge:
\begin{align*}
    \vcenter{\hbox{\includegraphics[height=3.5em]{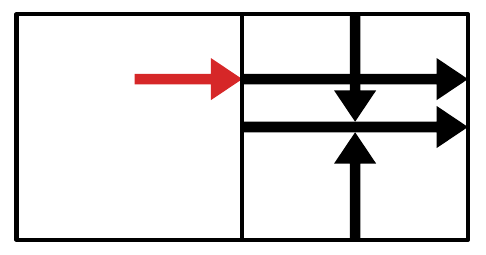}}} 
  \quad & \scalebox{2}{$\mapsto$} \quad
    \vcenter{\hbox{\includegraphics[height=3.5em]{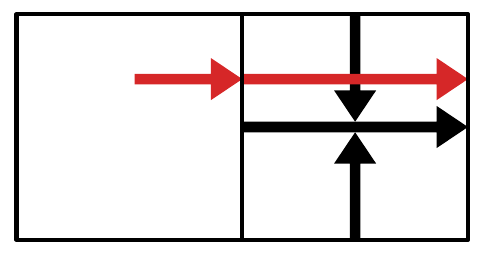}}}  
  , &
  \vcenter{\hbox{\includegraphics[height=3.5em]{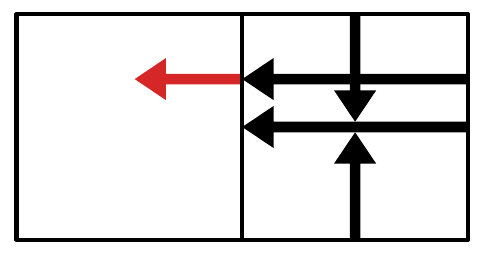}}} 
  \quad & \scalebox{2}{$\mapsto$} \quad
    \vcenter{\hbox{\includegraphics[height=3.5em]{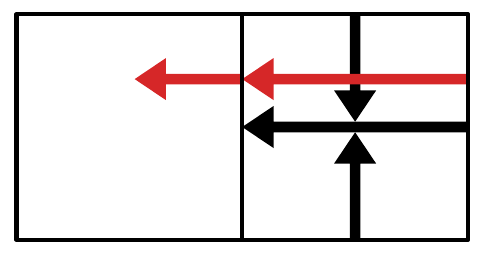}}} ,
\\
    \vcenter{\hbox{\includegraphics[height=3.5em]{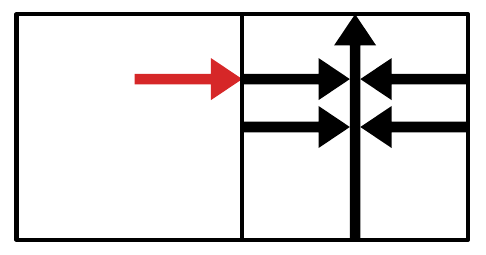}}} 
  \quad & \scalebox{2}{$\mapsto$} \quad
    \vcenter{\hbox{\includegraphics[height=3.5em]{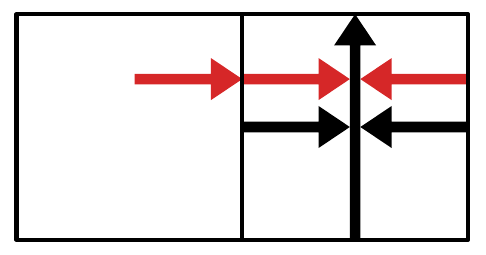}}}  
  , &
  \vcenter{\hbox{\includegraphics[height=3.5em]{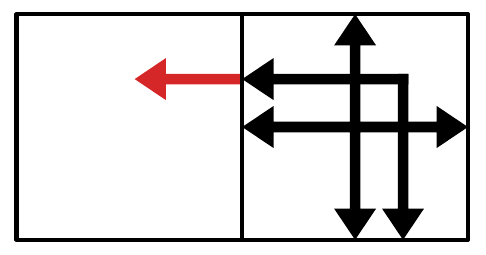}}} 
  \quad & \scalebox{2}{$\mapsto$} \quad
    \vcenter{\hbox{\includegraphics[height=3.5em]{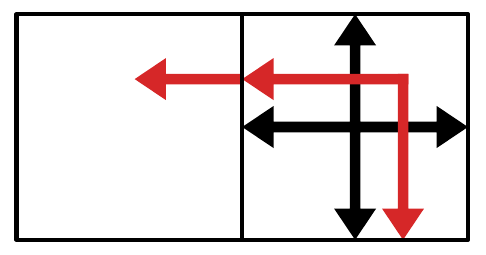}}} ,
\end{align*}
\\and on tiles with two crossing side arrows the side arrow which continues across the shared edge adopts the neighbor's color and the second side arrow receives the opposite color, in a single jump: 
\begin{align*}
    \vcenter{\hbox{\includegraphics[height=3.5em]{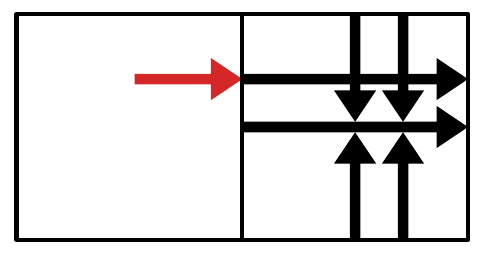}}} 
  \quad & \scalebox{2}{$\mapsto$} \quad
    \vcenter{\hbox{\includegraphics[height=3.5em]{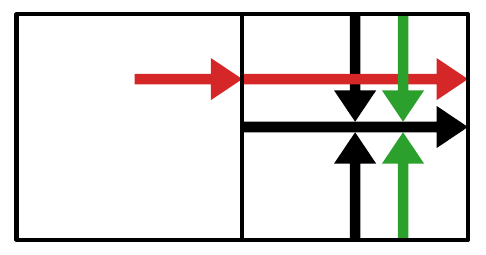}}}  
  , &
  \vcenter{\hbox{\includegraphics[height=3.5em]{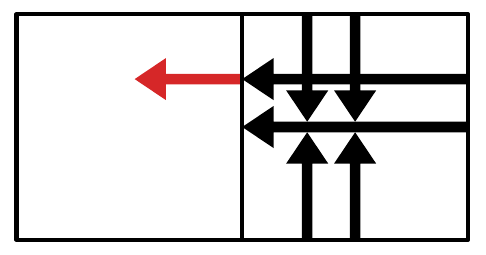}}} 
  \quad & \scalebox{2}{$\mapsto$} \quad
    \vcenter{\hbox{\includegraphics[height=3.5em]{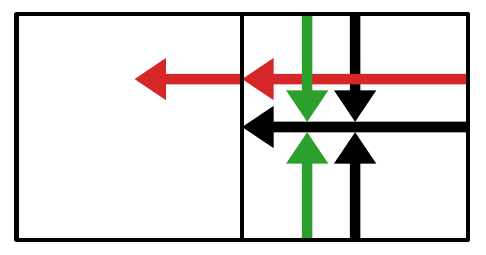}}} ,
\\
    \vcenter{\hbox{\includegraphics[height=3.5em]{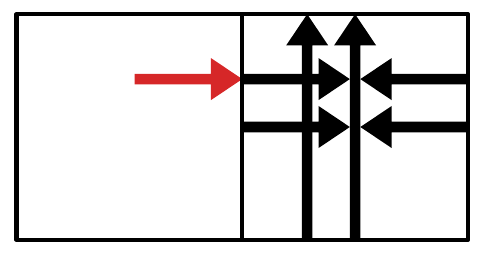}}} 
  \quad & \scalebox{2}{$\mapsto$} \quad
    \vcenter{\hbox{\includegraphics[height=3.5em]{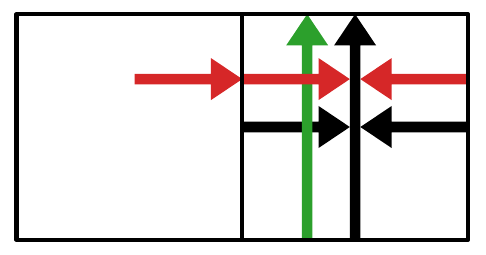}}}  
  , &
  \vcenter{\hbox{\includegraphics[height=3.5em]{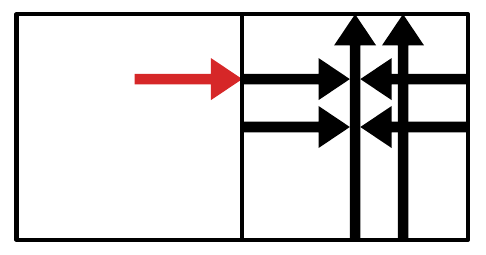}}} 
  \quad & \scalebox{2}{$\mapsto$} \quad
    \vcenter{\hbox{\includegraphics[height=3.5em]{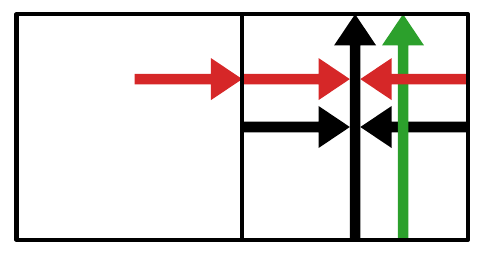}}} .
\end{align*}
\\These jumps are also included with red and green exchanged and for all orientations and reflections of the depicted configurations, in particular for neighbors in all four directions.


\section{Dissipative initialization of the Robinson tiling} \label{app:tiling_initialization}

We describe here an initialization sequence for the dissipative preparation of the Robinson tiling in Sec.~\ref{sec:tiling-lindbladian}, and bound the resulting preparation time.

\subsection{Initialization sequence} \label{app:tiling_initialization-jumps}
Initialization is started if the system contains at least one tiling fault or contains too few tokens to continue the tiling preparation. 
Let us first explain how to detect \textit{token shortages}.
We introduce horizontal and vertical probes in the token layer. 
In the diagrams below, blue squares denote these probes (H,V), or initializers (I), and orange circles denote tokens (H,V).
These probes are emitted at the (locally recognizable) left and bottom ends of leftward and downward pointing arms (or at the corresponding cross, if such an arm has zero length) when no token or probe of the same kind is present. 
For example, this induces the transitions
\begin{align*}
    \vcenter{\hbox{\includegraphics[height=3.5em]{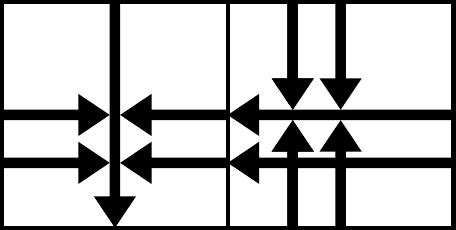}}}
    \quad &\scalebox{2}{$\mapsto$}\quad
    \vcenter{\hbox{\includegraphics[height=3.5em]{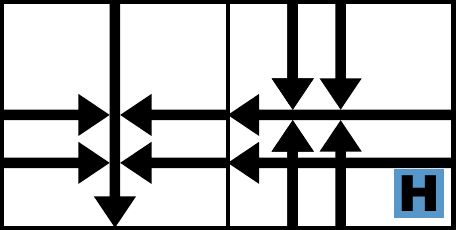}}}\, ,
&
    \vcenter{\hbox{\includegraphics[width=3.5em]{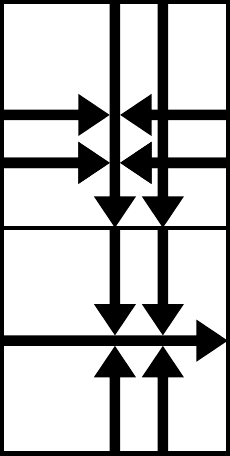}}}
    \quad &\scalebox{2}{$\mapsto$}\quad
    \vcenter{\hbox{\includegraphics[width=3.5em]{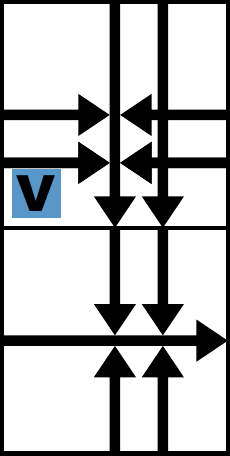}}}\, ,
\end{align*}
where the perpendicular arm immediately to the left of or below a site marks the end of an arm.
The probes follow the token routes rightwards and upwards, along the arms and through crosses, moving between placed tiles only when neither carries a token of the same kind and the destination does not already have a probe of that kind. Thus the probes queue up behind tokens, never overtaking them. 
For example, 
we include the propagation transitions:
\begin{align*}
    \vcenter{\hbox{\includegraphics[height=3.5em]{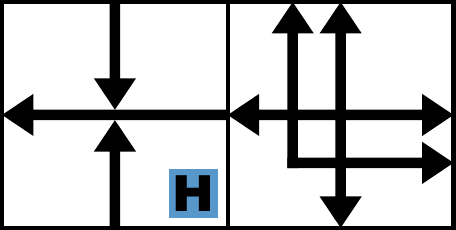}}}
    \quad &\scalebox{2}{$\mapsto$}\quad
    \vcenter{\hbox{\includegraphics[height=3.5em]{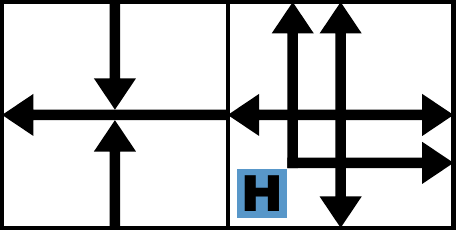}}}\, ,
&
    \vcenter{\hbox{\includegraphics[height=7em]{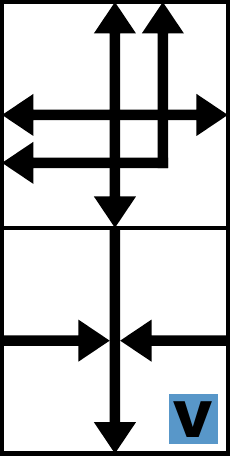}}}
    \quad &\scalebox{2}{$\mapsto$}\quad
    \vcenter{\hbox{\includegraphics[height=7em]{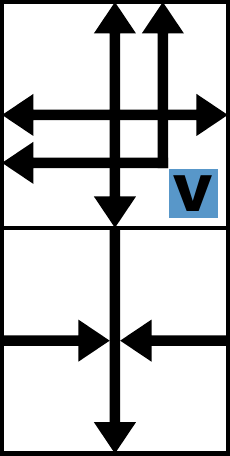}}}\, ,
\\
    \vcenter{\hbox{\includegraphics[height=3.5em]{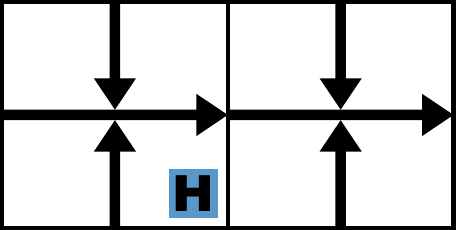}}}
    \quad &\scalebox{2}{$\mapsto$}\quad
    \vcenter{\hbox{\includegraphics[height=3.5em]{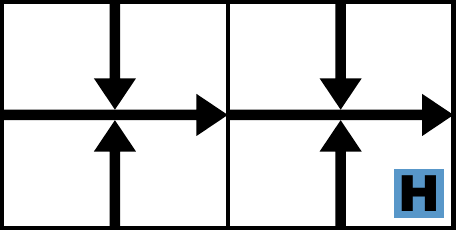}}}\, ,
&
    \vcenter{\hbox{\includegraphics[height=7em]{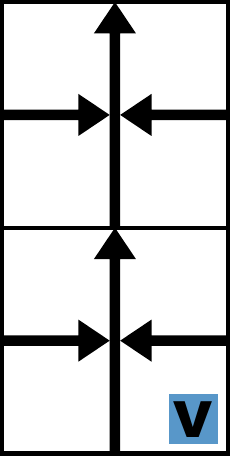}}}
    \quad &\scalebox{2}{$\mapsto$}\quad
    \vcenter{\hbox{\includegraphics[height=7em]{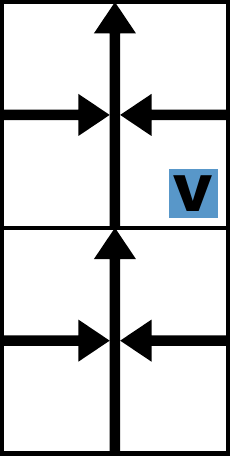}}}\,.
\end{align*}
Whereas in the configuration
\begin{equation*}
    \vcenter{\hbox{\includegraphics[height=3.5em]{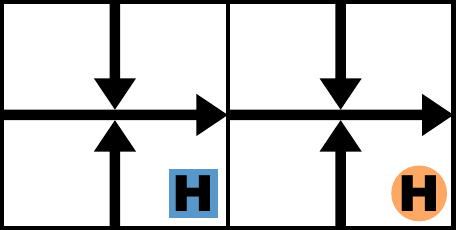}}}\,
\end{equation*}
the horizontal probe cannot hop because the next site already carries a horizontal token.
A token arriving at a site that carries a probe of the same kind removes that probe, e.g.
\begin{align*}
    \vcenter{\hbox{\includegraphics[height=3.5em]{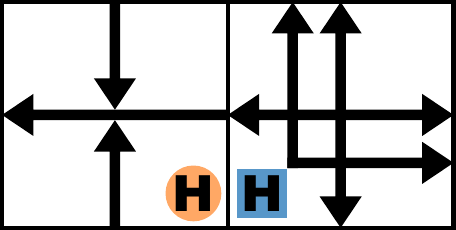}}}
    \quad &\scalebox{2}{$\mapsto$}\quad
    \vcenter{\hbox{\includegraphics[height=3.5em]{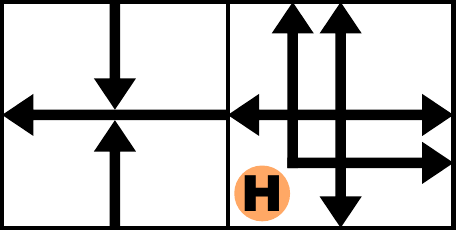}}}\, ,
&
    \vcenter{\hbox{\includegraphics[height=7em]{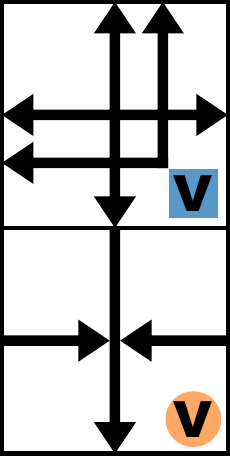}}}
    \quad &\scalebox{2}{$\mapsto$}\quad
    \vcenter{\hbox{\includegraphics[height=7em]{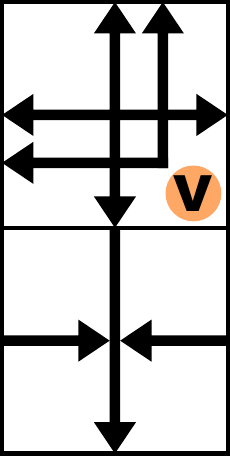}}}\, .
\end{align*}

If a blank site whose left and bottom neighbors point into it has a horizontal probe on its left neighbor and a vertical probe on its bottom neighbor (and both of these neighbors lack the corresponding tokens), then this means that both token routes have been exhausted. This gives a local condition upon which the probes should jointly start an initialization:
\begin{align*}
    \vcenter{\hbox{\includegraphics[height=7em]{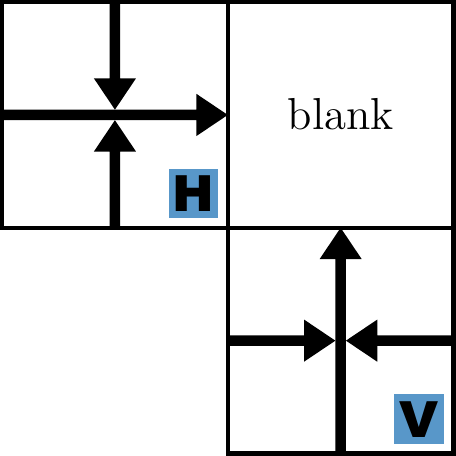}}}
    \quad &\scalebox{2}{$\mapsto$}\quad
    \vcenter{\hbox{\includegraphics[height=7em]{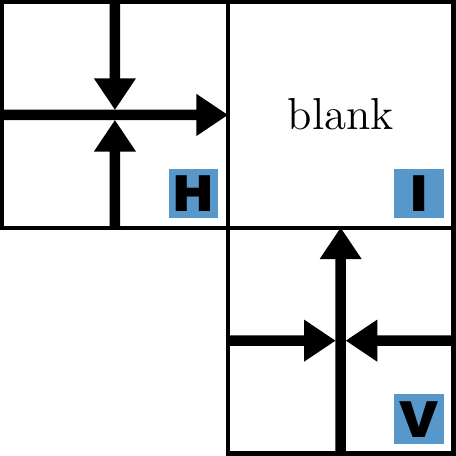}}}\, .
\end{align*}


Apart from this, the other condition that induces initialization is a local tiling fault.
We say that a placed tile is \textit{faulty} if it is not blank and its arrows do not match those of at least one of its non-blank neighbors (an uncolored side arrow matches either color), or if it violates the parity requirements or the boundary condition. 
A blank tile with non-blank left and bottom supports for which no tile fits (or for which a token on those neighbors requests an arm that does not fit) is also considered faulty.
Any such tiling fault locally produces an \textit{initializer} (a special flag which we demarcate with a blue I) at the faulty site, as in the two-probe token shortage above:
\begin{align*}
    \vcenter{\hbox{\includegraphics[height=3.5em]{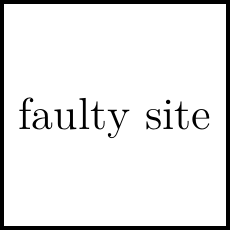}}}
    \quad &\scalebox{2}{$\mapsto$}\quad
    \vcenter{\hbox{\includegraphics[height=3.5em]{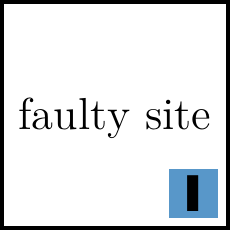}}}\, .
\end{align*} 
In a single jump, such an initializer induces a local transition to a blank tile, removes local tokens and probes, sends out new initializers to all of its non-blank left and bottom neighbors (merging with any initializers already present), and vanishes:
\begin{align*}
    \vcenter{\hbox{\includegraphics[height=7em]{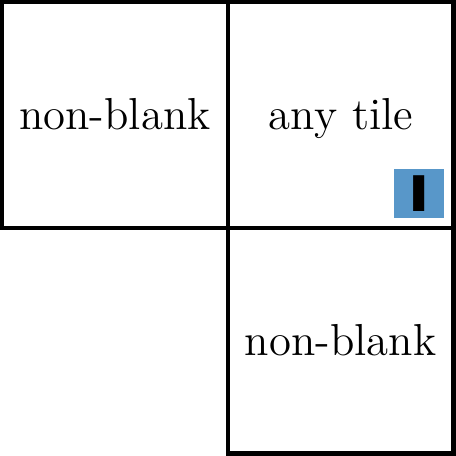}}} 
  \quad & \scalebox{2}{$\mapsto$} \quad
    \vcenter{\hbox{\includegraphics[height=7em]{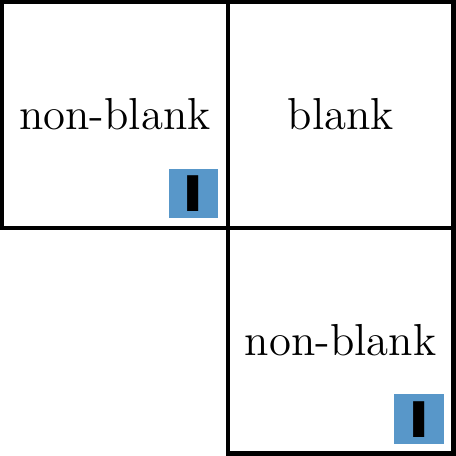}}}  
 \, , &
  \vcenter{\hbox{\includegraphics[height=7em]{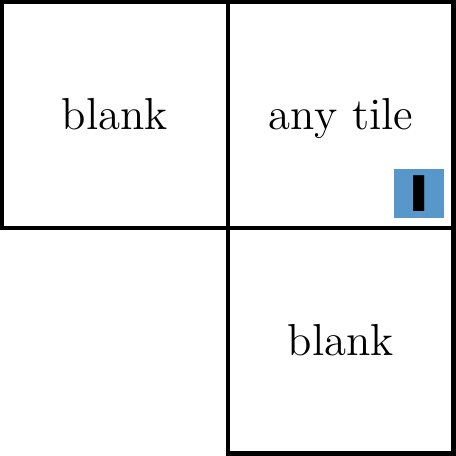}}} 
  \quad & \scalebox{2}{$\mapsto$} \quad
    \vcenter{\hbox{\includegraphics[height=7em]{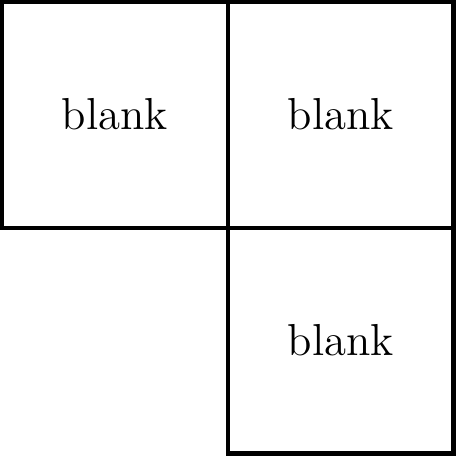}}} \, ,
\\
\\
    \vcenter{\hbox{\includegraphics[height=7em]{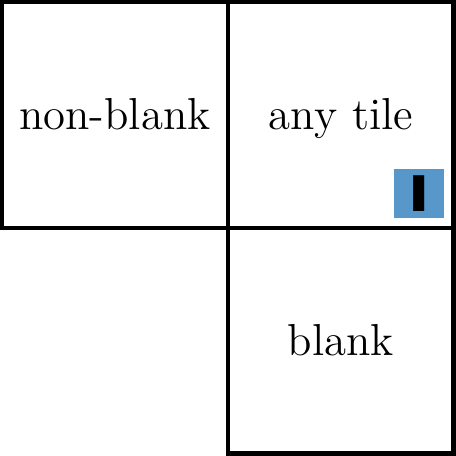}}} 
  \quad & \scalebox{2}{$\mapsto$} \quad
    \vcenter{\hbox{\includegraphics[height=7em]{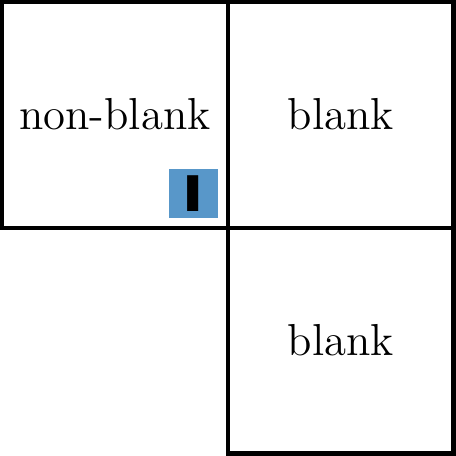}}}  
 \, , &
  \vcenter{\hbox{\includegraphics[height=7em]{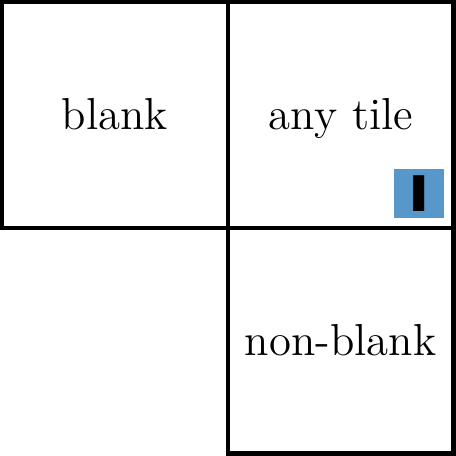}}} 
  \quad & \scalebox{2}{$\mapsto$} \quad
    \vcenter{\hbox{\includegraphics[height=7em]{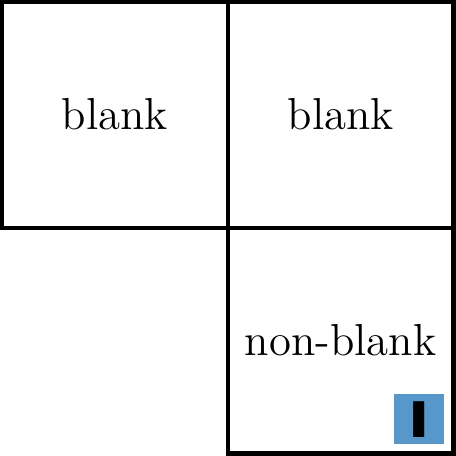}}} \, .
\end{align*}
%
%
%
Sites carrying an initializer do not partake in any other jumps, not even as neighbors. 
Separately, non-blank tiles directly to the right or on top of blank tiles are erased together with their onsite tokens and probes by local jumps:
\begin{align*}
    \vcenter{\hbox{\includegraphics[height=3.5em]{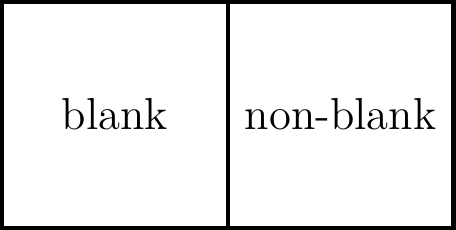}}}
    \quad &\scalebox{2}{$\mapsto$}\quad
    \vcenter{\hbox{\includegraphics[height=3.5em]{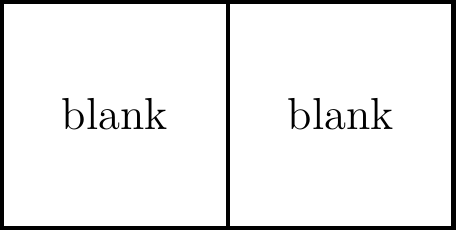}}}\, ,
&
    \vcenter{\hbox{\includegraphics[height=7em]{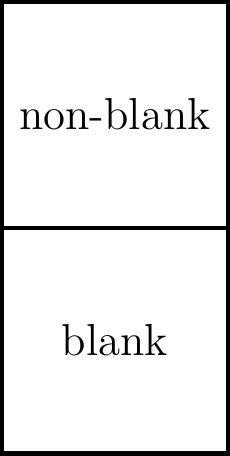}}}
    \quad &\scalebox{2}{$\mapsto$}\quad
    \vcenter{\hbox{\includegraphics[height=7em]{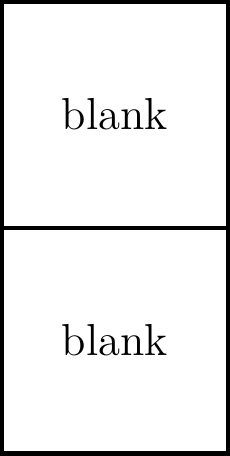}}}\, .
\end{align*}
Note that, since placing new tiles requires blanks above and to the right (see Sec.~\ref{sec:tiling-lindbladian}/App.~\ref{app:tiling_jumps}), tiles freshly placed during an unfinished initialization sequence are erased before their missing support can be filled again. 

To see how these rules ensure that the tiling is rebuilt correctly, picture a region grown from a freshly placed corner tile. This remains separated from all older tiles by a border of blank sites at least one tile wide above and to the right, since every new tile must have its left and bottom neighbors in that region and blanks above and to the right when it is placed. Initializers cannot cross these blank borders, and older tokens and probes only ever move away from the region. Thus newly created tokens are never lost to unfinished initializations, and older tiles that could obstruct the growth have blank support and are erased before growth continues. 
Now picture an arbitrary initial configuration.
If the bottom-left corner of the system is blank or carries an initializer, the corner is cleared and reset. Otherwise, consider the largest region of non-blank tiles containing the bottom-left corner and in which all sites have non-blank left and bottom neighbors whenever they exist (let's call this the \textit{support region}). Until an initializer enters it, the support region can only grow, one tile at a time. Once it does hold an initializer, the closest initializer to the corner (measured in Manhattan distance) advances towards it with each of its jumps, or clears the corner itself, and no other jumps can increase this distance.
Thus the corner is reset after at most $\bigO(n)$ such jumps, after which the rebuilding argument above applies. The region then eventually fills the lattice. In the absence of faults, the arrows and parity markings completely determine the tiling geometry, meaning that the coloring either completes the entire valid tiling or reveals a local fault. Arbitrary initial probes may trigger the reset but cannot enter a rebuilt region. 

\subsection{Preparation time} \label{app:tiling_initialization-potential}

Sec.~\ref{sec:tiling-lindbladian} uses a potential $F$ to apply Lem.~\ref{lem:poly_seq_mixing} (and thus to show fast mixing of the dissipative tiling preparation). 
$F$~is defined to be the maximal number of jumps that can be sequentially applied to the current configuration (Eqn.~\ref{eqn:potential-F-definition}), counting only certain types of jumps, which we will now specify. We assume the current configuration already has correct boundary-markers (since the mixing towards the sector with correct boundary-markers is analyzed separately in Sec.~\ref{sec:diss-tiling-and-circuit-mixing-combined}).

We define the counted jumps to be exactly those that
\textit{directly advance the tiling preparation sequence starting from the bottom left corner}, either by clearing the support region of tiles connected to that corner, or extending this region upwards and to the right, or making the preparations required for the next extending jump (i.e.\ clearing the space around it). 
More specifically, the jumps counted in $F$ for a given configuration are defined case-by-case as follows:
\begin{itemize}
    \item 
    If the bottom left corner of the system is blank (so the support region defined in App.~\ref{app:tiling_initialization-jumps} is empty), count only the jump that clears the bottom left corner site (of tokens/probes), the placement jump of a non-blank tile at that site (once it's been cleared), and erasure/clearing jumps on the neighboring sites to the right and on top.
    \item 
    If the support region is nonempty and contains an initializer, count only the propagation or clearing jumps of the initializer(s) closest to the bottom left corner.
    \item 
    In all other cases, count all tile placements that enlarge the support region, also all coloring and token-jumps within it, and jumps creating a new initializer inside the support region. If the support region does not yet fill the lattice, additionally count jumps that prepare the next site outside the support region (in bottom-to-top, left-to-right order) by clearing that site or its upper and right neighbors (of tokens/probes/non-blank tiles) and jumps creating an initializer at that site, as well as probe emissions and moves along the token routes towards that site (all the way back to their respective sources in horizontal/vertical directions). 
\end{itemize}

We now bound the number of jumps counted in $F$, over any sequence of jumps. 
As long as no initializer enters the support region, there are at most $\bigO(n^2)$ tiles to place and arrow-colorings to propagate and at most $\bigO(n^3)$ token moves (since each of the $\bigO(n^2)$ tokens travels at most $n$ sites, and no token enters the region from outside).
Between enlargement steps of the support region, the next site and its relevant incoming routes are held fixed. The probes cannot leave these routes and are removed only by tokens or tile placements, so at most $\bigO(n^3)$ probes can be either initially present or newly emitted along such routes, each making at most $n$ moves, so there are at most $\bigO(n^4)$ probe moves in each of the at most $\bigO(n^2)$ intervals that wait on probe moves to start an initialization.
Erasing obstructing tiles and advancing initializers happen at constant rates and are never undone during the rebuilding, taking at most $\bigO(n^2)$ additional steps.
The same counting applies after the corner has been reset, when the rebuilt region is free of initializers. Thus altogether the number of counted jumps to reach the correct tiling is bounded by a polynomial $S(n) = \bigO(n^6)$, uniformly for all initial configurations. 

The potential $F$ thus satisfies the requirements of Lem.~\ref{lem:poly_seq_mixing}, as discussed at the end of Sec.~\ref{sec:tiling-lindbladian} (below Eqn.~\ref{eqn:potential-F-definition}), and the fast mixing property follows.

\section{Lemma for efficient dissipative engineering of sequentially constructable states} \label{app:DSE_Lemma}

We prove here a technical Lemma used in Secs.~\ref{sec:circuit-to-Lindblad-finite},~\ref{sec:tiling-lindbladian} and~\ref{sec:dissipative-1d-aperiodic}. It captures the intuitive idea that a system, in which jump operators can be sequentially applied to `iron out' excitations from any state in a polynomial number of steps, must mix fast (Eqn.~\ref{eqn:fast-mixing-definition}) towards the space with no excitations. 
The progress of such a sequence is measured by a potential $F$ on the configurations, which we assume does not increase under any jump. It may for example count the number of jumps remaining before the target space is reached. Conversely, the conditions of the Lemma guarantee that the target space can be reached from any configuration by a sequence of at most $S(n) = \poly(n)$ jumps.
The statement here is more general than the efficient dissipative state engineering from Ref.~\cite{verstraete2009}, because the sequential ordering of applied jumps may depend on the initial state (and in particular it does not need to coincide with spatial order).

\begin{lemma} \label{lem:poly_seq_mixing}
    Consider a translation invariant family of Lindbladians $\mathcal{L}_n$ given by a set of jump operators $\left\{ L^\alpha \right\}$ such that 
    $\mathcal{L}_n = \sum_{l \in \Lambda_n} \sum_\alpha \mathcal{D}_{L^\alpha_l}$ acts on the $d$-dimensional lattice $\Lambda_n$.
    Suppose that the jump operators are all of the form $L^\alpha = \sqrt{r_\alpha} \ketbra{b_\alpha}{a_\alpha}$ with rate $r_\alpha$ and local computational basis states $a_\alpha, b_\alpha$. 
    Thus, $L_s = L^\alpha_l$ with $s = (\alpha, l)$ and $r_s = r_\alpha$ maps any global computational basis state $\ket{x}$ that contains $a_\alpha$ at position $l$ to $\sqrt{r_s} \ket{x^s}$ where $\ket{x^s}$ is the basis state in which $a_\alpha$ is replaced by $b_\alpha$ (we say that $L_s$ is applicable to the configuration $\ket{x}$), and it annihilates all other basis states.
    For each size $n$, let $\mathcal{S}_n$ be the subspace spanned by a set of computational basis states, the target configurations, and let $\Pi_{\mathcal{S}_n}$ be the projector onto $\mathcal{S}_n$. A state $\rho$ has reached $\mathcal{S}_n$ if $\rho = \Pi_{\mathcal{S}_n} \rho \Pi_{\mathcal{S}_n}$.

    Suppose that there exists a polynomial $S(n) = \bigO(\poly(n))$ and a potential $F$ which assigns to each basis state $\ket{x}$ an integer $F(x) \in \{ 0, 1, \hdots, S(n) \}$ such that
    \begin{itemize}
        \item $F(x) = 0$ if and only if $\ket{x} \in \mathcal{S}_n$,
        \item for each basis state $\ket{x}$ with $F(x) \geq 1$, the applicable jump operators decrease $F$ at a total rate of at least $1$, i.e.~$\sum_s r_s (F(x) - F(x^s)) \geq 1$ with the sum running over all $s$ such that $L_s$ is applicable at $\ket{x}$, and
        \item the action of a jump operator never increases $F$, i.e. $F(x^s) \leq F(x)$ whenever $L_s$ is applicable at $\ket{x}$.
    \end{itemize}

    Then, for any initial state $\rho$, the time-evolved state $\rho(t) = \e^{\mathcal{L}_n t} \rho$ satisfies 
    $\left\langle F \right\rangle_{\rho(t)} \leq S(n) \, \e^{-t / S(n)}$ for the observable $F = \sum_x F(x) \ketbra{x}{x}$, and the state    
    converges to the target subspace as $\norm{ \rho(t) - \Pi_{\mathcal{S}_n} \rho(t) \Pi_{\mathcal{S}_n} }_1 \leq 2 \sqrt{S(n)} \, \e^{- t / (2S(n))}$, i.e.
    $$ 
        \left|\Tr(O \rho(t) ) - \Tr(O \Pi_{\mathcal{S}_n} \rho(t) \Pi_{\mathcal{S}_n} ) \right| 
        \leq 2 \sqrt{S(n)} \, \e^{- t / (2S(n))} 
    $$
    for all observables $O$ with $\| O \| \leq 1$.
    
    If $\mathcal{S}_n$ is spanned by a single basis state $\ket{x_\sigma}$, then $\sigma_n = \ketbra{x_\sigma}{x_\sigma}$ is the unique fixed point on system size $n$ and $\|\rho(t) - \sigma_n\|_1 \leq 2 \sqrt{S(n)} \, \e^{- t / (2S(n))}$, and hence the system obeys the fast mixing property of Eqn.~\ref{eqn:fast-mixing-definition}. If the target configurations merely agree on a subsystem (e.g.\ on one layer of the local Hilbert space), the fast convergence holds for the reduced state on that subsystem.
    All bounds remain valid if further terms are added to $\mathcal{L}_n$ whose Hamiltonian and jump operators commute with $F$.
\end{lemma}
\begin{proof}

Consider an arbitrary state $\rho$ on system size $n$. 
The potential $F$ yields a well-defined, albeit global, observable whose time-evolution is given in the Heisenberg picture as $\frac{d}{dt}  F(t)  = \mathcal{L}_n^\dagger (F(t)) $.
Let $F_k$ be the projector onto states with potential exactly $k$ (in particular $F_0 = \Pi_{\mathcal{S}_n}$), so that
$$ F  = \sum_{k =1}^{S(n)} k F_k .$$

We list the possible jumps $\left\{ L_s \right\}$ with $s = (\alpha, l)$ specifying the operator $L^\alpha$ and the site $l \in \Lambda_n$ at which it is applied. 
$\Pi_s := L_s^\dagger L_s $ is $r_s$ times the projector onto states where $L_s$ is an applicable jump. 
We write the time-evolution as
\begin{align*}
    \frac{d}{dt} \langle F \rangle
= \sum_{k=1}^{S(n)} k \frac{d}{dt} \langle F_k \rangle
= \sum_{k=1}^{S(n)} k \sum_{s} \left( 
        \left\langle L^{\dagger}_s F_k L_s  \right\rangle
        - \frac{1}{2} \left\langle \left\{  L^{\dagger}_s L_s , F_k \right\} \right\rangle 
    \right)
= \sum_{k=1}^{S(n)} k \sum_{s} 
        \left\langle L^{\dagger}_s F_k L_s  \right\rangle
    - \sum_{j=1}^{S(n)} j \sum_{s}
        \left\langle \Pi_s F_j \right\rangle 
\end{align*}
by relabeling and
using that $\frac{1}{2} \{ L_s^\dagger L_s, F_k \} = \Pi_s F_k \, \forall s,k$, as diagonal operators commute.

We define $\Pi_s^{(j \mapto k)} := L_s^\dagger F_k L_s F_j$ as $r_s$ times the projector onto states of potential $j$ which $L_s$ maps to potential $k$, 
and note
\begin{equation*}
    L_s^\dagger F_k L_s = \sum_{j \geq k} \Pi_s^{(j \mapto k)} \quad \forall s,k
\end{equation*}
because $L_s$ maps distinct basis states to distinct basis states and because, by assumption, states, on which $L_s$ is applicable and the potential after applying it is $k$, must themselves have potential $\geq k$.
Similarly,
\begin{equation*}
    \Pi_s F_j = \sum_{k \leq j} \Pi_s^{(j \mapto k)} \quad \forall s,j
\end{equation*}
because states with potential $j$ on which $L_s$ is applicable must map to some potential $k \leq j$ under $L_s$.

Collecting terms yields
\begin{align*}
    \frac{d}{dt} \langle F \rangle
    &= \sum_{k=1}^{S(n)} \sum_{s} 
        \sum_{j \geq k} k \left\langle \Pi_s^{(j \mapto k)} \right\rangle
    - \sum_{j=1}^{S(n)} \sum_{s}
        \sum_{k \leq j} j \left\langle \Pi_s^{(j \mapto k)} \right\rangle
    = - \sum_{j=1}^{S(n)} \sum_{s} \sum_{k = 0}^j (j - k) \left\langle \Pi_s^{(j \mapto k)} \right\rangle,
\end{align*}
so that altogether we obtain
\begin{align*}
    \frac{d}{dt} \langle F \rangle 
    &\overset{\mathrm{(i)}}{=} - \sum_{j=1}^{S(n)} \left\langle \left(\sum_{s} \sum_{k = 0}^j (j - k) \Pi_s^{(j \mapto k)} \right) F_j \right\rangle
    \overset{\mathrm{(ii)}}{\leq} - \sum_{j=1}^{S(n)} \left\langle F_{j} \right\rangle
    \leq - \, \frac{1}{S(n)} \sum_{j =1}^{S(n)} j \left\langle F_{j} \right\rangle
    = - \, \frac{1}{S(n)} \left\langle F \right\rangle
\end{align*}
where (i) holds because $\Pi_s^{(j \mapto k)} = \Pi_s^{(j \mapto k)} F_j$ and (ii) because, by assumption, applicable jumps decrease the potential on any state with $F(x) = j \geq 1$ at a total rate of at least $1$.


Thus
$$
    \langle F(t) \rangle 
    \leq \langle F(0) \rangle \, \e^{- t / S(n)} 
    \leq S(n) \, \e^{- t / S(n)}
    .
$$
Adding additional terms $\mathcal{L'}_n$ to $\mathcal{L}_n$ whose Hamiltonian and jump operators commute with $F$ contributes $\mathcal{L'}_n^\dagger(F) = 0$ to $d\langle F \rangle / dt$, leaving the bound unchanged.

For the fast convergence to $\mathcal{S}_n$ we observe
\begin{align*}
    \norm{ \rho(t) - \Pi_{\mathcal{S}_n} \rho(t) \Pi_{\mathcal{S}_n} }_1
    &= \norm{ \Pi_{\mathcal{S}_n^\perp }\rho(t) + \Pi_{\mathcal{S}_n} \rho(t) \Pi_{\mathcal{S}_n^\perp} }_1
\\  &\leq \norm{ \Pi_{\mathcal{S}_n^\perp }\rho(t)}_1 + \norm{ \Pi_{\mathcal{S}_n} \rho(t) \Pi_{\mathcal{S}_n^\perp} }_1
\\  &\leq \sqrt{ \Tr\left(\Pi_{\mathcal{S}_n^\perp}\rho(t) \right) \Tr\left(\rho(t)\right) }
     + \sqrt{ \Tr\left(\Pi_{\mathcal{S}_n^\perp}\rho(t) \right) \Tr\left(\Pi_{\mathcal{S}_n}\rho(t)\right) }
\\  &\leq 2 \sqrt{ \Tr\left(\Pi_{\mathcal{S}_n^\perp}\rho(t) \right) }
\\  &\leq 2 \sqrt{ \Tr\left( F \rho(t) \right) }
\end{align*}
where in the last line we have used that, by definition of $F$, 
$F = \Pi_{\mathcal{S}_n^\perp} F \Pi_{\mathcal{S}_n^\perp} \succeq \Pi_{\mathcal{S}_n^\perp} \Pi_{\mathcal{S}_n^\perp} = \Pi_{\mathcal{S}_n^\perp} $ 
since all states in ${\mathcal{S}_n^\perp}$ have potential of at least $1$.
It follows that
$ 
    \norm{ \rho(t) - \Pi_{\mathcal{S}_n} \rho(t) \Pi_{\mathcal{S}_n} }_1 
    \leq 2 \sqrt{S(n)} \, \e^{- t / (2S(n))} .
$

Finally, if $\mathcal{S}_n$ is spanned by a single basis state $\ket{x_\sigma}$, then $\| \rho(t) - \sigma_n\|_1 \leq 2 \sqrt{1 - \bra{x_\sigma} \rho(t) \ket{x_\sigma}} \leq 2 \sqrt{ \Tr\left(\Pi_{\mathcal{S}_n^\perp}\rho(t) \right) } \leq 2 \sqrt{S(n)} \, \e^{- t / (2S(n))}$. This convergence holds for every initial state, so $\sigma_n$ is indeed the unique fixed point. If the target configurations only agree on a subsystem, the same argument applies to the reduced state on that subsystem.
\end{proof}

\end{appendices}

\end{document}